\pdfoutput=1
\documentclass[journal=jacsat,manuscript=article]{achemso}
\usepackage[T1]{fontenc}
\usepackage[utf8]{inputenc}
\usepackage{amsmath,amssymb}
\usepackage{graphicx}
\usepackage{booktabs}
\usepackage{longtable}
\usepackage[version=4]{mhchem}
\usepackage{xcolor}
\usepackage{microtype}
\usepackage[hidelinks,plainpages=false]{hyperref}

\setkeys{acs}{articletitle=true,doi=true,maxauthors=10,etalmode=truncate}
\graphicspath{{figures/}}

\newcommand{\kcalmol}{\ensuremath{\mathrm{kcal\,mol^{-1}}}}
\hypersetup{
  bookmarksdepth=2,
  pdftitle={Exploring Ketohydroperoxide Reactions with a Hessian-Aware Reactive Potential},
  pdfauthor={Bowen Li, Xinyu Lu, Sixuan Mi, Jiuyang Jia, Jiabin Yin, Han Wang, Jinzhe Zeng, Tong Zhu}
}

\title{Exploring Ketohydroperoxide Reactions with a Hessian-Aware Reactive Potential}
\makeatletter
\renewcommand*{\acs@author@fnsymbol}[1]{\ifnum#1=0 *\else\number#1\fi}
\makeatother

\newcommand{\ECNUChemistry}{\enspace Shanghai Frontiers Science Center of Molecule Intelligent Syntheses, School of Chemistry and Molecular Engineering, East China Normal University, Shanghai 200062, China}
\newcommand{\SIIECNULab}{\enspace SII--ECNU Joint Autonomous Chemistry Laboratory, Shanghai Innovation Institute, Shanghai 200230, China}

\author{Bowen Li}
\affiliation{\ECNUChemistry}
\alsoaffiliation{\SIIECNULab}

\author{Xinyu Lu}
\affiliation{\enspace College of Chemistry and Chemical Engineering, Xiamen University, Xiamen 361005, China}
\alsoaffiliation{\SIIECNULab}

\author{Sixuan Mi}
\affiliation{\ECNUChemistry}
\alsoaffiliation{\SIIECNULab}

\author{Jiuyang Jia}
\affiliation{\SIIECNULab}

\author{Jiabin Yin}
\affiliation{\ECNUChemistry}

\author{Han Wang}
\affiliation{\enspace National Key Laboratory of Computational Physics, Institute of Applied Physics and Computational Mathematics, Beijing 100094, China}
\alsoaffiliation{\enspace HEDPS, CAPT, College of Engineering, Peking University, Beijing 100871, China}

\author{Jinzhe Zeng}
\affiliation{\enspace School of Artificial Intelligence and Data Science and State Key Laboratory of Precision and Intelligent Chemistry, University of Science and Technology of China, Hefei 230026, China}
\alsoaffiliation{\enspace Suzhou Institute for Advanced Research, University of Science and Technology of China, Suzhou 215123, China}
\alsoaffiliation{\enspace Suzhou Big Data \& AI Research and Engineering Center, Suzhou 215123, China}
\email{jinzhe.zeng@ustc.edu.cn}

\author{Tong Zhu}
\affiliation{\ECNUChemistry}
\alsoaffiliation{\SIIECNULab}
\alsoaffiliation{\enspace AI for Science Institute, Beijing 100080, China}
\alsoaffiliation{\enspace NYU-ECNU Center for Computational Chemistry and Shanghai Frontiers Science Center of AI and DL, NYU Shanghai, Shanghai 200124, China}
\alsoaffiliation{\enspace Suzhou Key Laboratory of Artificial Intelligence, Suzhou 215131, China}
\email{tzhu@lps.ecnu.edu.cn}

\begin{document}
\clearpage
\begin{abstract}
  \singlespacing
  Exhaustive pathway searches across competing mechanisms and conformations require extensive density functional theory (DFT) force and Hessian calculations. Trained on reference curvature, our Hessian-aware reactive potential (HARP) computes $\sim$0.1~s analytic Hessians and screens candidates in one-twentieth of DFT validation time. For 3-hydroperoxypropanal, HARP cuts transition state Hessian error from 8.30 to 2.64~\kcalmol{}~\AA$^{-2}$ over force training, converges DFT guesses in a median of five steps, and with three search algorithms and singlet DFT maps 349 pathways across 73 families. The 291 saddle points include 80 uncatalogued structures, lowering reported barriers up to 16.7~\kcalmol{}, and directly reach 17 multistep YARP products. Noncovalent hydroperoxy interactions govern the lowest barriers. In decarbonylation, lone pair assistance favors direct aldehydic hydrogen transfer over covalent relay by 6--8~\kcalmol{} across DFT and CCSD(T), an advantage erased by rotating the group via lost interfragment interaction rather than intrafragment reorganization. In epoxidation, an intact hydroperoxy group undercuts the reported barrier by 5.1~\kcalmol{} through intramolecular hydrogen bonding. At 800~K, minimum barriers mispredict kinetics, as parallel saddle points boost rates up to 5.25-fold and thermal free energies override the lowest barrier in 15 of 47 families with multiple saddle points.

\end{abstract}
\clearpage

\section{Introduction}
\label{sec:introduction}

Ketohydroperoxides (KHPs) are central intermediates in autoxidation in the liquid phase, partial oxidation in the gas phase, and preignition chemistry.\cite{BattinLeclerc2011KHP,Zador2011PECS,Jalan2013Korcek,Klippenstein2017PCI} Although photoionization mass spectrometry has enabled KHP detection and partial isomer resolution, low concentrations, thermal lability, and isomeric complexity continue to limit direct experimental assignment of their unimolecular decomposition channels.\cite{Moshammer2015JPCA,Hansen2019KHP,Grambow2018KHP} Quantum chemical calculations and automated exploration of reaction networks therefore provide an essential route to establishing KHP reactivity.\cite{Dewyer2018WIREs,Simm2019JPCA,Unsleber2020ARPC} Because KHPs pair a carbonyl group with a flexible hydroperoxy group, hydrogen transfer readily couples with skeletal cleavage, ring closure, and noncovalent intramolecular interactions.\cite{Jalan2013Korcek,Grambow2018KHP} A single product graph can thus arise from multiple elementary mechanisms and transition state conformations that differ substantially in activation barrier and vibrational entropy.

As the simplest $\gamma$-ketohydroperoxide, 3-hydroperoxypropanal (hereafter KHP) has become a primary benchmark for automated reaction discovery. Jalan and coworkers established the concerted Korcek decomposition of cyclic KHP peroxides to carbonyl compounds and carboxylic acids, showing that unimolecular rearrangements compete with O--O homolysis.\cite{Jalan2013Korcek} Grambow and coworkers subsequently combined string and heuristic KinBot searches to uncover 75 elementary unimolecular channels, demonstrating that individual search algorithms recover distinct subsets of pathways.\cite{Grambow2018KHP,VandeVijver2020KinBot} Maeda and Harabuchi expanded the saddle point archive using the artificial force induced reaction (SC-AFIR) method,\cite{Maeda2019AFIR} while Zhao and Savoie constructed multistep KHP decomposition networks with YARP.\cite{Zhao2021YARP,Zhao2022YARP} Despite this extensive characterization, automated network studies typically emphasize product coverage or retain a single representative transition state per transformation, leaving three fundamental issues unresolved. First, it remains unclear which products assigned to multistep cascades in reaction networks can also form directly from KHP in a single concerted step, and when concerted pathways undercut stepwise barriers. Second, among competing pathways to a shared product, the extent to which noncovalent hydroperoxy positioning, through intramolecular hydrogen bonding or lone pair assistance, rivals covalent hydrogen relay in controlling barrier heights has not been systematically dissected. Third, whereas multistructural and multiconformer transition state theories have shown that torsional conformers alter rates for individual hydrogen shift classes,\cite{Vereecken2003Multirotamer,Zheng2011MST,Yu2011MSVTST,Moller2016MCTST} the impact of full conformational and mechanistic saddle point ensembles across an entire reaction network on branching and dominant pathway assignment at elevated temperatures remains unquantified.

Resolving complete transition state ensembles across a reaction space requires thousands of pathway searches followed by saddle point refinement using second derivatives, vibrational verification, and intrinsic reaction coordinate (IRC) atom tracking. Recent machine learning studies on KHP have benchmarked interatomic potentials along known pathways\cite{Zhao2025MLIP} or proposed product and transition state candidates through generative models prior to semiempirical or selective density functional theory (DFT) validation.\cite{Tuo2026MolGEN,Sun2026ByteCRN,Han2026ReactNexus,Li2026RxnScope} Semiempirical prescreening, however, can alter barrier orderings and endpoint connectivity on KHP pathways,\cite{Zhao2021YARP,Li2026RxnScope} whereas exhaustive DFT Hessian evaluation across thousands of candidates is computationally prohibitive. Machine learning potentials can guide pathway searches on a conservative energy surface\cite{Ren2026DeePEST} and supply analytic Hessians by differentiating the predicted energy,\cite{Yuan2024NewtonNet,Wander2025Hessians} but potentials trained only on energies and forces often underconstrain saddle point curvature. Supervising training with reference Hessians from reactive datasets such as HORM constrains local curvature,\cite{Rodriguez2025Hessian,Cui2026HORM,Yin2026HINT} whereas architectures that predict Hessian matrices directly bypass energy differentiation at the cost of energy conservation.\cite{Burger2026HIP} Exhaustive saddle point refinement and IRC attribution therefore call for a conservative potential that pairs curvature accuracy from Hessian supervision with rapid analytic Hessian evaluation.

Here, we develop a Hessian-aware reactive potential (HARP) that combines Hessian supervision on HORM with compiled automatic differentiation in JAX, delivering $\sim$0.1~s analytic Hessians from a single conservative energy surface. Pairing HARP with three complementary pathway search algorithms completes candidate exploration, saddle point refinement, and bidirectional IRC screening in roughly a twentieth of the DFT validation wall time, cutting transition state Hessian error on KHP from 8.30 to 2.64~\kcalmol{}~\AA$^{-2}$ relative to energy and force training and yielding guesses that converge in a median of five DFT steps. Subsequent restricted Kohn--Sham (RKS) singlet B3LYP/6-31+G(d) validation establishes 349 unimolecular KHP pathways connecting 291 distinct saddle points to 73 product families, uncovering 80 previously uncatalogued saddle points that lower reported barriers by up to 16.69~\kcalmol{} together with direct routes to 17 multistep YARP products. Tracking individual migrating atoms and decomposing interaction energies along the IRCs reveal that noncovalent hydroperoxy interactions govern the lowest barriers: lone pair assistance favors direct aldehydic hydrogen migration over covalent hydrogen relay by 6--8~\kcalmol{} across DFT and CCSD(T) in decarbonylation, an advantage erased upon rotating the hydroperoxy group away, while intramolecular hydrogen bonding from an intact hydroperoxy group undercuts the reported epoxidation barrier by 5.13~\kcalmol{}. Finally, harmonic transition state theory at 800~K demonstrates that parallel saddle points amplify product formation rates by factors up to 5.25, including 3.67 for dehydration to malondialdehyde and water, while thermal free energy differences shift dominance away from the lowest local electronic barrier in 15 of 47 families with multiple saddle points.

\section{Results and Discussion}
\label{sec:results}
\captionsetup[figure]{font=footnotesize}
\newcommand{\WorkflowFigure}{%
\begin{figure}[p]
\centering
\includegraphics[width=\linewidth]{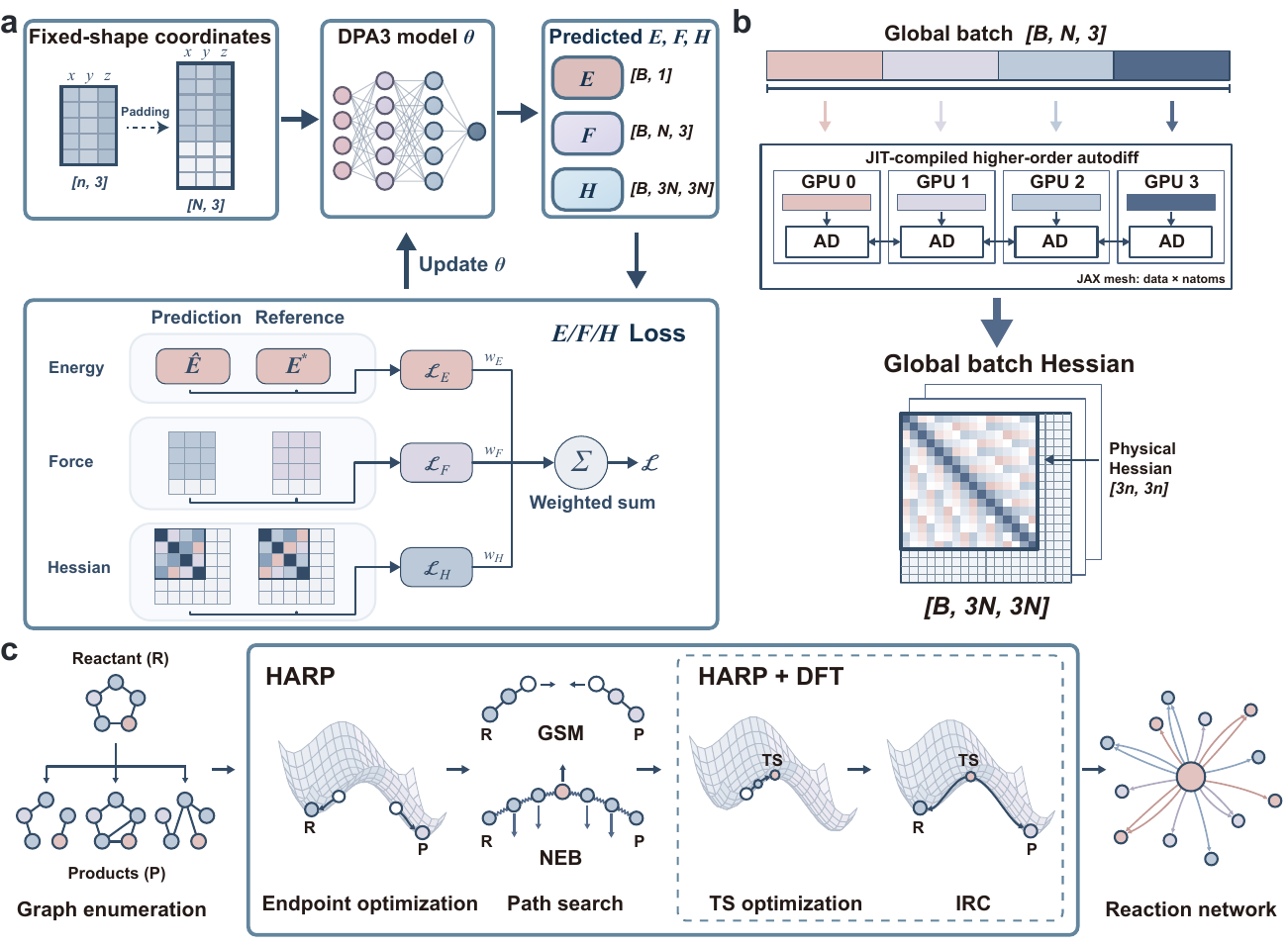}
\caption{HARP training, derivative evaluation, and reaction path exploration. (a) Atomic coordinates padded to fixed array shapes are passed to the DPA3 model. Energy, force, and Hessian losses are combined to update the model parameters; forces and Hessians are derivatives of the predicted energy. Padding masks select the physical force and Hessian components. (b) Distributed derivative evaluation for HARP training using JAX sharding and compiled higher-order automatic differentiation. Arrows between devices denote communication inserted by the compiler. Four devices are shown for illustration; training used eight GPUs. The global Hessian array contains a physical $3n\times3n$ block for each $n$-atom structure padded to $N$ atoms; $B$ denotes batch size. (c) Graph enumeration, endpoint optimization, GSM and NEB searches, transition state optimization, IRC calculations, and reaction network construction. Candidates from the model stage are then refined at the DFT level; DFT transition state optimization, bidirectional IRC calculations, and endpoint validation establish the reaction connections analyzed in this work.}
\label{fig:workflow}
\end{figure}}

\newcommand{\BenchmarkFigure}{%
\begin{figure}[p]
\centering
\includegraphics[width=\linewidth,height=0.68\textheight,keepaspectratio]{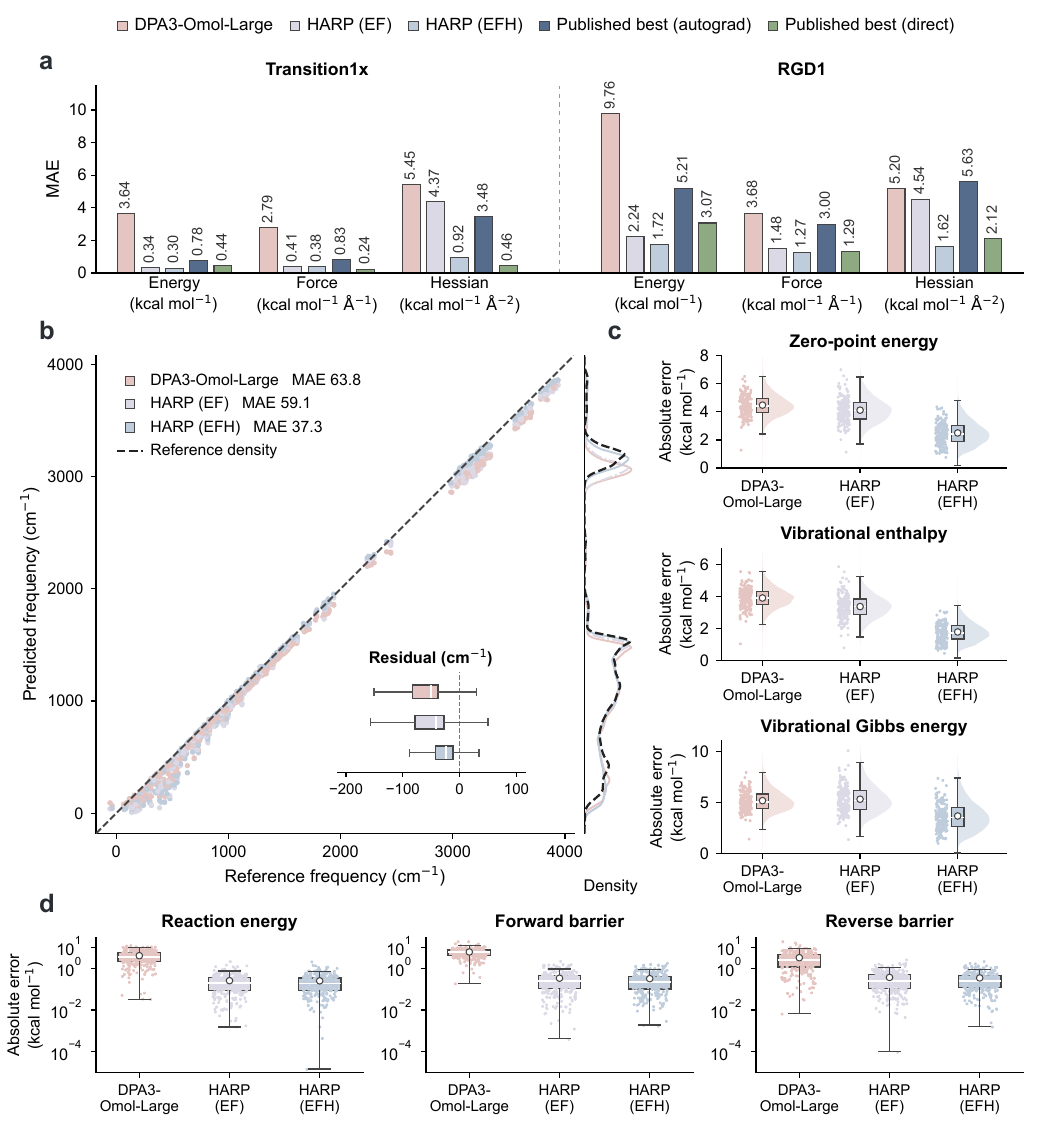}
\caption{Accuracy of energies, derivatives, and molecular properties. (a) Energy, force, and Hessian MAEs on 10,000 Transition1x and 59,928 RGD1 structures (Table~S3), alongside values reported in HORM and HIP.\cite{Cui2026HORM,Burger2026HIP} The reported best values were selected separately for each metric and may therefore correspond to different models. Autograd denotes derivatives of the predicted energy; direct denotes directly predicted forces or Hessians. The pretrained model uses a correction for the energy bias estimated from the training set. (b) Vibrational frequencies: parity points show 1,200 matched modes, densities and residual boxes use 120,000 pairs, and MAEs use 2,037,984 modes from 41,353 molecules. (c) Zero-point energies and vibrational enthalpy and Gibbs energy contributions at 298.15~K for 40,239 common valid molecules; points show 180 matched molecules. (d) Absolute errors in reaction energies and barriers for 287 reactions at fixed geometries (MAEs for b--d, Table~S4). Boxes span quartiles, bars mark medians, whiskers extend to observations within 1.5 interquartile ranges, and white circles mark means. Residuals are prediction minus reference.}
\label{fig:benchmark}
\end{figure}}

\newcommand{\CoverageFigure}{%
\begin{figure*}[p]
\centering
\captionsetup{font={footnotesize,singlespacing}}
\includegraphics[width=\linewidth,height=0.665\textheight,keepaspectratio]{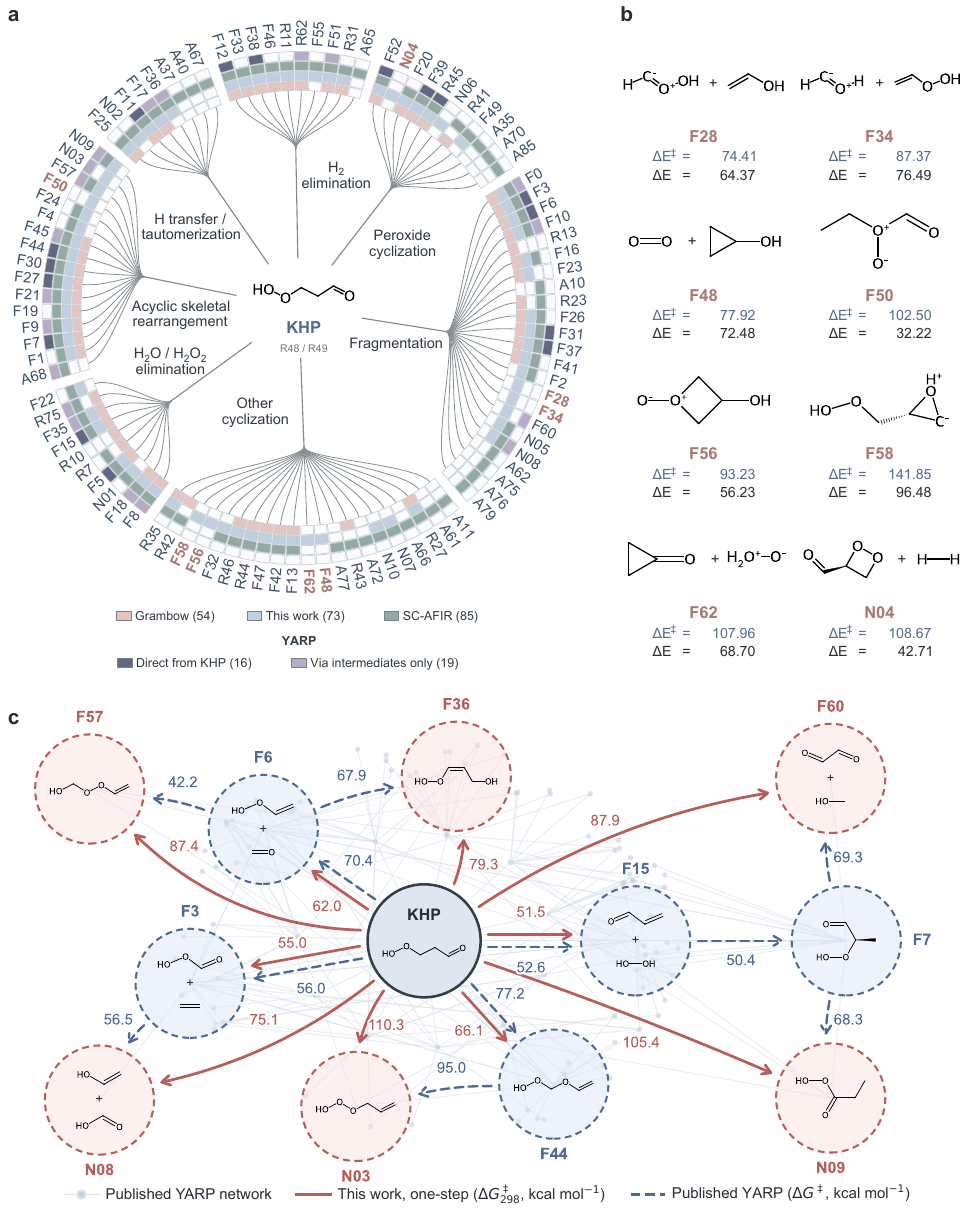}
\caption{Product connectivity families of KHP. (a) Each of the 99 sectors represents one family, grouped into seven classes by net transformation. From the center outward, the first three rings mark families in the Grambow inventory (pink),\cite{Grambow2018KHP} this work (blue), and SC-AFIR (green-gray).\cite{Maeda2019AFIR} The outer ring marks products in the published YARP network.\cite{Zhao2021YARP} All 16 products directly connected to KHP in YARP were located here (dark purple). Published routes to the remaining 88 YARP products take two to four steps; 19 fall within the union of the three inventories (light purple). Of these, 17 were reached here in one step. R75 and A68 account for the remaining two. A labels give SC-AFIR Table SI1 entry numbers. R48/R49 denote the excluded KHP self-exchange channels. (b) Product structures of the eight families absent from the Grambow, SC-AFIR, and 2021 YARP inventories, excluding the independently reported N06 reaction. Rose family labels in (a) identify these structures. Values are the local electronic barrier ($\Delta E^\ddagger$) and reaction energy ($\Delta E$), in \kcalmol{}, for the pathway with the lowest barrier in each family at RKS B3LYP/6-31+G(d); both use the same pathway's optimized reactant minimum as the reference. Plus signs separate disconnected products; formal charges follow the RKS product assignments. F48 contains closed-shell singlet \ce{O2}. (c) Direct pathways from this work (solid coral arrows; local $\Delta G^\ddagger_{298}$, \kcalmol{}) and published YARP routes of lowest barrier (dashed blue arrows; step $\Delta G^\ddagger$, \kcalmol{})\cite{Zhao2021YARP} to the six downstream YARP families absent from Grambow (Table~S23), overlaid on the YARP network (gray). Solid circle, KHP; blue dashed circles, YARP intermediates; coral dashed circles, target families; parallel solid/dashed arrows, shared steps from KHP.}
\label{fig:coverage}
\end{figure*}}

\newcommand{\AlternativeFigure}{%
\begin{figure}[p]
\centering
\captionsetup{font={footnotesize,singlespacing}}
\includegraphics[width=\linewidth,height=0.755\textheight,keepaspectratio]{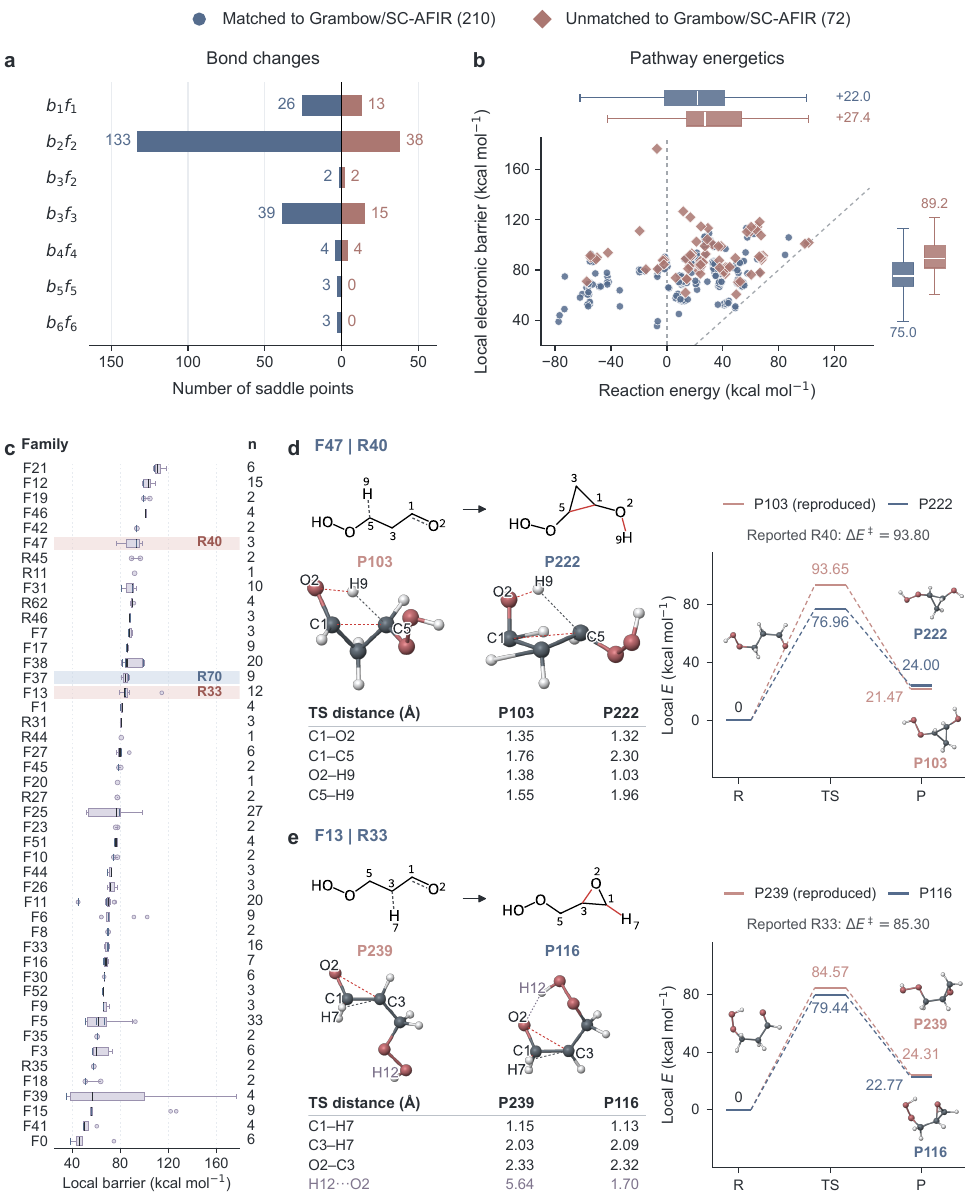}
\caption{Alternative pathways to shared products. (a) Counts of 282 distinct saddle points to 65 previously reported product families by net changes in endpoint bond order ($b_mf_n$). Blue: 210 TS matches to Grambow/SC-AFIR; rose: 72 unmatched. Product coverage also includes YARP and Koerstz; enantiomers count once (Section~S5.1). (b) Reaction energies and local electronic barriers of the same representatives at RKS B3LYP/6-31+G(d), relative to each connected reactant minimum; dashed lines, $\Delta E^\ddagger=\Delta E$ and $\Delta E=0$. Marginal boxplots: medians (labeled), interquartile ranges, and whiskers spanning 1.5 interquartile ranges. (c) Local barriers of this work's 299 pathways in the 46 families shared with Grambow; ticks, 57 strict matches; shading, F47 (R40), F37 (R70), and F13 (R33). (d) R40 and (e) R33: reproduced reference paths P103 and P239 (rose; TS RMSD 0.0020 and 0.006~\AA{}) versus P222 and P116 (blue; Table~S48), with TSs aligned by proper rotation on common reacting atoms. Profiles: RKS B3LYP/6-31+G(d) electronic energies (\kcalmol{}) relative to each path's own reactant; insets, alternative reactant and both optimized products. Dashed bonds break or lose bond order; red bonds form; purple dotted, H12$\cdots$O2 contact.}
\label{fig:alternatives}
\end{figure}}

\newcommand{\RSeventyFigure}{%
\begin{figure}[p]
\centering
\captionsetup{font={footnotesize,singlespacing}}
\includegraphics[width=\linewidth,height=0.688\textheight,keepaspectratio]{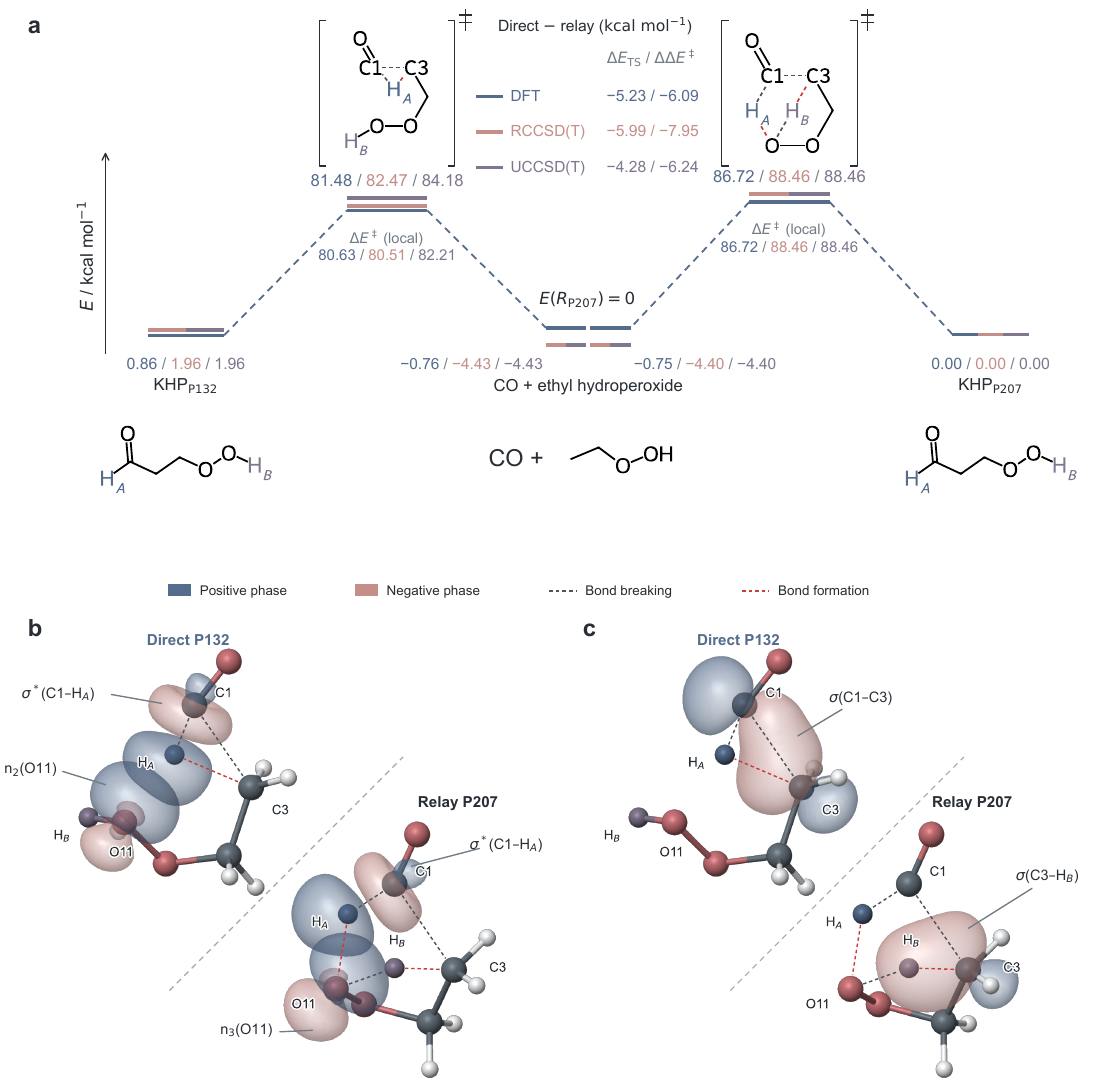}
\caption{Direct and relay hydrogen transfer in R70. (a) Electronic energy profiles at B3LYP/6-31+G(d) (blue), RCCSD(T)/cc-pVTZ (rose), and UCCSD(T)/cc-pVTZ (purple), evaluated at the DFT geometries. Values are ordered DFT/RCCSD(T)/UCCSD(T), in \kcalmol{}. Vertical spacing is schematic; labels give the calculated energies. Coincident levels share a bar segmented by method color. Each method uses its own P207 reactant minimum as the energy zero. Values beneath each transition state give local barriers ($\Delta E^\ddagger$) relative to each pathway's own reactant minimum, and the upper comparison gives differences between the direct and relay pathways in transition state energy and local barrier ($\Delta E_{\mathrm{TS}}/\Delta\Delta E^\ddagger$). The two product levels are the optimized endpoints of the respective IRCs and need not be the same product conformer. RCCSD(T) uses internally stable RHF references; UCCSD(T) uses stable UHF references, which are broken-symmetry at the P132 TS ($\langle S^2\rangle=0.51$) and reduce to RHF at the P207 TS and all endpoints. Both treatments freeze six C/O core orbitals (Tables~S32--S34). (b) Natural bond orbitals on the P132 and P207 transition structures: an O11 lone pair and $\sigma^*(\mathrm{C1{-}H}_A)$; corresponding interatomic distances are listed in Table~S35. (c) $\sigma(\mathrm{C1{-}C3})$ for P132 and $\sigma(\mathrm{C3{-}H}_B)$ for P207 (Table~S36); Wiberg bond indices are listed in Table~S35. Orbital isosurfaces are shown at $|\psi|=0.06$~a.u.; blue and rose denote opposite phases. Dark gray and red dashed bond lines denote bond breaking and formation, respectively. H$_A$ is the aldehydic hydrogen (blue), and H$_B$ is the hydroperoxy hydrogen (purple).}
\label{fig:r70}
\end{figure}}

\newcommand{\RSeventyEnergyFigure}{%
\begin{figure}[p]
\centering
\includegraphics[width=\linewidth,height=0.73\textheight,keepaspectratio]{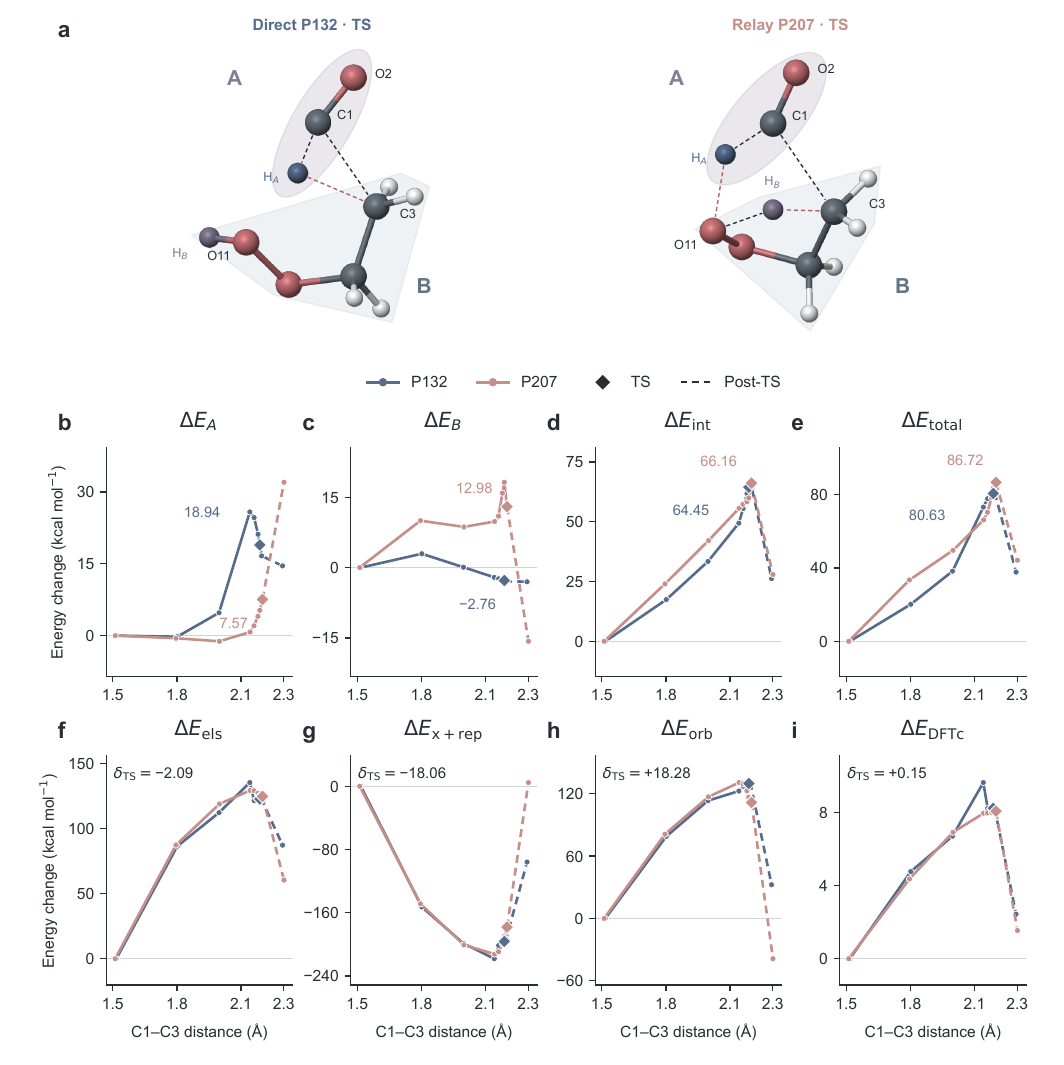}
\caption{Energy decomposition along the direct P132 and relay P207 pathways. (a) Transition structures showing fragment A (C1, O2, and H$_A$) and fragment B (the remaining nine atoms); membership is fixed along both IRCs. Dark gray and red dashed bonds indicate bond breaking and formation. (b--e) Changes in fragment A, fragment B, interaction, and total electronic energies at B3LYP/6-31+G(d) (Table~S38), with $\Delta E_{\mathrm{total}}=\Delta E_A+\Delta E_B+\Delta E_{\mathrm{int}}$. (f--i) sobEDA electrostatic, exchange plus Pauli repulsion, orbital, and DFT correlation contributions to $\Delta E_{\mathrm{int}}$ (Table~S39 and Figure~S9). Each energy change is referenced to the corresponding pathway's reactant geometry. Blue and rose denote P132 and P207. Circles mark calculated geometries, diamonds mark transition states, and solid and dashed segments connect samples before and after each transition state; straight segments are guides between nine sampled geometries per path. Figure~S10 shows the corresponding energy decomposition for P132 and the reoriented direct pathway P66. Labels in (b--e) give transition state values; $\delta_{\mathrm{TS}}$ in (f--i) gives the P132 minus P207 difference at their respective transition states, in \kcalmol{} (Table~S40).}
\label{fig:r70-fragment-energies}
\end{figure}}

\newcommand{\InferenceFigure}{%
\begin{figure}[htbp]
\centering
\includegraphics[width=\linewidth]{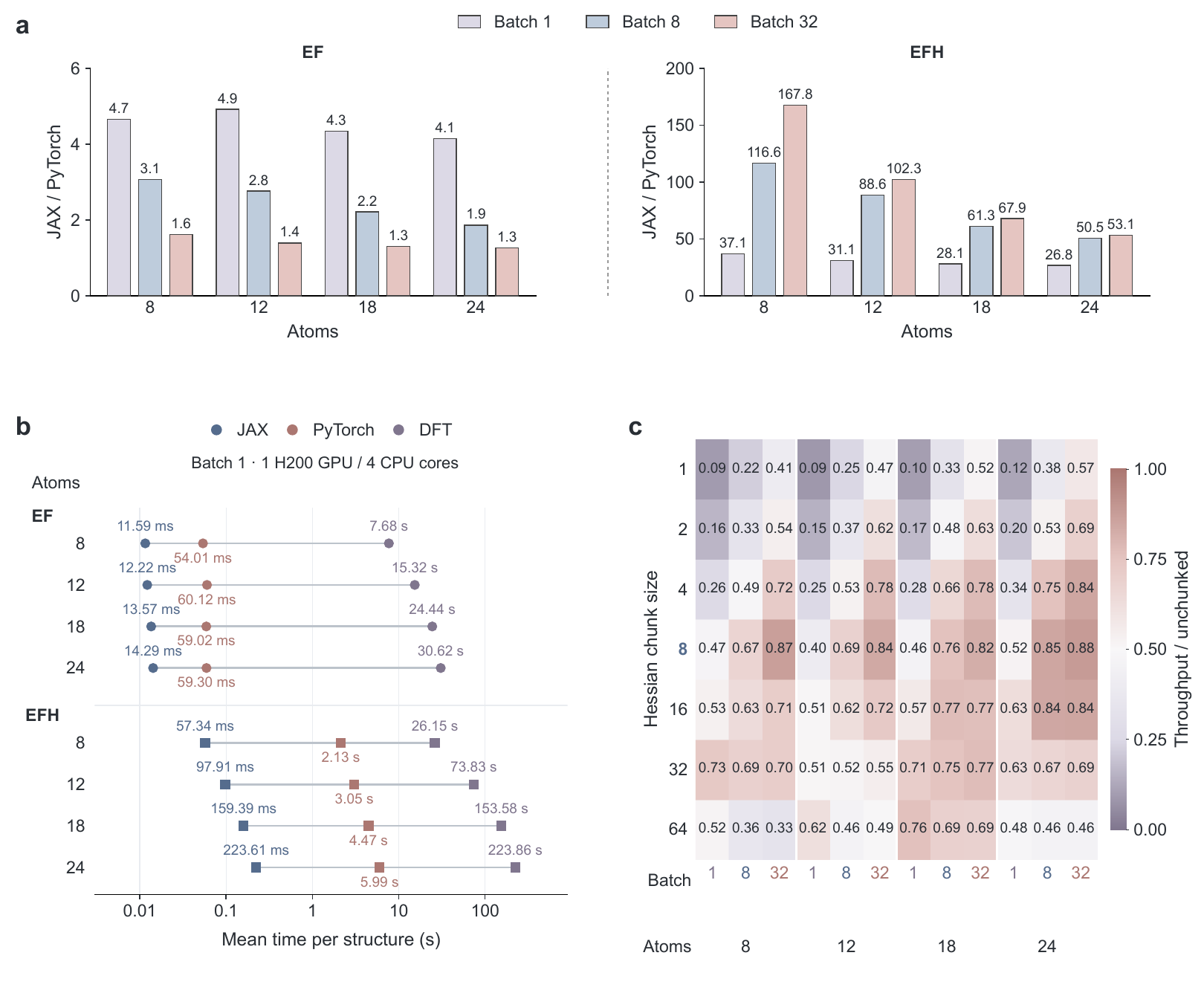}
\caption{Inference performance of DPA3-Omol-Large at four molecular sizes. EF denotes energy and forces; EFH also includes the full Cartesian Hessian. (a) Ratio of JAX to PyTorch throughput on one NVIDIA H200 GPU at batch sizes of 1, 8, and 32 (Tables~S9 and~S10); EF and EFH use separate linear scales. (b) Mean wall time per structure for JAX and PyTorch at batch size 1 on one H200 and for B3LYP/6-31+G(d) on four Intel Xeon Gold 6530 cores (Table~S11). All three methods evaluated the same 32 geometries at each atom count. Circles and squares denote EF and EFH, respectively. DFT timings cover individual Gaussian~16 gradient or analytic frequency jobs. (c) JAX E/F/H throughput for Hessian row blocks of width $c=1$--$64$, divided by the unchunked throughput at the same atom count $N$ and batch size (Tables~S12--S15); each block compiles a vectorized pass over $c$ rows, so partial final blocks and $c>3N$ entries include padded row evaluations. The block size of 8 used for JAX E/F/H in (a,b) is highlighted. All GPU timings follow warm-up.}
\label{fig:inference}
\end{figure}}

\subsection{HARP for Efficient Reaction Path Searches}
\label{sec:model}

Exploring many candidate reaction paths requires repeated evaluations of forces along each path and of local curvature near candidate transition states. We developed the Hessian-aware reactive potential (HARP) to obtain both quantities from a single energy surface (Figure~\ref{fig:workflow}). Starting from DPA3-Omol-Large,\cite{Zhang2026DPA3} we trained the potential on energies, forces, and Cartesian Hessians for reactive configurations in HORM.\cite{Cui2026HORM} The reference Hessians constrain the curvature of the learned surface, and automatic differentiation in JAX\cite{Bradbury2018JAX} gives the forces and Hessian at each geometry from the predicted energy. We used the forces to search for reaction paths and the Hessians to refine candidate transition states and trace their connections. Density functional theory (DFT) optimization, bidirectional intrinsic reaction coordinate (IRC) calculations, and characterization of the resulting minima then established which reactants and products each transition state connects.

\WorkflowFigure

To assess the contribution of Hessian supervision, we compared two HARP models trained on the same structures using either energies and forces (EF) or energies, forces, and Hessians (EFH). Including Hessians reduced the mean absolute error (MAE) in Hessian elements from 4.37 to 0.92~\kcalmol{}~\AA$^{-2}$ on 10,000 Transition1x structures and from 4.54 to 1.62~\kcalmol{}~\AA$^{-2}$ on 59,928 RGD1 structures from the official HORM evaluation sets (Figure~\ref{fig:benchmark}a).\cite{Cui2026HORM} Among conservative models whose forces and Hessians are exact derivatives of a scalar energy, HARP (EFH) lowers the Transition1x Hessian MAE from the best reported autograd value of 3.48 to 0.92~\kcalmol{}~\AA$^{-2}$ (force MAE 0.83 to 0.38~\kcalmol{}~\AA$^{-1}$); models that predict forces or Hessians directly reach lower Transition1x force (0.24~\kcalmol{}~\AA$^{-1}$) and Hessian (0.46~\kcalmol{}~\AA$^{-2}$) MAEs\cite{Cui2026HORM,Burger2026HIP} but are nonconservative, and HARP (EFH) gives the lowest errors across all three metrics on RGD1. The vibrational frequency MAE fell from 59.14 to 37.32~cm$^{-1}$ across 41,353 Hessian-QM9 molecules (Figure~\ref{fig:benchmark}b).\cite{Williams2025HessianQM9} Across 40,239 molecules in the thermochemical benchmark, the MAE in the vibrational contribution to the Gibbs energy at 298.15~K fell from 5.31 to 3.67~\kcalmol{} (Figure~\ref{fig:benchmark}c). For this quantity, fine-tuning on energies and forces alone did not improve on the pretrained model (5.17~\kcalmol{}); the improvement required the Hessian labels. At the reference geometries of 287 reactions, the EF and EFH models gave similar errors in forward electronic barriers, with MAEs of 0.334 and 0.318~\kcalmol{}, respectively (Figure~\ref{fig:benchmark}d). Hessian supervision thus improved the description of local curvature while retaining the accuracy of the relative energies at these geometries. Across the 349 validated KHP pathways established below (291 distinct transition structures), Hessian supervision reduced the transition state Hessian MAE from 8.30 to 2.64~\kcalmol{}~\AA$^{-2}$ and the MAE in TS--reactant electronic energy differences from 1.892 to 1.370~\kcalmol{}, evaluated against restricted $\omega$B97X/6-31G(d) references at fixed B3LYP/6-31+G(d) geometries (Supporting Information, Figure~S1 and Table~S5). In paired KHP refinement tests across 300 search tasks, EFH reduced median model transition state iterations from 11 to 7.5, raised KHP connections confirmed by DFT from 42 to 44 for guesses from EFH searches and from 56 to 63 for guesses from EF searches (21--33 distinct pathways across combinations), and shortened DFT transition state optimization time by 17\% (Supporting Information, Section~S2.2, Figure~S2, and Tables~S6--S8).

\BenchmarkFigure

Using DPA3-Omol-Large, the pretrained model from which HARP was fine-tuned, we benchmarked derivative evaluation in our JAX implementation against the native sequential Hessian evaluation by rows in the DeePMD-kit PyTorch backend (Supporting Information, Section~S3.1). On one NVIDIA H200 GPU, JAX achieved higher throughput than PyTorch at all four molecular sizes tested, both for energies and forces alone and for evaluations that included the full Hessian (Figure~\ref{fig:inference}a). To measure latency on individual structures at the size of 3-hydroperoxypropanal, we evaluated 32 structures of 12 atoms each, one at a time. After warm-up, JAX and PyTorch required an average of 12.2 and 60.1~ms per structure, respectively, for energies and forces, compared with 15.3~s for B3LYP/6-31+G(d) on four CPU cores (Figure~\ref{fig:inference}b). Including the full Cartesian Hessian increased these times to 97.9~ms, 3.05~s, and 73.8~s, respectively. To bound peak GPU memory and allow a single compiled export to serve variable atom counts, the JAX implementation evaluates the Hessian in blocks of $c$ Cartesian rows, padding any partial final block to $c$ rows. Small blocks incur repeated launch overhead whereas large blocks ($c=32$ or $64$, including $c>3N$) evaluate padded rows; blocks of eight rows balance both effects, retaining 82--88\% of the unchunked throughput at batch size 32 across all four molecular sizes (Figure~\ref{fig:inference}c) while matching unchunked Hessians within float32 roundoff (Table~S16). In the KHP searches with HARP, transition state refinement, frequency analysis, and IRC tracing required an average of 336--397 Hessian evaluations per timed candidate across the three search methods, corresponding to 32--41~s of Hessian service time per candidate (Table~S19). Across the 1,329 candidate groups entering DFT validation, the HARP workflow averaged 461~s per group (391~s for pathway search and 70~s for transition state refinement, vibrational screening, and IRC tracing), compared with 9,279~s of cumulative DFT validation time on four CPU cores per group (Table~S20). The model stages on one GPU thus required roughly one-twentieth of the DFT validation wall time while supplying transition state guesses that converged in a median of five DFT optimization steps.

\InferenceFigure

\subsection{Exploring the Unimolecular Reaction Pathways\\of 3-Hydroperoxypropanal}
\label{sec:khp}

We selected KHP to test HARP in a system with a chemically diverse and well-characterized reaction landscape. Two published inventories provide complementary tests of the search. Grambow and coworkers\cite{Grambow2018KHP} characterized elementary reactions originating from KHP, while the 2021 YARP network of Zhao and Savoie\cite{Zhao2021YARP} also includes products reached through intermediates. Together, these inventories allow us to assess which known reactions the search recovers and whether products that a network reaches only through intermediates can also form directly from KHP.

All the algorithms examined by Grambow and coworkers located the lowest-energy channel, yet each recovered only part of the reaction set obtained by combining their results.\cite{Grambow2018KHP} We therefore applied three complementary methods to a common set of candidate transformations. The nudged elastic band (NEB) method\cite{Henkelman2000CINEB} and the double-ended growing string method (DE-GSM)\cite{Zimmerman2013GSM} searched between optimized KHP and candidate product geometries. The single-ended growing string method (SE-GSM)\cite{Zimmerman2015SEGSM} started from KHP and followed instructions specifying which bonds to form or break.

YARP enumeration of up to three deleted and three added connectivity edges gave 25,849 candidate topologies. Geometry checks, model endpoint optimization, and reassignment and deduplication of the optimized endpoints yielded 7,271 mapped reactant--product pairs, with connectivity free to change during optimization and subsequent pathway refinement. Model transition state refinement, frequency analysis, and bidirectional IRC calculations on the search outputs gave 1,329 groups of candidate paths, all of which entered DFT validation. DFT validation connected 804 groups directly to KHP, and deduplication gave 349 distinct pathways to 81 product identities on the restricted singlet surface (Table~\ref{tab:search-coverage} and Supporting Information, Figure~S4 and Table~S21). These product identities retain electronic and stereochemical distinctions and fall into 73 families defined by atomic connectivity. The pathways pass through 291 saddle points that are distinct up to reflection, with 58 enantiomeric pairs, and start from 22 KHP conformer families spanning 2.09~\kcalmol{} (Supporting Information, Section~S4.2, Figure~S5, and Table~S22). Characterization on the gas-phase restricted singlet surface encompasses closed-shell rearrangements together with singlet \ce{O2} elimination (F48) and four heterolytic families yielding separated ion pairs (R31, F2, N05, and N10; Section~S4.2), whereas open-shell radical channels such as O--O homolysis lie outside this spin manifold.

Across the 349 pathways, DFT optimization shifted the initiating HARP transition structures by a median all-atom RMSD of 0.135~\AA{} (heavy-atom 0.089~\AA{}) and converged in a median of five optimization steps (interquartile range 4--7; 89.7\% within ten steps; Supporting Information, Section~S2.3 and Figure~S3). NEB, DE-GSM, and SE-GSM located 47, 47, and 44 saddle points, respectively, that neither of the other two methods found. All seven distinct saddle points with local electronic barriers below 50~\kcalmol{} were located by at least two methods, whereas saddle points found by only a single method accounted for 28.6\% (22/77) at 50--70~\kcalmol{}, 53.6\% (74/138) at 70--90~\kcalmol{}, and 60.9\% (42/69) at or above 90~\kcalmol{} (Supporting Information, Table~S21).

\begin{table}[tbp]
\caption{Complementary coverage of the three pathway search methods}
\label{tab:search-coverage}
\centering
\begin{tabular}{lrrrr}
\toprule
Search method & Pathways & Saddle points & Exclusive saddle points & Product identities\\
\midrule
NEB & 196 & 177 & 47 & 68\\
DE-GSM & 185 & 170 & 47 & 63\\
SE-GSM & 199 & 176 & 44 & 66\\
Combined & 349 & 291 & --- & 81\\
\bottomrule
\end{tabular}
\begin{minipage}{\linewidth}\footnotesize
Counts refer to pathways confirmed by restricted singlet DFT calculations to connect directly to KHP. Saddle points are counted up to reflection, merging 58 enantiomeric pairs of transition structures. A method is credited with a saddle point when one of its model candidates belongs to a candidate group linked to that DFT saddle point. Groups are defined by heavy-atom RMSD, so a credited candidate can differ from the DFT structure in hydrogen positions (Supporting Information, Section~S4.1). Method memberships overlap; exclusive saddle points were located by only the indicated method. Combined counts use the deduplicated union.
\end{minipage}
\end{table}

The Grambow inventory contains 73 reference channels forming distinct products across 54 connectivity families; our searches reached 46 of these families, covering 65 of the 73 channels, and identified 27 further families absent from that inventory (Figure~\ref{fig:coverage}a; Supporting Information, Table~S23). Against the 104 products in the 2021 YARP network,\cite{Zhao2021YARP} our searches recovered all 16 products with a published direct edge from KHP and reached 17 additional YARP products in a single elementary step that appear only downstream of intermediates in YARP: 11 shared with the Grambow inventory and six absent from it, connected here by eight validated DFT pathways (Figure~\ref{fig:coverage}c). The remaining 21 families absent from the Grambow inventory have no connectivity match in the 2021 YARP network. Incorporating the 85 entries of the SC-AFIR inventory of Maeda and Harabuchi\cite{Maeda2019AFIR} adds 18 further families to the 81 families in the union of the Grambow inventory and this work (99 families in total) and accounts for 16 of those 27 additional families, including four of the six downstream YARP shortcuts.

Comparing our Gibbs barriers for direct reaction at 298.15~K ($\Delta G^\ddagger_{298}$) with the highest $\Delta G^\ddagger$ of an individual step along each published B3LYP/6-31+G(d) YARP route (Supporting Information, Table~S23)\cite{Zhao2021YARP} shows that concerted reaction is 8.3--21.4~\kcalmol{} lower in four of the 11 families shared with Grambow: Korcek cleavage to acetaldehyde and formic acid (F0, P0; $\Delta E^\ddagger=38.80$ and $\Delta G^\ddagger_{298}=38.93$ versus $48.02$~\kcalmol{} along $0\to14\to72$), fragmentation to ketene, formaldehyde, and water (F18, P20; $\Delta E^\ddagger=50.96$ and $\Delta G^\ddagger_{298}=45.58$ versus $66.97$~\kcalmol{} along $0\to14\to61$), F51 ($-14.0$~\kcalmol{}), and F21 ($-8.3$~\kcalmol{}). Barriers are similar in F35 ($56.85$ versus $58.68$~\kcalmol{}), whereas the remaining six shared families ($+4.2$ to $+21.4$~\kcalmol{}) and all six families absent from the Grambow inventory (Figure~\ref{fig:coverage}c; $\Delta E^\ddagger=77.16$--$114.26$ and $\Delta G^\ddagger_{298}=75.14$--$110.25$ versus $56.51$--$94.96$~\kcalmol{}) lie above the highest step along the published routes. The route with the lowest reported barrier to YARP product 31 passes through intermediate 12 ($0\to12\to31$; step $\Delta G^\ddagger$ of 70.4 and 42.2~\kcalmol{}), whereas P213 yields \ce{HOCH2OOCH=CH2} (F57) in one elementary step with $\Delta E^\ddagger=88.58$~\kcalmol{} ($\Delta G^\ddagger_{298}=87.42$~\kcalmol{}) and reproduces the SC-AFIR2 saddle point TS179 (all-atom RMSD below 0.001~\AA).\cite{Maeda2019AFIR} For YARP product 71, glyoxal and methanol (F60), the published route passes through two intermediates ($0\to8\to9\to71$; step $\Delta G^\ddagger$ of 52.6, 50.4, and 69.3~\kcalmol{}), whereas P232 connects KHP to this product pair in a single step with $\Delta E^\ddagger=93.68$~\kcalmol{} ($\Delta G^\ddagger_{298}=87.85$~\kcalmol{}); this product graph has no match in the Grambow or SC-AFIR inventories. Additional pathways outside the Grambow inventory illustrate the range of rearrangements: P63 (F36, another downstream YARP product, 126; Figure~\ref{fig:coverage}c) retains the carbon chain and the hydroperoxy group while converting the aldehyde to a hydroxymethyl group and forming a C=C bond at the opposite end of the chain to yield \ce{HOCH2CH=CHOOH}, whereas P112 (F49, absent from the YARP inventory) cleaves the carbon chain and forms two C--O bonds to yield ethylene and a three-membered peroxide ring bearing a hydroxyl group.

Nine of the 27 families absent from the Grambow inventory also have no product graph match in the SC-AFIR or 2021 YARP inventories. One of these, N06, reproduces a reaction independently identified by Koerstz and coworkers (Supporting Information, Section~S4.3).\cite{Koerstz2021KHP} The remaining eight families are shown in Figure~\ref{fig:coverage}b (Supporting Information, Table~S24). Apart from F28, whose transition state matches an archived SC-AFIR2 saddle point (discussed below), the other seven pass through previously unreported saddle points that largely retain the weak O--O bond during skeletal reorganization or hydrogen transfer. Regioselective engagement of the two hydroperoxy oxygens yields distinct high-energy valence isomers: in F62, 1,3-cyclization to cyclopropanone transfers the aldehydic hydrogen to the terminal oxygen O11 rather than the internal oxygen O8, extruding oxywater (\ce{H2O^+-O^-}; reverse electronic barrier 39.3~\kcalmol{}) instead of \ce{H2O2}, whereas in F50 and F56, C--C cleavage couples with nucleophilic capture by O8 to form acyclic and oxetane $O$-oxides trapped by reverse barriers of 70.3 and 37.0~\kcalmol{}, respectively. In F34, $\gamma$-hydrogen transfer to the carbonyl oxygen accompanies C1--C3 scission to release singlet \textit{trans}-hydroxymethylene (\ce{HCOH}) and vinyl hydroperoxide, contrasting with R70, in which C1--C3 scission transfers hydrogen to carbon to form \ce{CO}. In N04, concerted \ce{H2} elimination across C3--H and O11--H closes the uncharged 1,2-dioxetane-3-carbaldehyde ring (reverse barrier 66.0~\kcalmol{}), while F48 and F58 represent closed-shell singlet \ce{O2} elimination and a high-energy three-membered oxonium ylide. Because heuristic templates omit such dipolar or carbene isomers and single-ended force pushing preferentially cleaves the weak O--O bond, anchoring double-ended searches at enumerated topologies was essential for locating them; NEB alone found F56, F58, and F62, as well as the lower F34 saddle point.

All 27 families absent from the Grambow inventory lie at high local electronic barriers: the lowest is 61.9~\kcalmol{} (N06), and the eight families in Figure~\ref{fig:coverage}b span 74.4--141.9~\kcalmol{}, compared with 35.3~\kcalmol{} for the lowest channel located here and a median of 78.2~\kcalmol{} over all 349 pathways. Zero-point corrections computed from the DFT frequencies lower the local barriers by a median of 4.4~\kcalmol{} (range 0.4--9.2~\kcalmol{}) and do not reverse this ordering (Supporting Information, Section~S4.4). Because their barriers lie well above low-energy KHP channels and O--O homolysis, these newly mapped product families probe completeness of elementary steps on the closed-shell surface rather than thermal branching; kinetically relevant variations instead emerge among alternative saddle points to shared products.

\CoverageFigure

\subsection{Alternative Pathways to Shared KHP Products}
\label{sec:alternative-pathways}

A product can be recovered without recovering the saddle point reported for it. To determine which reported saddle points our searches recovered, we compared transition state geometries under a common mapping of the reactant and product atoms (Table~S25). Of the 64 reference channels with atom mappings available for structural comparison,\cite{Grambow2018KHP} 42 had a transition state that matched a structure in our searches, corresponding to 57 matching pathways here (Table~S25). The 57 matching pathways reproduce the reported barriers with a median absolute deviation of 0.42~\kcalmol{}, so the two inventories can be compared directly. Among the seven reference channels with local barriers below 51.4~\kcalmol{}, all six with available atom mappings were strictly matched; the product of the seventh, R10 (50.1~\kcalmol{}), lay outside the 7,271 mapped reactant--product pairs entering the searches. The 22 unmatched channels typically lie at higher barriers (median 78.2 versus 72.2~\kcalmol{} for matched channels). For 15 of the 22, our searches reached the same product family through a different saddle point. A broader comparison of saddle point geometries alone, with a 0.05~\AA{} threshold, finds SC-AFIR counterparts for 203 of the 291 distinct saddle points, all with all-atom RMSD below 0.005~\AA.\cite{Maeda2019AFIR} Of the remaining 88, 80 also have no strict match in the Grambow inventory, and in 24 of the 73 product families the lowest saddle point located here is one of these 80.

Grouped by net changes in endpoint bond order ($b_mf_n$, which can exceed the initial limit of three connectivity edge changes during endpoint and pathway optimization; Figure~\ref{fig:alternatives}a), the 282 distinct saddle points leading to the 65 previously reported product families comprise 210 with Grambow or SC-AFIR counterparts and 72 that are newly resolved here; one additional SC-AFIR transition state match occurs in F28 (P37, matching SC-AFIR2 TS463 within 0.0002~\AA{}), whose \ce{HC^-=O^+OH} product has an O--O distance of 1.60~\AA{} exceeding the covalent radius cutoff used in SC-AFIR (Supporting Information, Sections~S4.3 and~S5.1). The 72 unmatched saddle points lie at higher local electronic barriers than the 210 matched ones (median 89.2 versus 75.0~\kcalmol{}), while similar reaction energies span a wide range of forward barriers across both groups (Figure~\ref{fig:alternatives}b) and within individual product families. In total, 299 of the 349 paths lead to 46 connectivity families shared with the Grambow inventory (Figure~\ref{fig:alternatives}c). For example, the six paths yielding acetaldehyde and formic acid have local electronic barriers ranging from 38.80 to 74.74~\kcalmol{}, each measured from its own optimized KHP reactant conformer. Across the entire network, 47 families are reached through two or more distinct saddle points. The barrier range within each family has a median of 5.0~\kcalmol{} (interquartile range 1.7--17.1~\kcalmol) and exceeds 10~\kcalmol{} in 18 families (Supporting Information, Section~S5.2 and Table~S26). Because all reactant conformers lie within 2.09~\kcalmol{} of one another, ranges larger than this reflect differences between the saddle points rather than between the starting structures. Against the lowest barriers reported across methods in the reference inventory,\cite{Grambow2018KHP} the lowest local barrier located here agrees within 1~\kcalmol{} in 34 of the 46 shared families, lies 1.0--16.8~\kcalmol{} lower in five (including R40, R33, and R70 examined below), and is 1.2--9.3~\kcalmol{} higher in the remaining seven. Two comparisons with the reference table reflect offsets between published KinBot\cite{VandeVijver2020KinBot} barriers and the same reference transition structures reoptimized under our protocol (Supporting Information, Section~S5.2): in R70 (F37), our lowest pathway P132 (80.63~\kcalmol{}) lies 3.17~\kcalmol{} below the published KinBot value (83.80~\kcalmol{}) and 6.09~\kcalmol{} below P207 (86.72~\kcalmol{}), our reoptimized counterpart of that KinBot saddle point; in R73 (F6), our lowest pathway P192 (64.28~\kcalmol{}) lies 0.88~\kcalmol{} above the published KinBot barrier (63.40~\kcalmol{}) yet 5.64~\kcalmol{} below P215 (69.92~\kcalmol{}), the reoptimized strict match to the KinBot transition structure.

The R40 cyclization shows how differently ring closure and hydrogen transfer can progress at two saddle points leading to the same product family (Figure~\ref{fig:alternatives}d). P103 reproduces the reference transition state geometry and gives a local electronic barrier of 93.65~\kcalmol{}, close to the reported 93.80~\kcalmol{}.\cite{Grambow2018KHP} The local barrier for P222 is 76.96~\kcalmol{}, 16.69~\kcalmol{} below that of P103 at the same level of theory, or 15.33~\kcalmol{} after zero-point correction. Neither P222 nor P103 has a counterpart in the SC-AFIR archive. Stability tests found stable restricted solutions for both pathways (Supporting Information, Table~S27). At the P222 saddle point, the distance from the migrating hydrogen to the accepting oxygen is shorter than in P103 (1.03 versus 1.38~\AA), while the carbon atoms closing the ring remain farther apart (2.30 versus 1.76~\AA). Hydrogen transfer is therefore more advanced and ring closure less advanced at P222 than at P103.

Eleven of the 12 saddle points in family F13 form 2-(hydroperoxymethyl)oxirane by the R33 mechanism, a 1,2-hydrogen shift from C3 to C1 coupled with O2--C3 ring closure (Figure~\ref{fig:alternatives}e; Supporting Information, Figure~S6). The two forming bonds have similar lengths across these transition states (1.12--1.17~\AA{} for C1--H and 2.25--2.34~\AA{} for O2--C3), while the breaking C3--H bond spans 1.92--2.15~\AA. Their local electronic barriers range from 79.44 to 87.47~\kcalmol{}. P239 reproduces the R33 transition structure reported by Grambow and coworkers (all-atom RMSD of 0.006~\AA{}) and gives a local barrier of 84.57~\kcalmol{}, close to the reported value of 85.30~\kcalmol{}.\cite{Grambow2018KHP} P116 is the only one of the eleven saddle points with a hydrogen bond from the hydroperoxy group to the oxygen that closes the ring. Its local electronic barrier of 79.44~\kcalmol{} is about 3.2~\kcalmol{} below the next lowest barrier, 82.65~\kcalmol{} for P171. Along P116, the H12$\cdots$O2 distance shortens from 1.90~\AA{} in the reactant conformer to 1.70~\AA{} at the transition state. The corresponding distance is 5.64~\AA{} at P239 and at least 2.64~\AA{} at the other nine saddle points. Neither P116 nor P239 has a counterpart in the SC-AFIR archive. Relative to P239, the P116 reactant is lower in electronic energy by 1.71~\kcalmol{} and its transition state by 6.84~\kcalmol{}, giving P116 a local electronic barrier 5.13~\kcalmol{} lower than that of P239 (4.76~\kcalmol{} after zero-point correction). 

Fixed geometry unrestricted Kohn--Sham (UKS) calculations test the electronic energy ordering of P116, P171, and P239 after relaxation of the spin restriction (Supporting Information, Tables~S27 and~S28). At the RKS transition structures, stable UKS solutions lower the electronic energies by 2.12, 4.41, and 5.31~\kcalmol{}, respectively; the three reactant solutions retain their RKS energies. The resulting $E(\mathrm{TS})-E(\mathrm{R})$ values at the RKS geometries are 77.32, 78.24, and 79.26~\kcalmol{}. P116 thus retains the lowest value, while its separation from P171 and P239 decreases from 3.20 and 5.13 to 0.92 and 1.93~\kcalmol{}.

On the RKS surface, the two lowest vibrational frequencies are higher at P116 than at P239 (129 and 194~cm$^{-1}$ versus 71 and 103~cm$^{-1}$), and the vibrational entropy of P116 is lower by 7.3~cal~mol$^{-1}$~K$^{-1}$ at 800~K. For pathways drawing on a common pool of equilibrated reactant conformers, the 6.84~\kcalmol{} difference between the transition states sets the electronic contribution to their relative rates. This entropy difference offsets part of the electronic advantage of P116, and the P116/P239 rate ratio estimated by harmonic transition state theory with Wigner corrections falls from 7.1 at 600~K to 1.7 at 800~K. Across shared product families, alternative saddle points thus reshape barrier orderings either through large changes in the synchronicity of bond formation, as in R40, or through more modest stabilization from intramolecular hydrogen bonding of a spectator hydroperoxy group, which narrows upon spin relaxation and is partially offset by vibrational entropy at elevated temperatures, as in R33.

\AlternativeFigure

\subsection{Hydrogen Donor and Conformation in the R70 Channel}
\label{sec:hydrogen-transfer}

In R33, the hydroperoxy group takes no part in the bond changes. In the R70 channel, which yields CO and ethyl hydroperoxide, it can also supply the hydrogen incorporated at carbon, so the saddle points differ both in conformation and in the hydrogen donor. This channel therefore allows the two sources of barrier spread within a product family to be compared directly. Nine of the 349 pathways belong to R70 and cleave the C1--C3 bond. Following the aldehydic hydrogen H$_A$ and the hydroperoxy hydrogen H$_B$ (H12) from each reactant to its product shows that eight pathways transfer H$_A$ from C1 to C3 while H$_B$ remains bonded to O11 (direct transfer). In the remaining pathway, P207, O11 accepts H$_A$ from C1 and transfers H$_B$ to C3 (relay transfer; Figure~\ref{fig:r70}a). The local electronic barriers of the eight direct pathways span 80.63--87.64~\kcalmol{}, and that of P207, 86.72~\kcalmol{}, lies within this range. After zero-point correction the direct pathways span 76.67--83.80~\kcalmol{} and P207 lies at 81.30~\kcalmol{} (Supporting Information, Figure~S7 and Table~S29). Reorienting the hydroperoxy group within direct transfer and changing the hydrogen donor to a relay mechanism therefore produce comparable changes in barrier. Among the direct pathways, the barrier tracks the position of the hydroperoxy oxygen relative to the migrating hydrogen. The two with O11$\cdots$H$_A$ distances near 1.8~\AA{} at the transition state have the lowest barriers (80.63 and 81.24~\kcalmol{}), whereas the four with distances above 4~\AA{} lie at 84.32--87.64~\kcalmol{} (Table~S29). We compare the lowest direct pathway, P132, with P207, which changes the donor, and with the highest direct pathway, P66, which keeps the donor but places the hydroperoxy group away from the migrating hydrogen.

The P207 transition state matches the R70 saddle point reported by Grambow and coworkers,\cite{Grambow2018KHP} with an all-atom RMSD of 0.0024~\AA{}. The direct pathway reported by Zhao and Savoie in the YARP network\cite{Zhao2021YARP} shares the hydrogen migration pattern of P132, although the minimum all-atom RMSD between the two transition states is 1.69~\AA{} (Supporting Information, Table~S30). In the archive of Maeda and Harabuchi,\cite{Maeda2019AFIR} TS124 from the SC-AFIR1+ search matches P132 (RMSD 0.0004~\AA{}), and TS308 from SC-AFIR2 matches P207 (RMSD 0.0023~\AA{}). In total, eight of the nine R70 saddle points have SC-AFIR counterparts.

Both DFT and coupled cluster calculations place the direct transition state P132 lower in electronic energy than the relay transition state P207 and the reoriented direct transition state P66 (Figure~\ref{fig:r70}a and Supporting Information, Figure~S8a). At the B3LYP/6-31+G(d) level, the P132 transition state lies 5.23~\kcalmol{} below P207 (Supporting Information, Table~S31), matching the 5.23~\kcalmol{} electronic separation in the SC-AFIR archive (archived local barriers of 81.75 and 86.72~\kcalmol{} from their respective reactant conformers; Section~S6.1).\cite{Maeda2019AFIR} Here, P132 starts from a KHP conformer 0.86~\kcalmol{} higher in electronic energy than that of P207, giving local DFT electronic barriers of 80.63~\kcalmol{} for P132 and 86.72~\kcalmol{} for P207 (6.09~\kcalmol{} lower for direct transfer), with advantages of 4.64 and 4.44~\kcalmol{} after zero-point and 298.15~K Gibbs corrections, respectively (Table~S32). In P66, the transition state and reactant lie 7.13 and 0.12~\kcalmol{} above those of P132 at the DFT level, giving a local barrier of 87.64~\kcalmol{}, 7.01~\kcalmol{} higher than P132 (7.13~\kcalmol{} after zero-point correction). At the same DFT geometries, both RCCSD(T) and UCCSD(T) with cc-pVTZ place P132 below the other two pathways in local electronic barrier (Supporting Information, Tables~S32--S34). RCCSD(T) gives barriers of 80.51, 86.72, and 88.46~\kcalmol{} for P132, P66, and P207, respectively; UCCSD(T) gives 82.21, 88.48, and 88.46~\kcalmol{}. The P66 minus P132 barrier increment is nearly unchanged between the two references (6.21 and 6.27~\kcalmol{}), whereas the P207 minus P132 increment is 7.95 and 6.24~\kcalmol{}, respectively. For both direct transition states, independent UB3LYP calculations converge to the stable closed-shell solution (Table~S27), whereas their UHF references are broken-symmetry ($\langle S^2\rangle=0.51$ for P132 and $0.50$ for P66). The two coupled cluster treatments coincide at P207 and all six reactant and product minima, where the UHF solutions reduce to RHF.

Natural bond orbital analysis shows donation from an O11 lone pair into $\sigma^*(\mathrm{C1{-}H}_A)$ in both the P132 and P207 transition states, indicating that the hydroperoxy group participates in electronic reorganization around the aldehydic hydrogen in both transfer modes (Figure~\ref{fig:r70}b). In P132, O11 retains its bond to H$_B$ while H$_A$ migrates toward C3, with an O11$\cdots$H$_A$ distance of 1.77~\AA{} and a second-order donation energy of 25.02~\kcalmol{} (Supporting Information, Table~S37). In P207, O11 also acts as the acceptor for H$_A$, with an O11$\cdots$H$_A$ distance of 1.61~\AA. The C1--H$_A$ distances remain similar, at 1.13 and 1.16~\AA{}, respectively. Thus, despite comparable elongation of the original C1--H$_A$ bond, the two pathways have developed different geometries for hydrogen acceptance, directed toward C3 in P132 and O11 in P207. P66 provides a direct pathway in which this contact is absent. Its forming C3--H$_A$ distance (1.80~\AA) is nearly that of P132, but the hydroperoxy group is rotated away (O11$\cdots$H$_A$ 4.44~\AA), and the O11 lone pair donation into $\sigma^*(\mathrm{C1{-}H}_A)$ falls below the 0.50~\kcalmol{} printing threshold (Figure~S8b). P66 also reaches its saddle point at a shorter C1--C3 distance (2.13 versus 2.19~\AA) with a shorter C1--H$_A$ bond (1.09 versus 1.13~\AA). These second-order estimates track donor--acceptor orbital overlap across the three transition structures; their energetic impact on the barrier is resolved by the fragment decomposition below.

At comparable C1--C3 distances, the relay transition state exhibits a lower C1--C3 Wiberg bond index and a higher bond index for the forming C3--H bond (Figure~\ref{fig:r70}c). The C1--C3 distances are 2.19~\AA{} in P132 and 2.20~\AA{} in P207, with bond indices of 0.606 and 0.351, respectively. The forming C3--H$_A$ bond in P132 has a length of 1.81~\AA{} and a bond index of 0.075. In P207, the forming C3--H$_B$ bond has a length of 1.31~\AA{} and a bond index of 0.467, while the O11--H$_B$ bond has an index of 0.308. The difference between the indices for C3--H$_B$ (0.467) and O11--H$_A$ (0.130) indicates unequal development of the two forming bonds at the relay transition state.

\RSeventyFigure

To relate these structural differences to the barriers, we decomposed the electronic energy changes into fragment and interaction contributions.\cite{Ess2007Distortion,Bickelhaupt2017ASM} The system was partitioned into fragment A, comprising C1, O2, and H$_A$, and fragment B, comprising the remaining nine atoms, and this assignment was kept fixed along each IRC (Figure~\ref{fig:r70-fragment-energies}a). Fragment B contains the hydroperoxy group and the hydrogen acceptor C3. The C1--C3 bond breaks across the fragment boundary in both pathways. The bond forming across this boundary is C3--H$_A$ in P132 and O11--H$_A$ in P207. Both fragments are neutral doublets with opposite spin orientations. We compare the fragment and interaction energy changes from each pathway's own reactant geometry. Along P132, the fragment A energy change reaches 25.84~\kcalmol{} at a C1--C3 distance of approximately 2.14~\AA{}, accompanied by an increase in the O2--C1--H$_A$ angle to approximately $179^\circ$, and then falls to 18.94~\kcalmol{} at the transition state. By comparison, the fragment A energy change for P207 is 7.57~\kcalmol{} at its transition state (Figure~\ref{fig:r70-fragment-energies}b). Fragment B shows the opposite trend: its energy decreases over the later part of P132 to $-2.76$~\kcalmol{} at the transition state, whereas P207 reaches 12.98~\kcalmol{} (Figure~\ref{fig:r70-fragment-energies}c).

From each reactant minimum to its transition state, the interaction energy increases by 64.45~\kcalmol{} for P132 and 66.16~\kcalmol{} for P207 (Figure~\ref{fig:r70-fragment-energies}d). Adding the corresponding fragment energy changes gives local electronic barriers of 80.63 and 86.72~\kcalmol{}, respectively (Figure~\ref{fig:r70-fragment-energies}e).

sobEDA\cite{Lu2023sobEDA} resolves the interaction energy change into electrostatic, exchange--repulsion ($E_x+E_\mathrm{rep}$), orbital, and DFT correlation terms (Figure~\ref{fig:r70-fragment-energies}f--i). The orbital term is the total electronic relaxation from the frozen fragment state to the final closed-shell state, including reorganization of spin density as well as orbital polarization and charge redistribution. Near the two transition states, H$_A$ approaches C3 along P132 while O11--H$_B$ remains intact; along P207, O11--H$_B$ elongates and C3--H$_B$ shortens as H$_A$ approaches O11. Referenced to their respective reactants, the exchange--repulsion term decreases by 18.06~\kcalmol{} more for P132 than for P207 at their transition states, whereas the orbital term rises by 18.28~\kcalmol{} more, so the two nearly cancel. The electrostatic and DFT correlation terms contribute $-2.09$ and $+0.15$~\kcalmol{}, respectively, to the P132 minus P207 difference. Together, the four terms give an interaction energy change that is 1.71~\kcalmol{} smaller for P132.

\RSeventyEnergyFigure

\begin{table}[tbp]
\caption{Fragment and interaction contributions to the two R70 barrier increments relative to P132}
\label{tab:r70-decomposition}
\centering
\begin{tabular}{lrr}
\toprule
Contribution & P207 $-$ P132 & P66 $-$ P132\\
 & (relay; donor changed) & (direct; reoriented)\\
\midrule
Fragment A (HCO) energy change & $-11.37$ & $+0.62$\\
Fragment B (rest) energy change & $+15.75$ & $-1.02$\\
Interaction energy change & $+1.71$ & $+7.41$\\
\quad electrostatic & $+2.09$ & $+9.10$\\
\quad exchange--repulsion & $+18.06$ & $-13.04$\\
\quad orbital & $-18.28$ & $+10.18$\\
\quad DFT correlation & $-0.15$ & $+1.17$\\
\midrule
Local electronic barrier & $+6.09$ & $+7.01$\\
Local barrier with ZPE & $+4.64$ & $+7.13$\\
\bottomrule
\end{tabular}
\begin{minipage}{\linewidth}\footnotesize
Values in \kcalmol{} at B3LYP/6-31+G(d). Each entry is the difference between the changes from each pathway's own reactant minimum to its own transition state. Fragment A contains C1, O2, and H$_A$; fragment B contains the remaining nine atoms. The interaction components are sobEDA terms; exchange--repulsion is $E_x+E_\mathrm{rep}$. Components may not sum exactly because of rounding.
\end{minipage}
\end{table}

Measured from each pathway's own reactant minimum, the local electronic barriers of P66 and P207 exceed that of P132 by 7.01 and 6.09~\kcalmol{}, respectively. These similar increases have different energetic origins in the fixed partition into HCO and the rest of the molecule (Table~\ref{tab:r70-decomposition}). P66 and P132 have the same pattern of bond cleavage and formation across this boundary: H$_A$ transfers from C1 to C3, and O11--H$_B$ remains intact within fragment B. P66 places the hydroperoxy group away from the migrating hydrogen. Relative to P132, the interaction energy change is 7.41~\kcalmol{} larger, while the two fragments together contribute $-0.40$~\kcalmol{} to the barrier difference (Supporting Information, Table~S42). P207 changes both the hydrogen donor and the placement of the forming bonds relative to the partition: O11--H$_A$ forms across the boundary, while C3--H$_B$ forms within fragment B as O11--H$_B$ breaks. Because the relay geometry avoids the wide O2--C1--H$_A$ angle opening required for direct transfer from C1 to C3 (Supporting Information, Table~S44), the energy change of HCO is 11.37~\kcalmol{} smaller than in P132, whereas fragment B, which includes the O11$\cdots$H$_B\cdots$C3 rearrangement, has an energy change 15.75~\kcalmol{} larger. In this fixed partition, the relay thus redistributes the energy change between HCO, the remaining fragment, and their interaction. The net fragment contribution accounts for 4.37~\kcalmol{} of the barrier increase, and the interaction energy change contributes a further 1.71~\kcalmol{} (Supporting Information, Tables~S40 and~S41).

For other $\gamma$-ketohydroperoxides, the hydroperoxy group can facilitate keto--enol tautomerization by relaying two hydrogens.\cite{Asatryan2025ICHAT} In R70 decarbonylation, however, direct migration from C1 to C3 already benefits from noncovalent assistance by a hydroperoxy lone pair in P132 without breaking O11--H$_B$, placing the relay pathway near the upper end of the barrier range for direct transfer and giving hydroperoxy conformation and donor identity comparable effects on the barrier.

\subsection{Kinetic Implications of Multiple Saddle Points}
\label{sec:kinetic-implications}

Under harmonic transition state theory with Wigner tunneling corrections and equilibrated KHP conformers at 800~K, five families account for 99.1\% of the total rate on the RKS singlet surface: Korcek ring closure (F39, 78.8\%), dehydration to malondialdehyde and water (F5, 9.8\%), concerted cleavage to acetaldehyde and formic acid (F0, 7.3\%), fragmentation to ketene, formaldehyde, and water (F18, 1.8\%), and hydroperoxy 1,2-hydrogen shift to the oxywater tautomer \ce{O=CHCH2CH2O^+HO^-} (F25, 1.3\%; Supporting Information, Section~S8). Whereas single saddle points dominate F39 and F0 (where the family sum is 1.23 and 1.25 times the leading contribution), summing the 22 distinct saddle points in F5 raises its 800~K rate constant 3.67-fold relative to the leading saddle point P99 (matching Grambow channel R1), with six structures between 51.05 and 54.11~\kcalmol{} each contributing 9.9--26.7\%. Across all 47 families with two or more distinct saddle points, the ratio of the family rate sum to its largest individual contribution has a median of 1.89 and reaches its maximum of 5.25 in F25 across 27 saddle points (Supporting Information, Tables~S26 and~S46). Moreover, in 15 of the 47 families, the largest contributor at 800~K differs from the saddle point with the lowest local electronic barrier (Supporting Information, Figure~S11): in F25, P92 ($\Delta E^\ddagger=52.36$~\kcalmol{}, 20.0\% of the family rate) overtakes P186 ($51.87$~\kcalmol{}, 15.6\%), and in R70 decarbonylation, P226 and P132 contribute 24.9\% and 20.9\% despite P132 lying 2.92~\kcalmol{} lower in local barrier, reflecting differences in the reactant conformer reference and vibrational entropy from low vibrational frequencies (Section~S8).

No single search located the leading saddle point in every family it reached. At 800~K, NEB missed it in 10 of 43 families, DE-GSM in 12 of 45, and SE-GSM in 12 of 44. Stratified by family minimum local barrier, every method recovered the 800~K leading saddle point in all four families below 50~\kcalmol{}, whereas recovery by any individual method across all 73 families declined to 66.7--88.9\% at 50--70~\kcalmol{}, 57.6--66.7\% at 70--90~\kcalmol{}, and 44.4--61.1\% at or above 90~\kcalmol{} (Table~S21). In four distinct families, at least one search yielded a rate sum more than tenfold below that obtained by combining the searches.

To isolate the kinetic effect of newly resolved saddle points, we compared each family rate sum with the subset of reoptimized saddle points strictly matching the Grambow inventory,\cite{Grambow2018KHP} evaluating both sums on our B3LYP/6-31+G(d) free energy scale relative to the equilibrated KHP reactant pool (Supporting Information, Section~S8 and Table~S26). Among the main closed-shell channels at 800~K, additional saddle points raise the family rate relative to the matched reference set by factors of 3.67 in F5 (malondialdehyde plus water, versus R1--R3) and 2.96 in F15 (acrolein plus \ce{H2O2}, versus R74). Ratios exceeding ten occur in five families with local barriers above 60~\kcalmol{} whose 800~K branching fractions lie below $10^{-4}\%$, including R73 (12.5), R70 ($3.9\times10^{2}$ relative to P207), and R40 ($9.1\times10^{3}$ relative to P103, driven by P222 from NEB). Multirotamer,\cite{Vereecken2003Multirotamer} multistructural,\cite{Zheng2011MST,Yu2011MSVTST} and multiconformer transition state theories\cite{Moller2016MCTST} established the importance of summing over torsional conformers of a saddle point for individual reaction classes such as radical and autoxidation hydrogen shifts; extending this principle through automated exploration across a full reaction network simultaneously resolves conformational and distinct mechanistic saddle points across all 73 product families, altering both branching among accessible channels and elementary rate assignments in rearrangements with higher barriers.
\clearpage

\section{Conclusions}
\label{sec:conclusions}
By supervising potential curvature on HORM and evaluating analytic second derivatives in $\sim$0.1~s in JAX, HARP lowered the transition state Hessian MAE across KHP pathways from 8.30 to 2.64~\kcalmol{}~\AA$^{-2}$ relative to energy and force training, shortened paired DFT transition state optimizations by 17\%, and completed candidate search, saddle point refinement, vibrational screening, and bidirectional IRC attribution on one GPU in roughly a twentieth of the DFT validation wall time on four CPU cores, with guesses converging in a median of five DFT steps. Combining three complementary search algorithms on HARP with RKS singlet B3LYP/6-31+G(d) validation established 349 unimolecular pathways connecting 3-hydroperoxypropanal to 81 product identities across 73 connectivity families through 291 distinct saddle points. Whereas multiple algorithms recovered every saddle point below 50~\kcalmol{}, pathways found exclusively by a single search method rose from 28.6\% at 50--70~\kcalmol{} to 60.9\% at or above 90~\kcalmol{}. Seventeen product families assigned only to multistep cascades in the 2021 YARP network of Zhao and Savoie\cite{Zhao2021YARP} were reached directly in one concerted step, lowering $\Delta G^\ddagger_{298}$ by 8.3--21.4~\kcalmol{} below the highest published step barrier in four families shared with the Grambow inventory while lying above the stepwise routes in all six families absent from Grambow.\cite{Grambow2018KHP} Of the 291 saddle points, 80 have no counterpart in either the Grambow inventory or the SC-AFIR archive of Maeda and Harabuchi,\cite{Grambow2018KHP,Maeda2019AFIR} supplying the lowest located saddle point in 24 product families and lowering the R40 cyclization barrier by 16.69~\kcalmol{} (P222 versus P103).

Resolving competing transition states to shared products reveals that noncovalent positioning of the hydroperoxy group governs the lowest activation barriers and rivals covalent changes in hydrogen donor. In R70 decarbonylation to CO and ethyl hydroperoxide, lone pair assistance from the hydroperoxy oxygen makes direct transfer of the aldehydic hydrogen (P132) 6.09~\kcalmol{} lower in local DFT electronic barrier than covalent relay through the hydroperoxy hydrogen (P207), an advantage confirmed at 6.2--8.0~\kcalmol{} by RCCSD(T) and UCCSD(T) calculations and erased when the hydroperoxy group is rotated away during direct transfer in P66 ($+7.01$~\kcalmol{} at DFT; 6.2--6.3~\kcalmol{} at CCSD(T)). Within a fixed HCO/rest partition, the conformational penalty arises primarily from lost interfragment stabilization ($+7.41$~\kcalmol{}), whereas the covalent relay penalty stems mainly from intrafragment reorganization. Even when the hydroperoxy group takes no part in bond cleavage or formation, as in R33 epoxidation, P116 is the sole structure among eleven epoxidation saddle points that donates an intramolecular hydrogen bond to the oxygen closing the ring, lowering the local electronic barrier by 3.20~\kcalmol{} below the next lowest conformer and by 5.13~\kcalmol{} below the reported counterpart P239, an ordering preserved in stable UKS evaluations.

These conformational and mechanistic ensembles directly reshape kinetics at elevated temperatures, showing that neither a single pathway per product nor the minimum electronic barrier alone reliably predicts reactivity. Under harmonic transition state theory with equilibrated reactant conformers and Wigner tunneling corrections at 800~K, summing over distinct saddle points raises family rate constants by a median factor of 1.89 across the 47 families with multiple saddle points, reaching 3.67 in dehydration to malondialdehyde and water (F5, 9.8\% of the singlet rate sum across 22 saddle points) and 5.25 in F25 (\ce{O=CHCH2CH2O^+HO^-}, 1.3\% across 27 saddle points), while altering elementary rate assignments by orders of magnitude in rearrangements with higher barriers such as R40 ($9.1\times10^{3}$ relative to P103) and R70 ($3.9\times10^{2}$ relative to P207). In 15 of the 47 families, including F25 and R70, differences in vibrational entropy and the reactant conformer reference shift the largest 800~K rate contribution to a saddle point above the lowest local electronic barrier, and no single search algorithm recovered the dominant contributor in every family.

More broadly, reactive potentials trained with Hessian supervision extend multistructural and multiconformer kinetic treatments\cite{Vereecken2003Multirotamer,Zheng2011MST,Yu2011MSVTST,Moller2016MCTST} from torsional sampling around individual reaction classes to automated discovery across complete reaction networks and competing mechanistic families. Integrating fast, conservative analytic Hessians with upstream graph enumeration,\cite{Zhao2021YARP,Alfonso2026NBO} generative transition state proposal,\cite{Tuo2026MolGEN,Sun2026ByteCRN,Han2026ReactNexus,Li2026RxnScope} and anharmonic torsional partition functions,\cite{Zheng2011MST,Yu2011MSVTST} while extending Hessian supervision to radical channels and bimolecular reactions, provides a general foundation for kinetic models resolved over full transition state ensembles in autoxidation, atmospheric chemistry, and combustion.

\section{Computational Methods}
\label{sec:methods}

\subsection{Model Training and Benchmarks}

HARP uses the DPA3 architecture and was initialized from DPA3-Omol-Large.\cite{Zhang2026DPA3,Levine2026OMol25} Forces and Hessians were obtained by differentiating the model energy with respect to atomic coordinates in JAX.\cite{Bradbury2018JAX} Training used the Transition1x partition of HORM, with reference energies, forces, and Hessians at the $\omega$B97X/6-31G(d) level.\cite{Cui2026HORM} Excluding structures with any Hessian element above 200~eV~\AA$^{-2}$ in magnitude left 1,725,199 training structures (Supporting Information, Table~S2). The EF and EFH models used the same data and training settings, with Hessian loss weights of zero and one, respectively. Each model was trained with Adam for $10^6$ updates in batches of eight structures and evaluated at its final checkpoint (Supporting Information, Table~S1).

HARP training used eight GPUs. The JAX implementation distributes configurations and arrays indexed by atom through the data and natoms axes of a device mesh, respectively. JAX/XLA inserts the communication required for distributed derivative evaluation and differentiation of the combined loss with respect to the model parameters (Figure~\ref{fig:workflow}b; Supporting Information, Section~S1.1).

Force and Hessian errors on 10,000 Transition1x\cite{Schreiner2022Transition1x} and 59,928 RGD1\cite{Zhao2023RGD1} structures from the official HORM evaluation sets were averaged over Cartesian components within each structure and then equally over structures. The energy correction for the pretrained model was determined from the training data. For 41,353 CHON molecules from the vacuum partition of Hessian-QM9,\cite{Williams2025HessianQM9,Ramakrishnan2014QM9} predicted and reference normal modes were matched by eigenvector overlap after removal of translations and rotations. Zero-point energies and vibrational contributions to enthalpy and Gibbs energy at 298.15~K were compared for the 40,239 molecules whose reference, EF, and EFH vibrational frequencies all exceeded $-50$~cm$^{-1}$. Reaction energies and forward and reverse electronic barriers were evaluated at the fixed reference geometries of all 287 reactions in the original Transition1x test partition.\cite{Schreiner2022Transition1x}

\subsection{Pathway Search and DFT Validation}

YARP enumeration of up to three deleted and three added connectivity edges gave 25,849 candidate topologies.\cite{Zhao2021YARP} UFF geometry checks,\cite{Rappe1992UFF} endpoint optimization on the EFH potential with FIRE in ASE,\cite{Larsen2017ASE,Bitzek2006FIRE} and reassignment and deduplication of the optimized endpoints yielded 7,271 mapped reactant--product pairs. Connectivity was free to change during endpoint optimization, transition state refinement, and IRC following. NEB with IDPP initial paths in MAPLE\cite{Wang2026MAPLE,Smidstrup2014IDPP,Henkelman2000CINEB} and DE-GSM\cite{Zimmerman2013GSM} used these pairs as inputs. SE-GSM\cite{Zimmerman2015SEGSM} used the reactant geometries and prescribed bond changes for the 7,269 pairs with driving coordinates.

Candidate transition states were refined by rational function optimization in MAPLE\cite{Wang2026MAPLE} on the EFH potential. Structures with exactly one projected frequency below $-20$~cm$^{-1}$ were followed in both directions along the intrinsic reaction coordinate (IRC).\cite{Gonzalez1989IRC} Paths connecting KHP to a different product were grouped by joint endpoint atom mapping and a transition state heavy-atom RMSD of at most 0.05~\AA. All 1,329 groups entered DFT validation. Of these, 992 contained at least one candidate whose model IRC met the force criterion in both directions. The other 337 contained only candidates for which at least one direction reached the step limit.

DFT validation of the primary pathway set used Gaussian~16\cite{Frisch2016Gaussian16} at the B3LYP/6-31+G(d) level\cite{Becke1993B3LYP,Lee1988LYP,Frisch1984Basis} without empirical dispersion on the restricted Kohn--Sham (RKS) singlet surface at total charge zero, matching the level of theory of the Grambow, SC-AFIR, and 2021 YARP KHP inventories to enable direct comparison of transition state geometries and barriers.\cite{Grambow2018KHP,Maeda2019AFIR,Zhao2021YARP} HARP, trained on HORM $\omega$B97X/6-31G(d) labels, serves as the potential for candidate generation and curvature screening, whereas this B3LYP/6-31+G(d) surface defines all final stationary points, IRC connections, local barriers, and harmonic thermochemistry. The Hessian was evaluated at each transition state optimization step. Accepted transition states had one imaginary frequency, and bidirectional IRC calculations connected them to optimized endpoints with no imaginary frequencies. Zero-point energies and rigid rotor and harmonic oscillator (RRHO) thermal free energy corrections (at 298.15, 600, and 800~K; 1~atm) were evaluated from the unscaled harmonic frequencies of the stationary points, with 298.15~K Gibbs barriers ($\Delta G^\ddagger_{298}$) used for the R70 and YARP comparisons and 600 and 800~K free energies entering the rate estimates below. DFT pathways were merged when their endpoints had the same chemical, electronic, and stereochemical identities and their transition states agreed within an all-atom RMSD of 0.05~\AA{} under a common atom mapping and proper rotation. Matching energies and interatomic distances, together with inverted heavy-atom chirality, identified 58 enantiomeric pairs among the 349 pathways, giving 291 distinct saddle points.

The auxiliary EF/EFH cross comparison used 300 search tasks (100 per search method, stratified by original EFH screening outcome). Guesses from the original EFH searches and from EF searches of the same tasks were each refined with both models. Candidates with model IRC connections meeting the force criterion in both directions between KHP and a distinct product underwent DFT transition state, IRC, and endpoint validation (Supporting Information, Section~S2.2 and Table~S8).

For the R33 pathways P116, P171, and P239, unrestricted Kohn--Sham (UKS) single-point calculations at B3LYP/6-31+G(d) used each RKS transition structure and its own RKS reactant minimum. Orbital stability optimization followed by an independent stability test yielded stable UKS solutions. The comparison uses unprojected electronic energies at these fixed geometries (Supporting Information, Table~S28).

\subsection{Product Identities, Reference Matching, and Rate Estimates}

Product connectivity families were defined by graphs labeled by element with explicit hydrogens. Product identities additionally retained electronic and stereochemical distinctions. Local electronic barriers and reaction energies were measured from the optimized KHP conformer connected to each path.

The Grambow inventory contains 73 channels forming distinct products and two self-exchange channels, R48 and R49.\cite{Grambow2018KHP} Strict pathway matching required a joint reactant and product atom mapping and an all-atom transition state RMSD of at most 0.05~\AA{}, allowing reflection. For the 104 products in the published YARP network,\cite{Zhao2021YARP} we compared connectivity with all fragments retained, recorded separately whether each product had a direct edge to KHP, and compared direct $\Delta G^\ddagger_{298}$ values for the 17 downstream families with the highest step B3LYP/6-31+G(d) $\Delta G^\ddagger$ reported along each route. Families absent from the Grambow inventory were also compared with the 85 published SC-AFIR product structures.\cite{Maeda2019AFIR} For the comparison of transition states across the full archive, we minimized all-atom RMSD over permutations preserving atomic elements, rotations, and reflections against 953 records from three SC-AFIR searches, using a threshold of 0.05~\AA.

Relative rate constants at 600 and 800~K were estimated by conventional transition state theory in the RRHO approximation, using unscaled B3LYP frequencies and a Wigner tunneling correction.\cite{Wigner1932Tunneling} Rapid interconversion of KHP conformers was assumed, giving a common reactant free energy that cancels in rate ratios. Each family rate constant was summed over its distinct saddle points.\cite{Vereecken2003Multirotamer,Moller2016MCTST} The leading saddle point at each temperature was the one with the largest rate contribution after tunneling correction.

\subsection{Inference and Service Timing}

Figure~\ref{fig:inference} benchmarks the pretrained DPA3-Omol-Large model in JAX and PyTorch on one NVIDIA H200 GPU after warm-up. Each set contained 32 geometries with 8, 12, 18, or 24 atoms, and throughput was measured at batch sizes of 1, 8, and 32. The latency comparison on individual structures used batch size 1 for both backends and mean wall times of individual B3LYP/6-31+G(d) gradient or analytic frequency calculations on four CPU cores for the same geometries. KHP search costs (Table~S18) were measured separately from request logs of persistent JAX services running the final HARP checkpoint (Table~S17), with one geometry per request and eight Cartesian Hessian rows per block (Supporting Information, Section~S3.3). Service time extended from connection acceptance to construction of the response. Compilation during a request was included, and model loading and explicit warm-up were timed separately.

\subsection{R70 Electronic Structure and Energy Decomposition}

The nine R70 pathways were classified by tracking the aldehydic hydrogen H$_A$ and the hydroperoxy hydrogen H$_B$ along each IRC with fixed atom ordering. In direct transfer, H$_A$ ends on C3 and H$_B$ remains on O11. In relay transfer, H$_A$ ends on O11 and H$_B$ on C3. Coupled cluster single-point energies (CCSD(T))\cite{Raghavachari1989CCSDT} were computed with the cc-pVTZ basis set\cite{Dunning1989Basis} in PySCF~2.12.0\cite{Sun2020PySCF} at the DFT geometries of the P132, P207, and P66 transition states and their reactant and product minima, with six C/O 1s core orbitals frozen. RCCSD(T) used internally stable RHF references, and UCCSD(T) used stable UHF references. At the P132 and P66 transition states, the RHF determinants are unstable toward broken-symmetry UHF solutions. At P207 and all six reactant and product minima, UHF reduces to RHF and the two coupled cluster treatments coincide. Figures~\ref{fig:r70}a and~S8a show both sets of energies. In Figure~\ref{fig:r70}a, each method uses its P207 reactant energy as the common zero. Local barriers are measured from each pathway's own reactant minimum. Natural bond orbitals and Wiberg bond indices were evaluated at B3LYP/6-31+G(d).

Fragment analysis\cite{Ess2007Distortion,Bickelhaupt2017ASM} used a fixed partition into HCO (C1, O2, H$_A$) and the remaining nine atoms, each evaluated as a neutral doublet. The calculations on the fragments and complete molecule used Cartesian d functions (6D) and 7F, matching the Gaussian B3LYP/6-31+G(d) validation basis. With opposite fragment spins and no explicit dispersion correction, sobEDA\cite{Lu2023sobEDA} at B3LYP/6-31+G(d) resolved the interaction energy into electrostatic, exchange, Pauli repulsion, orbital, and DFT correlation terms. The orbital term is the energy change from the frozen fragment state to the final closed-shell state and includes relaxation of spin density. Figure~\ref{fig:r70-fragment-energies}g combines exchange and Pauli repulsion (Supporting Information, Figure~S9). For P132 and P207, nine geometries per path spanned the reactant minimum, transition state, and points beyond it. The same protocol was applied to P66 with additional sampling near its transition state. In Figure~\ref{fig:r70-fragment-energies}, each fragment or interaction energy change is referenced to its value at that path's reactant geometry. The quantity $\delta_{\mathrm{TS}}$ is the P132 change minus the P207 change at their respective transition states. Table~\ref{tab:r70-decomposition} reports barrier increments relative to P132. Using common fragment reference energies, we compared the energy components of P132 and P207 at matched C1--C3 distances of 2.15 and 2.20~\AA{} (Table~S43). At each distance, we also compared the HCO fragment energies with both HCO angles set to $150^\circ$ (Table~S44). At two reference HCO angles, we evaluated how reorienting O11 and increasing the C1--C3 distance by 0.04~\AA{} affected the energy cost of opening the HCO angle (Table~S45).

\begin{suppinfo}
Model training, sharding, evaluation protocols, and property benchmarks; model accuracy at KHP stationary points, paired EF/EFH refinement with DFT validation, and comparisons of model and DFT transition structures and optimization step counts; independent inference benchmarks and KHP computational costs; KHP search protocols, method coverage stratified by barrier height, atlas of the 73 product connectivity families, and inventory and barrier comparisons with Grambow, SC-AFIR, and YARP multistep routes; reference channel matching, barrier statistics within product families, wavefunction stability tests, R33 transition structure atlas, and R33 unrestricted single-point energies; R70 pathway classification and transition structure atlas, correlated calculations, NBO and Wiberg analyses, sobEDA decomposition, P66 comparison, and geometric controls; symmetry verification and harmonic TST rate estimates; and archive of stationary points and index of accompanying data files (PDF). Stationary point coordinates, harmonic frequencies, and energies for 349 pathways, search and validation records, and source tables for the network, kinetic, electronic structure, and model validation analyses (CSV, JSON, and XYZ).
\end{suppinfo}

\section*{Author Information}
\subsection*{Corresponding Authors}
Jinzhe Zeng (\href{mailto:jinzhe.zeng@ustc.edu.cn}{jinzhe.zeng@ustc.edu.cn}) and
Tong Zhu (\href{mailto:tzhu@lps.ecnu.edu.cn}{tzhu@lps.ecnu.edu.cn}).
\subsection*{Notes}
The authors declare no competing financial interest.

\section*{Data and Software Availability}
The HORM data used to train and evaluate HARP are available on Zenodo at \url{https://doi.org/10.5281/zenodo.17217897}.\cite{Cui2026HORM}
HARP was trained and evaluated using a customized JAX backend developed on top of DeePMD-kit v3,\cite{Zeng2025DeePMDkit} whose source code is available at \url{https://github.com/jinzhezenggroup/deepmd-kit} (\texttt{harp} branch).
NEB searches, transition state refinements, and IRC calculations on the model surface used MAPLE (\url{https://github.com/ClickFF/MAPLE}).\cite{Wang2026MAPLE}
The accompanying data contain the geometries, harmonic frequencies, and electronic energies of the stationary points for the 349 KHP pathways (Supporting Information, Sections~S9 and~S10 and Table~S47).
The trained HARP and EF control model checkpoints, JAX inference and blockwise Hessian export scripts, and training and pathway search configurations are available at \url{https://github.com/jinzhezenggroup/HARP}, with model weights in release v1.0.0 (\url{https://github.com/jinzhezenggroup/HARP/releases/tag/v1.0.0}).

\begin{acknowledgement}
This work was supported by the National Natural Science Foundation of China (Grant Nos.~22603140, 92570205, 92461313, and 22361132538), the Advanced Materials - National Science and Technology Major Project (No.~2025ZD0618702), the AI for Science Program of the Shanghai Municipal Commission of Economy and Informatization (Grant No.~2025-GZL-RGZN-BTBX-01004), and the Fundamental Research Funds for the Central Universities.
We also acknowledge support from the Open Research Fund of Suzhou Laboratory (No.~SZLAB-1508-2024-TS017) and the Research Program from Suzhou Laboratory (2026GS0903100).
The AI-driven experiments, simulations, and model training were performed on the robotic AI-Scientist platform of the Chinese Academy of Sciences.
We thank the ECNU Multifunctional Platform for Innovation (No.~001) and the Supercomputing Center of the University of Science and Technology of China for providing supercomputer time.
\end{acknowledgement}

\nocite{Reed1988NBO,FernandezRamos2007Symmetry}
\bibliography{references}

% Supporting Information
\clearpage
\captionsetup[figure]{font=normalsize}
\setcounter{section}{0}
\setcounter{subsection}{0}
\setcounter{figure}{0}
\setcounter{table}{0}
\setcounter{equation}{0}
\setcounter{page}{1}
\renewcommand{\thesection}{S\arabic{section}}
\renewcommand{\thesubsection}{\thesection.\arabic{subsection}}
\renewcommand{\thefigure}{S\arabic{figure}}
\renewcommand{\thetable}{S\arabic{table}}
\renewcommand{\theequation}{S\arabic{equation}}
\renewcommand{\thepage}{S\arabic{page}}
\renewcommand{\theHsection}{S\arabic{section}}
\renewcommand{\theHsubsection}{\theHsection.\arabic{subsection}}
\renewcommand{\theHfigure}{S\arabic{figure}}
\renewcommand{\theHtable}{S\arabic{table}}
\renewcommand{\theHequation}{S\arabic{equation}}
\makeatletter
\let\@startsection\acs@startsection
\renewcommand{\l@section}{\@dottedtocline{1}{0em}{3.1em}}
\renewcommand{\l@subsection}{\@dottedtocline{2}{1.5em}{3.7em}}
\makeatother

\phantomsection
\pdfbookmark[0]{Supporting Information}{supporting-information}
\begin{center}
  {\LARGE\bfseries Supporting Information\par}
  \vspace{0.6em}
  {\large\bfseries Exploring Ketohydroperoxide Reactions with a Hessian-Aware Reactive Potential\par}
  \vspace{0.6em}
  {\normalsize Bowen Li, Xinyu Lu, Sixuan Mi, Jiuyang Jia, Jiabin Yin, Han Wang, Jinzhe Zeng,\textsuperscript{*} and Tong Zhu\textsuperscript{*}\par}
\end{center}
\vspace{0.8em}
\begingroup
\small
\singlespacing
\tableofcontents
\endgroup
\clearpage
\section{Model Implementation, Training, and Property Benchmarks}
\label{sec:si-model}

\subsection{Model Implementation, Distributed JAX Training, and Loss Function}
\label{sec:si-training-records}
HARP uses the DPA3 architecture initialized from DPA3-Omol-Large\cite{Zhang2026DPA3,Levine2026OMol25} and fine-tuned on the Transition1x training partition of HORM.\cite{Cui2026HORM} The descriptor contains 12 representation flow layers with node, edge, and angle dimensions of 256; the energy fitting network contains three hidden layers of 240 units. Descriptor and fitting network precision were set to float32. For Cartesian coordinates $\mathbf R$, the scalar energy defines $\mathbf F=-\nabla E$ and $\mathbf H=\nabla^2 E$. Padding masks select physical atoms and Hessian elements in batches of fixed array shape. Hessian supervision uses the full physical matrix. During inference, row blocks of the Hessian are evaluated by JAX automatic differentiation and assembled into the complete matrix.\cite{Bradbury2018JAX}

The supplied HORM training and validation partitions contained 1,725,362 and 50,844 structures, respectively. Structures with $\max_{ij}|H_{ij}|>200$~eV~\AA$^{-2}$ were removed, leaving 1,725,199 training structures and 50,839 validation structures. Both models used these same retained sets, organized into 19 training and 17 validation groups by atom count. Each group was sampled in proportion to its number of structures. Training batches contained eight structures, with coordinates and labels padded to 24 atoms and nonphysical entries masked. Validation during training used one batch of eight structures per reporting interval of 100 updates. Evaluations reported in the article used the final checkpoints after $10^6$ updates.

HARP training used eight GPUs. The training implementation constructs a two-dimensional JAX device mesh whose data and natoms axes have sizes equal to the number of processes and the number of local devices, respectively. Configurations are distributed along the data axis, and compatible arrays indexed by atom are partitioned along the natoms axis. Energy labels are partitioned along the data axis and replicated along the natoms axis. Arrays whose second dimension is not divisible by the natoms mesh size retain partitioning along the data axis only. Forces and full coordinate Hessians are obtained by automatic differentiation of the total molecular energy, retaining derivatives that couple atoms assigned to different devices. Padding masks select physical force components and Hessian elements for the loss. JAX/XLA partitions the compiled computation and inserts the communication required by these dependencies and global reductions. The combined energy, force, and Hessian loss is differentiated with respect to the model parameters within the compiled training step, followed by an Adam update. For the EFH model, this includes the mixed derivatives of the coordinate Hessian with respect to the model parameters.

The loss was a weighted sum of squared errors (main Figure~1a),
\begin{align}
\mathcal L &=w_E(t)\mathcal L_E+w_F(t)\mathcal L_F+w_H\mathcal L_H,\\
\mathcal L_E&=\frac{1}{B}\sum_{s=1}^{B}\frac{(E_s-E_s^*)^2}{N_s},\\
\mathcal L_F&=\frac{\sum_s\sum_{i=1}^{3N_s}(F_{si}-F_{si}^*)^2}{\sum_s3N_s},\\
\mathcal L_H&=\frac{\sum_s\sum_{i,j=1}^{3N_s}(H_{sij}-H_{sij}^*)^2}{\sum_s(3N_s)^2}.
\end{align}
Here $B=8$, $N_s$ is the physical atom count, and asterisks denote reference labels. Energies and distances entering the loss were expressed in eV and \AA. The loss weights (corresponding to the DeePMD-kit loss prefactors) followed
\begin{equation}
w_X(t)=w_X^{\mathrm{lim}}+(w_X^{\mathrm{start}}-w_X^{\mathrm{lim}})\frac{\eta(t)}{\eta_0},\qquad X\in\{E,F\},
\end{equation}
with $(w_E^{\mathrm{start}},w_E^{\mathrm{lim}})=(0.02,20)$ and $(w_F^{\mathrm{start}},w_F^{\mathrm{lim}})=(100,20)$. Hessian weights were $w_H=0$ for EF and $w_H=1$ for EFH. Both configurations used Adam with $\beta_1=0.9$, $\beta_2=0.999$, and $\epsilon=10^{-8}$. The learning rate followed the stepwise exponential schedule
\begin{equation}
\eta(t)=5\times10^{-4}\,(0.01)^{5000\lfloor t/5000\rfloor/10^6},\qquad 0\leq t<10^6.
\end{equation}
The seed for training and data sampling was 10; the fitting network seed field was 1. Training settings are summarized in Table~\ref{tab:si-training-settings}.

The EF and EFH checkpoints each supplied an energy/force export for reaction energy evaluation and an energy/force/Hessian export for vibrational and derivative evaluation. Hessian exports used row blocks of eight. The frozen evaluation source was revision \texttt{22e053d6c} of the customized DeePMD-kit JAX backend (\url{https://github.com/jinzhezenggroup/deepmd-kit/tree/22e053d6c7456976ceb9ef24b8c487c8ee82196d}) with JAX 0.8.1.

\begin{table}[H]
\centering
\caption{Training settings for the EF and EFH models}
\label{tab:si-training-settings}
\small
\begin{tabular}{p{0.36\linewidth}p{0.26\linewidth}p{0.26\linewidth}}
\toprule
Setting & HARP (EF) & HARP (EFH)\\
\midrule
Initialization & DPA3-Omol-Large & DPA3-Omol-Large\\
Training structures & 1,725,199 & 1,725,199\\
Validation structures & 50,839 & 50,839\\
Updates / final checkpoint & $10^6$ / $10^6$ & $10^6$ / $10^6$\\
Batch size & 8 structures & 8 structures\\
Optimizer & Adam & Adam\\
$(\beta_1,\beta_2,\epsilon)$ & $(0.9,0.999,10^{-8})$ & $(0.9,0.999,10^{-8})$\\
Learning rate schedule & Stepwise exponential & Stepwise exponential\\
Initial / target learning rate & $5\times10^{-4}$ / $5\times10^{-6}$ & $5\times10^{-4}$ / $5\times10^{-6}$\\
Decay interval & 5,000 updates & 5,000 updates\\
Energy weight $w_E$ (start, limit) & $(0.02,20)$ & $(0.02,20)$\\
Force weight $w_F$ (start, limit) & $(100,20)$ & $(100,20)$\\
Hessian weight $w_H$ & 0 & 1\\
Training / fitting seed fields & 10 / 1 & 10 / 1\\
Descriptor / fitting precision & float32 / float32 & float32 / float32\\
\bottomrule
\end{tabular}
\par\medskip\begin{minipage}{\linewidth}\footnotesize
The learning rate schedule and loss weight interpolation are defined above. Counts refer to the retained HORM partitions after filtering by the largest absolute Hessian element. Full physical force and Hessian components enter the masked loss.
\end{minipage}
\end{table}

\subsection{Benchmark Datasets and Molecular Property Evaluation}
\label{sec:si-property-evaluation}
For a structure containing $N_s$ atoms, component MAEs are
\begin{align}
\epsilon_F(s)&=\frac{1}{3N_s}\sum_{i=1}^{3N_s}|F_i^{\mathrm{pred}}-F_i^{\mathrm{ref}}|,\\
\epsilon_H(s)&=\frac{1}{(3N_s)^2}\sum_{i,j=1}^{3N_s}|H_{ij}^{\mathrm{pred}}-H_{ij}^{\mathrm{ref}}|.
\end{align}
The dataset MAE weights all structures equally. Energy errors are absolute total energy differences per structure. The shared evaluation cohorts contain 10,000 Transition1x\cite{Schreiner2022Transition1x} and 59,928 RGD1\cite{Zhao2023RGD1} structures from the official HORM evaluation data, using the frozen indices and retained mask. The RGD1 mask retains 59,928 of 60,000 source records. The pretrained DPA3-Omol-Large energy offset uses the atomic composition correction estimated from the training data. Energies expressed in eV were converted using $1~\mathrm{eV}=23.06054783061903$~\kcalmol.

Published comparison values in Figure~2a are results for each observable reported under the model configurations and evaluation protocols of the HORM and HIP studies.\cite{Cui2026HORM,Burger2026HIP} For Transition1x, the autograd group combines AlphaNet EFH energy and LEFTNet EFH force/Hessian values from HORM Table~3; the direct group combines EquiformerV2 EFH energy, the HIP end-to-end force result with 600,000 training structures, and HIP-EquiformerV2* Hessians. For RGD1, the autograd and direct groups use LEFTNet EFH and EquiformerV2 EFH, respectively, from HORM Table~4.

Reference geometries, Hessians, frequencies, and normal modes were taken from the vacuum partition of Hessian-QM9,\cite{Williams2025HessianQM9} which contains 41,645 structures from QM9\cite{Ramakrishnan2014QM9} computed at the $\omega$B97X/6-31G(d) level. Retaining only H, C, N, and O excluded 292 structures and yielded 41,353 molecules. The supplied reference geometries were used for all model predictions. Hessians were symmetrized as $(\mathbf H+\mathbf H^T)/2$, mass weighted, and projected onto the complement of rigid translations and rotations. The rank of the external modes was determined by singular value decomposition. Atomic masses were 1.008, 12.011, 14.007, and 15.999~u for H, C, N, and O, respectively. Predicted and reference eigenvectors were paired by a linear assignment maximizing absolute mode overlap. Frequency MAEs pooled the resulting 2,037,984 pairs of internal modes. Reconstructing the dataset's supplied frequencies from its Hessians gave an MAE of $2.07\times10^{-5}$~cm$^{-1}$, providing a check on units and mode conventions.

For thermochemistry, the common EF/EFH cohort comprised 40,239 molecules for which all reference and predicted internal frequencies exceeded $-50$~cm$^{-1}$. Each frequency was replaced by $\max(|\nu|,1~\mathrm{cm}^{-1})$ in the harmonic formulas. At $T=298.15$~K, writing $\varepsilon_k=hc\nu_k$, the vibrational contributions per molecule were
\begin{align}
E_{\mathrm{ZPE}}&=\frac12\sum_k\varepsilon_k,\\
H_{\mathrm{vib}}&=E_{\mathrm{ZPE}}+\sum_k\frac{\varepsilon_k}{e^{\varepsilon_k/(k_BT)}-1},\\
S_{\mathrm{vib}}&=k_B\sum_k\left[\frac{x_k}{e^{x_k}-1}-\ln(1-e^{-x_k})\right],\quad x_k=\frac{\varepsilon_k}{k_BT},\\
G_{\mathrm{vib}}&=H_{\mathrm{vib}}-TS_{\mathrm{vib}}.
\end{align}
These expressions were converted to molar units for reporting. Main Figure~2b displays 1,200 matched parity points and 120,000 pairs for the densities and residual boxes; the Gaussian density bandwidth is 35~cm$^{-1}$. Main Figure~2c shows 180 matched molecules as points and uses the full common cohort for densities and statistics.

The reaction energy benchmark used all 287 reactions in the \texttt{test} partition of the original Transition1x HDF5 dataset.\cite{Schreiner2022Transition1x} For each reaction, the supplied reactant, transition state, and product structures and their $\omega$B97X/6-31G(d) energies were extracted in the same atom order, yielding 861 endpoint/stationary point structures. Model energies were evaluated at these fixed reference coordinates. The observables were
\begin{align}
\Delta E&=E_P-E_R,\\
\Delta E^{\ddagger}_{\mathrm{fwd}}&=E_{\mathrm{TS}}-E_R,\qquad
\Delta E^{\ddagger}_{\mathrm{rev}}=E_{\mathrm{TS}}-E_P.
\end{align}
Table~\ref{tab:si-evaluation-data} summarizes the training, validation, and evaluation datasets and their selection criteria.

\begin{table}[H]
\centering
\caption{Data sources, selection rules, and roles in training and evaluation}
\label{tab:si-evaluation-data}
\small
\begin{tabular}{p{0.23\linewidth}p{0.15\linewidth}p{0.51\linewidth}}
\toprule
Source & Count & Selection and role\\
\midrule
HORM training partition & 1,725,199 & From 1,725,362 source records; $\max|H_{ij}|\leq200$~eV~\AA$^{-2}$. Parameter updates for EF and EFH.\\
HORM validation partition & 50,839 & From 50,844 source records with the same Hessian filter. Training monitoring.\\
HORM Transition1x evaluation & 10,000 & Frozen official evaluation indices from the validation source partition; common to all reported HARP configurations.\\
HORM RGD1 evaluation & 59,928 & Frozen official retained mask applied to 60,000 source records. Derivative evaluation.\\
Hessian-QM9, vacuum & 41,353 & CHON subset of 41,645 structures; 292 non-CHON structures excluded. Frequency evaluation on 2,037,984 internal modes.\\
Hessian-QM9, common cohort & 40,239 & Reference, EF, and EFH internal frequencies all exceed $-50$~cm$^{-1}$. Paired harmonic thermochemistry at 298.15~K.\\
Transition1x test partition & 287 reactions & All 861 supplied R/TS/P structures, with atom order retained. Reaction energies and electronic barriers at fixed geometries.\\
\bottomrule
\end{tabular}
\par\medskip\begin{minipage}{\linewidth}\footnotesize
Counts refer to structures or molecules, except for the reaction count in the final row. HORM, Hessian-QM9, and Transition1x supply reference data at the $\omega$B97X/6-31G(d) level.\cite{Cui2026HORM,Williams2025HessianQM9,Schreiner2022Transition1x}
\end{minipage}
\end{table}

\clearpage
\subsection{Complete Model Benchmark Tables}
\label{sec:si-benchmark-tables}
Tables~\ref{tab:si-derivatives} and~\ref{tab:si-properties} give the values underlying the main model comparisons. Energy, force, and Hessian metrics in Table~\ref{tab:si-derivatives} share the same evaluation structures for the three models. The molecular property cohorts are defined separately for each observable.

\begin{table}[H]
\centering
\caption{Energy, force, and Hessian mean absolute errors}
\label{tab:si-derivatives}
\small\begin{tabular}{llrrr}
\toprule
Dataset & Model & Energy & Force & Hessian\\
\midrule
Transition1x & DPA3-Omol-Large & 3.6354 & 2.7894 & 5.4468\\
Transition1x & HARP (EF) & 0.3355 & 0.4081 & 4.3740\\
Transition1x & HARP (EFH) & 0.3021 & 0.3813 & 0.9241\\
RGD1 & DPA3-Omol-Large & 9.7576 & 3.6769 & 5.2031\\
RGD1 & HARP (EF) & 2.2404 & 1.4786 & 4.5358\\
RGD1 & HARP (EFH) & 1.7232 & 1.2662 & 1.6160\\
\bottomrule
\end{tabular}
\par\medskip\begin{minipage}{\linewidth}\footnotesize
Units are \kcalmol{}, \kcalmol{}~\AA$^{-1}$, and \kcalmol{}~\AA$^{-2}$, respectively. Cohort sizes are 10,000 (Transition1x) and 59,928 (RGD1).
\end{minipage}
\end{table}

\begin{table}[H]
\centering
\caption{Mean absolute errors in molecular properties}
\label{tab:si-properties}
\small\begin{tabular}{lrrr}
\toprule
Observable & Pretrained & EF & EFH\\
\midrule
Frequency / cm$^{-1}$ & 63.8477 & 59.1380 & 37.3178\\
Zero-point energy & 4.4717 & 4.1119 & 2.4927\\
Vibrational enthalpy & 3.9047 & 3.3713 & 1.7907\\
Vibrational Gibbs energy & 5.1670 & 5.3078 & 3.6681\\
Reaction energy & 4.0113 & 0.2544 & 0.2499\\
Forward barrier & 6.0804 & 0.3337 & 0.3185\\
Reverse barrier & 3.2168 & 0.3640 & 0.3445\\
\bottomrule
\end{tabular}
\par\medskip\begin{minipage}{\linewidth}\footnotesize
Energetic quantities are in \kcalmol{}. Frequency errors use 2,037,984 modes from 41,353 molecules; thermochemical quantities use 40,239 molecules; reaction quantities use 287 reactions. Pretrained denotes DPA3-Omol-Large.
\end{minipage}
\end{table}

\clearpage
\section{KHP Model Accuracy and Refinement Tests}
\label{sec:si-khp-model-validation}

\subsection{Energy, Force, and Hessian Accuracy at KHP Pathway Geometries}
\label{sec:si-khp-model-accuracy}
The 349 primary pathways provide 1,047 reactant, transition state, and product geometries. Deduplication within each role gave 22 reactant, 291 transition state, and 221 product representatives. Complete linkage grouping used an all-atom RMSD threshold of 0.02~\AA{}, allowing reflection, and an electronic energy span of at most 0.01~\kcalmol{} within each group. All 12 atoms, including the relative positions of disconnected product fragments, entered the geometry comparison. Each representative carries equal weight in the accuracy statistics.

\begin{figure}[htbp]
\centering
\includegraphics[width=\linewidth]{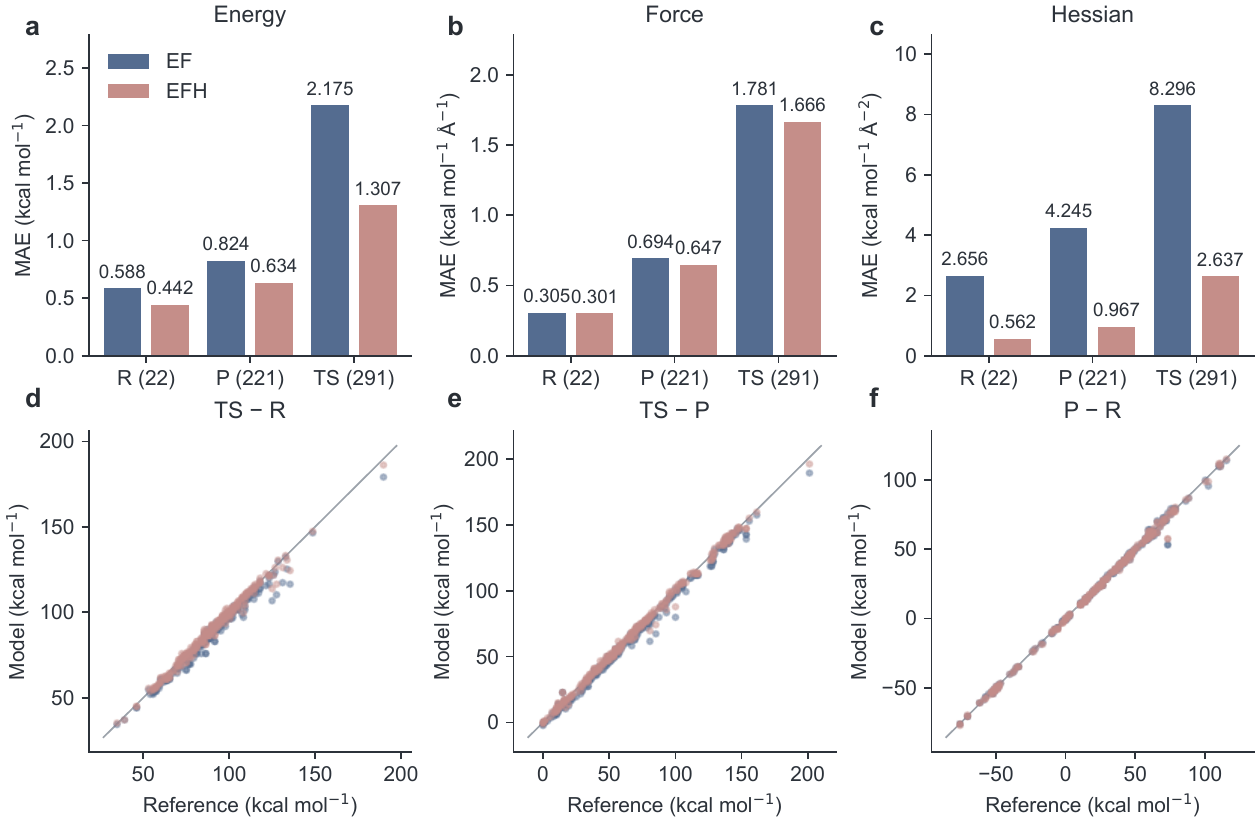}
\caption{EF and EFH accuracy for KHP pathway geometries. (a--c) Mean absolute errors in molecular energies, forces, and Hessian elements for the deduplicated reactant (R), product (P), and transition state (TS) sets; structure counts appear in parentheses. (d--f) Model and reference electronic energy differences for the 349 pathways. The reference is restricted $\omega$B97X/6-31G(d) at the archived B3LYP/6-31+G(d) geometries. Gray lines indicate equality.}
\label{fig:si-khp-model-accuracy}
\end{figure}

Reference energies, forces, and Hessians were evaluated with restricted $\omega$B97X/6-31G(d) in Gaussian~16 at the archived B3LYP/6-31+G(d) geometries. The calculations used spherical basis functions (5D, 7F), an ultrafine integration grid, and \texttt{SCF=(Conver=10,XQC)}. Both model checkpoints were evaluated at these same coordinates. Energy errors use the molecular electronic energies without fitting an offset. Force and Hessian errors average over all 36 Cartesian force components and all $36\times36$ Hessian elements, respectively (Table~\ref{tab:si-khp-model-accuracy}; Figure~\ref{fig:si-khp-model-accuracy}a--c). For the 291 transition structures, Hessian supervision reduced the Hessian MAE from 8.296 to 2.637~\kcalmol{}~\AA$^{-2}$ and the energy MAE from 2.175 to 1.307~\kcalmol{}.

Each of the 349 pathways was mapped to its geometry representatives to evaluate the TS--R, TS--P, and P--R electronic energy differences. These are energy differences at fixed B3LYP geometries; repeated representatives retain their pathway multiplicity in these statistics. The corresponding MAEs decreased from 1.892 to 1.370, from 2.032 to 1.393, and from 0.763 to 0.637~\kcalmol{}, respectively (Table~\ref{tab:si-khp-model-accuracy}; Figure~\ref{fig:si-khp-model-accuracy}d--f).

\begin{table}[htbp]
\centering
\caption{EF and EFH prediction errors for KHP pathway geometries.}
\label{tab:si-khp-model-accuracy}
\begin{minipage}{\linewidth}
\small\singlespacing
\textbf{A. Mean absolute errors by stationary point role}\par\smallskip
\begin{tabular*}{\linewidth}{@{}llr@{\extracolsep{\fill}}rrr@{}}
\toprule
Role & Model & Structures & Energy & Force & Hessian\\
\midrule
R & EF & 22 & 0.588 & 0.305 & 2.656\\
R & EFH & 22 & 0.442 & 0.301 & 0.562\\
P & EF & 221 & 0.824 & 0.694 & 4.245\\
P & EFH & 221 & 0.634 & 0.647 & 0.967\\
TS & EF & 291 & 2.175 & 1.781 & 8.296\\
TS & EFH & 291 & 1.307 & 1.666 & 2.637\\
\bottomrule
\end{tabular*}
\medskip
\textbf{B. Errors in electronic energy differences for 349 pathways}\par\smallskip
\begin{tabular*}{\linewidth}{@{}l@{\extracolsep{\fill}}rrrr@{}}
\toprule
Difference & EF MAE & EFH MAE & EF RMSE & EFH RMSE\\
\midrule
TS--R & 1.892 & 1.370 & 3.051 & 1.913\\
TS--P & 2.032 & 1.393 & 3.186 & 2.037\\
P--R & 0.763 & 0.637 & 1.830 & 1.402\\
\bottomrule
\end{tabular*}
\smallskip\footnotesize\raggedright
Reference: restricted $\omega$B97X/6-31G(d) at B3LYP/6-31+G(d) geometries. Energy, force, and Hessian errors are in \kcalmol{}, \kcalmol{}~\AA$^{-1}$, and \kcalmol{}~\AA$^{-2}$, respectively. The 349 pathway entries contain 291 distinct TS--R, 299 TS--P, and 282 P--R representative pairs.\par
\end{minipage}
\end{table}

\clearpage

\subsection{Paired Refinement and DFT Validation across Search Sources}
\label{sec:si-khp-cross-validation}
We selected 300 candidate transition state guesses, comprising 100 from each of NEB, DE-GSM, and SE-GSM. Selection was stratified by search method and the outcome of the original EFH screening: for each method, 60 candidates had passed screening, 24 had failed the single imaginary frequency criterion, and 16 had failed to converge in transition state optimization (Table~\ref{tab:si-khp-ablation-strata}). The sampling frame contained 21,300 method--candidate entries with these screening outcomes. All guesses preceded transition state refinement and had been generated by searches on the EFH surface. Each guess was refined separately with the EF and EFH checkpoints, giving 300 paired comparisons of refinement and IRC tracing.

Both calculations used MAPLE RS-PRFO\cite{Wang2026MAPLE} with the model's own energy, gradient, and analytic full Hessian. The iteration limit was 256. Convergence required maximum and RMS forces below 0.0095 and 0.005~hartree~\AA$^{-1}$ and maximum and RMS displacements below 0.0018 and 0.0012~\AA{}, respectively. A transition structure passed the frequency criterion when exactly one projected vibrational mode lay below $-20$~cm$^{-1}$. Bidirectional Gonzalez--Schlegel IRC calculations used up to 150 steps per direction and recomputed the Hessian at every microstep. A KHP connection required both IRC directions to satisfy maximum and RMS force thresholds of 0.002 and 0.0005~hartree~\AA$^{-1}$, respectively, with exactly one endpoint graph isomorphic to KHP. We also report the count obtained when endpoints from IRC directions that reached the step limit are included.

For the guesses from EFH searches, EF and EFH yielded 205 and 181 converged transition structures with one imaginary mode, respectively. Among the 180 guesses that had passed the original screening, the counts were 157 and 169; among the 120 previously unsuccessful guesses, they were 48 and 12 (Table~\ref{tab:si-khp-ablation-strata}). All counts were reassessed after independent refinements from the archived starting guesses. Of the 11 formerly passed guesses that failed the EFH rerun, nine changed imaginary mode count and two did not converge; the 12 newly passed guesses comprised eight former frequency failures and four former convergence failures. The remaining EF outcomes comprised 26 unconverged optimizations, 54 structures with no imaginary mode, and 15 with multiple imaginary modes; the corresponding EFH counts were 43, 57, and 19. Of the 47 guesses yielding a transition state only with EF, five passed the converged KHP connectivity criterion. Across all 300 pairs, EF and EFH established 47 and 53 such connections, respectively (Table~\ref{tab:si-khp-ablation-paired}). Among the 158 guesses yielding a single imaginary mode with both models, median transition state optimization counts were 11 iterations for EF and 7.5 for EFH.

\begin{figure}[htbp]
\centering
\includegraphics[width=\linewidth]{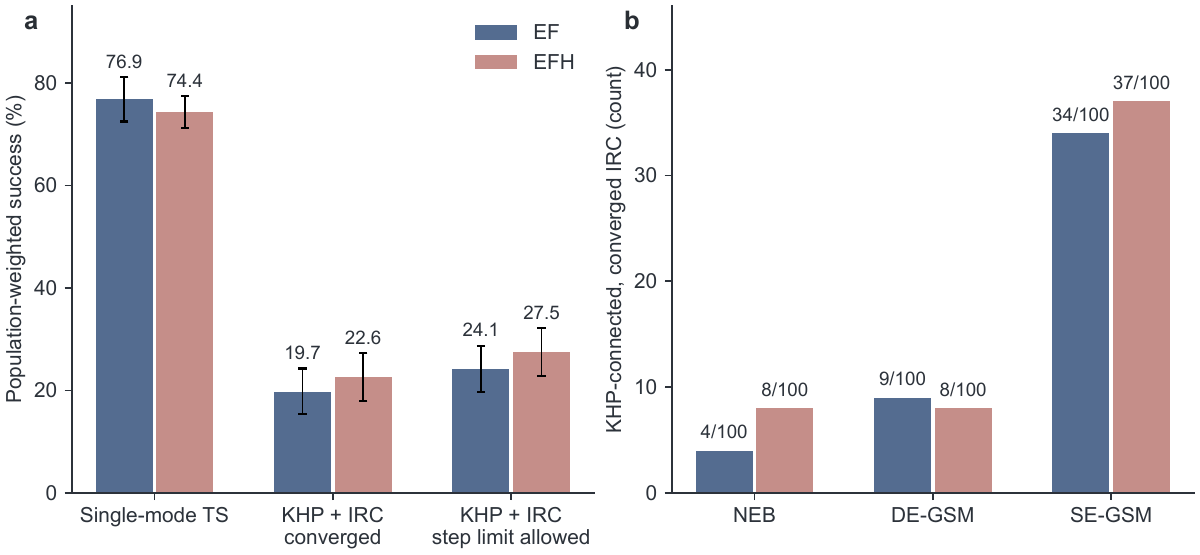}
\caption{Paired EF/EFH transition state refinement and IRC tests for guesses from EFH searches. (a) Success fractions weighted to the 21,300 eligible method--candidate entries; error bars are 95\% stratified paired bootstrap intervals. (b) Counts of KHP connections with converged IRCs among the 100 candidate pairs sampled from each search method. Both models start from the same guesses generated on the EFH surface and use their own energies, gradients, and Hessians with identical optimizer settings.}
\label{fig:si-khp-paired-refinement}
\end{figure}

For the guesses from EFH searches, the population estimate for each outcome of the model stage is $\hat p=\sum_h N_h\hat p_h/\sum_h N_h$, where $N_h$ is the number of eligible entries in stratum $h$ defined by search method and screening outcome, and $\hat p_h$ is the observed success fraction in that stratum. Confidence intervals use 10,000 paired bootstrap resamples within the nine strata, retaining the stratum weights (seed 20261125). For KHP connections with converged IRCs, the weighted EF and EFH success estimates were 19.74\% and 22.62\%; their paired difference was 2.88 percentage points, with a 95\% interval of $[-1.21,6.97]$ (Figure~\ref{fig:si-khp-paired-refinement}; Table~\ref{tab:si-khp-ablation-paired}). These intervals quantify candidate sampling from the original EFH search population for the two fixed model checkpoints.

\begin{table}[htbp]
\centering
\caption{Sampling strata and paired EF/EFH refinement outcomes for guesses from EFH searches.}
\label{tab:si-khp-ablation-strata}
\begin{minipage}{\linewidth}
\small\singlespacing
\begin{tabular*}{\linewidth}{@{}ll@{\extracolsep{\fill}}rrrr@{}}
\toprule
Search & Original screening & $N_h$ & $n_h$ & TS EF/EFH & KHP EF/EFH\\
\midrule
NEB & Passed & 4604 & 60 & 45/53 & 3/8\\
 & Imaginary count & 2258 & 24 & 10/3 & 0/0\\
 & Unconverged & 409 & 16 & 7/0 & 1/0\\
DE-GSM & Passed & 5446 & 60 & 57/58 & 9/8\\
 & Imaginary count & 1519 & 24 & 11/5 & 0/0\\
 & Unconverged & 290 & 16 & 6/0 & 0/0\\
SE-GSM & Passed & 6107 & 60 & 55/58 & 30/34\\
 & Imaginary count & 578 & 24 & 8/0 & 3/0\\
 & Unconverged & 89 & 16 & 6/4 & 1/3\\
\midrule
Total & & 21300 & 300 & 205/181 & 47/53\\
\bottomrule
\end{tabular*}
\smallskip\footnotesize\raggedright
$N_h$ and $n_h$ denote eligible and sampled candidate counts. Original screening refers to the EFH search workflow from which the initial guesses were drawn. TS counts require convergence and exactly one imaginary mode below $-20$~cm$^{-1}$. KHP counts additionally require two converged IRC directions and exactly one KHP endpoint.\par
\end{minipage}
\end{table}

\begin{table}[htbp]
\centering
\caption{Paired success counts and population estimates for the 300 refinement tests on guesses from EFH searches.}
\label{tab:si-khp-ablation-paired}
\begin{minipage}{\linewidth}
\small\singlespacing
\textbf{A. Unweighted paired counts}\par\smallskip
\begin{tabular*}{\linewidth}{@{}l@{\extracolsep{\fill}}rrrrr@{}}
\toprule
Criterion & EF & EFH & Both & EF only & EFH only\\
\midrule
Single imaginary mode TS & 205 & 181 & 158 & 47 & 23\\
KHP, converged IRC & 47 & 53 & 35 & 12 & 18\\
KHP, IRC step limit allowed & 58 & 64 & 48 & 10 & 16\\
\bottomrule
\end{tabular*}
\medskip
\textbf{B. Population estimates weighted by sampling stratum}\par\smallskip
\begin{tabular*}{\linewidth}{@{}l@{\extracolsep{\fill}}rrr@{}}
\toprule
Criterion & EF (\%) & EFH (\%) & EFH $-$ EF (pp; 95\% CI)\\
\midrule
Single imaginary mode TS & 76.88 & 74.44 & $-2.44\;[-7.38,\;2.44]$\\
KHP, converged IRC & 19.74 & 22.62 & $2.88\;[-1.21,\;6.97]$\\
KHP, IRC step limit allowed & 24.14 & 27.53 & $3.40\;[-0.28,\;7.15]$\\
\bottomrule
\end{tabular*}
\smallskip\footnotesize\raggedright
Population estimates use the 21,300 eligible method--candidate entries and the stratum counts in Table~\ref{tab:si-khp-ablation-strata}. Confidence intervals (CI) are paired percentile bootstrap intervals over candidate pairs within each stratum; pp denotes percentage points.\par
\end{minipage}
\end{table}

\clearpage
The same 300 tasks were searched on the EF surface, retaining the reactant geometries, NEB/DE-GSM product targets, and SE-GSM driving coordinates. These searches supplied 100 NEB, 100 DE-GSM, and 96 SE-GSM guesses. Each guess was refined with both models using the settings above. Four SE-GSM search failures remain in each refiner's denominator. The four source--refiner combinations therefore comprise 1,200 task outcomes, with 300 starting tasks per combination. Refiners share identical guesses within each source; guesses from EFH searches retain the strata in Table~\ref{tab:si-khp-ablation-strata}.

All 241 candidates connected to KHP on the model surface underwent independent Gaussian~16 validation at restricted B3LYP/6-31+G(d), with charge zero and singlet multiplicity. TS optimization used an analytic Hessian at every step and up to 100 cycles. Bidirectional LQA IRC calculations used analytic Hessians at every point and up to 150 points per direction, extended to 450 upon reaching the limit. Tight endpoint optimizations allowed up to 600 cycles and were followed by harmonic frequency calculations. Confirmation required a converged TS with one imaginary frequency, two converged IRC branches, and two minima with no imaginary frequencies, exactly one being KHP. Endpoint chemical, electronic, and stereochemical identities were checked before and after optimization. All 241 DFT TSs passed the frequency criterion; 205 candidates connected KHP to another product, 33 connected other endpoints, and three had an unconverged endpoint optimization.

Distinct pathways were identified by a joint mapping of the two endpoints and an all-atom transition state RMSD of at most 0.05~\AA{} under proper rotation, retaining enantiomers separately. The four combinations contained 53 distinct pathways in total. Table~\ref{tab:si-khp-cross-dft} reports each combination separately and resolves the contributions of the three search methods.

For guesses from EFH searches, EF and EFH refinement yielded 42 and 44 KHP connections confirmed by DFT, representing 21 and 22 distinct pathways, respectively. For guesses from EF searches, the corresponding counts were 56 and 63 connections and 33 and 24 distinct pathways. Across the 86 starting tasks whose candidates from both refiners entered identical Gaussian transition state optimization and frequency calculations, starting structures refined with EFH reduced the median wall time of that DFT stage from 259.7 to 216.5~s (mean 298.8 to 247.9~s, a 17.0\% reduction; across all 122 EF and 119 EFH refinement submissions, the median wall times were 259.2 and 217.7~s, respectively).

\begin{table}[p]
\centering
\caption{EF/EFH cross comparison through DFT validation, resolved by search method.}
\label{tab:si-khp-cross-dft}
\begin{minipage}{\linewidth}
\small\singlespacing
\setlength{\tabcolsep}{4pt}
\begin{tabular*}{\linewidth}{@{}ll@{\extracolsep{\fill}}rrrrr@{}}
\toprule
Source & Refiner & Starts & Model TS & Model KHP & DFT KHP & Paths\\
\midrule
\multicolumn{7}{@{}l}{\textbf{NEB}}\\
EFH & EF & 100 & 62 & 4 & 3 & 3\\
EFH & EFH & 100 & 56 & 8 & 5 & 5\\
EF & EF & 100 & 62 & 14 & 7 & 7\\
EF & EFH & 100 & 63 & 5 & 5 & 5\\
\midrule
\multicolumn{7}{@{}l}{\textbf{SE-GSM}}\\
EFH & EF & 100 & 69 & 34 & 31 & 14\\
EFH & EFH & 100 & 62 & 37 & 31 & 15\\
EF & EF & 100 & 88 & 49 & 37 & 19\\
EF & EFH & 100 & 87 & 48 & 45 & 15\\
\midrule
\multicolumn{7}{@{}l}{\textbf{DE-GSM}}\\
EFH & EF & 100 & 74 & 9 & 8 & 5\\
EFH & EFH & 100 & 63 & 8 & 8 & 5\\
EF & EF & 100 & 76 & 12 & 12 & 9\\
EF & EFH & 100 & 70 & 13 & 13 & 7\\
\midrule
\multicolumn{7}{@{}l}{\textbf{All three searches}}\\
EFH & EF & 300 & 205 & 47 & 42 & 21\\
EFH & EFH & 300 & 181 & 53 & 44 & 22\\
EF & EF & 300 & 226 & 75 & 56 & 33\\
EF & EFH & 300 & 220 & 66 & 63 & 24\\
\bottomrule
\end{tabular*}
\par\medskip\footnotesize\raggedright
Source identifies the model used to generate the initial guesses; Refiner identifies the model used for TS optimization and IRC tracing. The EFH source consists of the archived guesses sampled in Table~\ref{tab:si-khp-ablation-strata}; the EF source uses searches of the same tasks. Four EF SE-GSM searches yielded no guess and are counted in Starts for both refiners. Model TS requires convergence and one imaginary mode; Model KHP additionally requires two converged IRC branches and exactly one KHP endpoint. All Model KHP candidates entered DFT validation. DFT KHP requires a single imaginary mode TS, converged IRC branches, and two minima with no imaginary frequencies and exactly one KHP endpoint at restricted B3LYP/6-31+G(d). The conditional DFT confirmation fraction is DFT KHP/Model KHP; the fraction per starting task is DFT KHP/Starts. Paths counts distinct pathways confirmed by DFT within each row, using a joint endpoint mapping and all-atom TS RMSD $\leq0.05$~\AA{} under proper rotation. The total rows also remove overlaps between search methods. Enantiomers remain separate.\par
\end{minipage}
\end{table}

\clearpage
\subsection{DFT Refinement of Model Transition Structures}
\label{sec:si-model-to-dft-ts}
\begin{figure}[htbp]
\centering
\includegraphics[width=\linewidth]{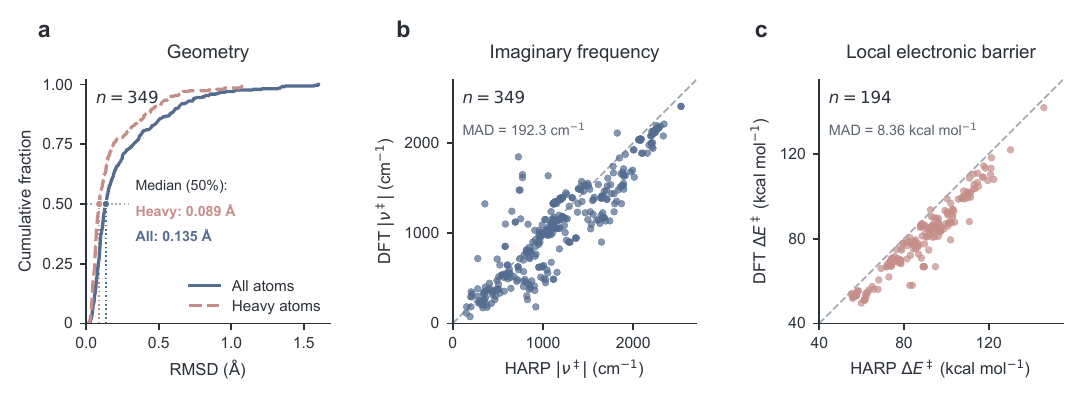}
\caption{HARP transition structures and their DFT refinements. (a) Cumulative distributions of all-atom and heavy-atom RMSDs for 349 paired structures; dotted lines mark the medians (0.135 and 0.089~\AA{}). The model structure was identified from the Gaussian optimization input; alignment uses proper rotations with the recovered atom correspondence. (b) Magnitudes of the single imaginary frequencies at the HARP and optimized DFT transition structures for the same 349 pairs, with the mean absolute difference (MAD) indicated. (c) Local electronic barriers for the 194 pairs with compatible endpoint product mappings and model reactant IRC endpoints meeting the force criterion. HARP barriers are measured from those endpoints and DFT barriers from optimized reactant minima. HARP was trained against $\omega$B97X/6-31G(d); DFT refinements used restricted B3LYP/6-31+G(d). Dashed diagonal lines indicate equality. Counts include enantiomeric partners.}
\label{fig:si-model-to-dft-ts}
\end{figure}

For each of the 349 primary pathways, we paired the optimized DFT transition structure with the HARP transition structure used to initiate its Gaussian optimization. The starting structures were identified by coordinate matching with an all-atom RMSD below $10^{-4}$~\AA{}. Geometry comparisons retained this atom correspondence and used proper rotations. The median all-atom and heavy-atom RMSDs after DFT refinement were 0.135 and 0.089~\AA{}, respectively, with means of 0.251 and 0.177~\AA{} (Figure~\ref{fig:si-model-to-dft-ts}a). All 349 pathway records, including enantiomeric partners, enter these distributions. Under Gaussian transition state optimization with analytic Hessians (\texttt{Opt=(TS,CalcAll,NoEigenTest,MaxCycles=100)}), the 349 initiating structures converged in a median of 5 optimization steps (interquartile range 4--7, mean 6.3, range 3--34), with 217 (62.2\%) converging within 5 steps, 290 (83.1\%) within 8 steps, and 313 (89.7\%) within 10 steps; across the 291 saddle points distinct up to reflection, the median was 5 steps (interquartile range 4--6, mean 5.8, and 92.1\% within 10 steps). Convergence step counts tracked initial geometric proximity: the 189 pathways with heavy-atom RMSDs of at most 0.10~\AA{} converged in a median of 4 steps (mean 4.4), compared with a median of 7 steps (mean 8.5) for the 160 pathways with heavy-atom RMSDs above 0.10~\AA{}.

The magnitudes of the imaginary frequencies at the paired model and DFT transition structures had a mean absolute difference of 192.3~cm$^{-1}$ (Figure~\ref{fig:si-model-to-dft-ts}b). The model frequencies were larger in magnitude by 98.1~cm$^{-1}$ on average. These quantities compare the curvature at the separately optimized model and DFT structures.

Compatible endpoint product mappings were obtained for 199 of the 349 pairs. Of these, 194 had model reactant IRC endpoints meeting the force criterion and were included in the local electronic barrier comparison (Figure~\ref{fig:si-model-to-dft-ts}c). Model barriers were measured from those IRC endpoints, whereas DFT barriers were measured from the optimized reactant minima. The model barriers exceeded the DFT values by 8.35~\kcalmol{} on average, with a mean absolute difference of 8.36~\kcalmol{}. HARP was trained against $\omega$B97X/6-31G(d), and the DFT refinements used restricted B3LYP/6-31+G(d); the observed differences therefore combine changes in electronic structure level, transition state geometry, and reactant energy reference.

\clearpage
\section{Independent Inference Benchmarks and KHP Computational Costs}
\label{sec:si-independent-inference}

\subsection{DPA3-Omol-Large Throughput and Latency Benchmarks}
\label{sec:si-inference-throughput}
For the throughput and individual structure timings in main Figure~3a,b, JAX and PyTorch evaluated the pretrained DPA3-Omol-Large model on the same geometries used for the DFT calculations on four CPU cores. The 8-atom set contains 32 frames from the Transition1x validation subset of HORM.\cite{Cui2026HORM} The 12-, 18-, and 24-atom sets each contain 32 QM9 molecules.

GPU runs used one NVIDIA H200. For each atom count and batch size (1, 8, or 32), ten passes over the 32 structures were timed after warm-up. Timings include conversion of the outputs to NumPy arrays, which synchronizes GPU execution. Throughput is 32 divided by the mean elapsed time per pass (Tables~\ref{tab:si-throughput-ef} and~\ref{tab:si-throughput-efh}); latency per structure is that mean divided by 32 (Table~\ref{tab:si-inference-latency}). Both backends returned the complete $3N\times3N$ Cartesian Hessian in E/F/H calculations. The JAX implementation evaluated eight Cartesian rows per block under JIT compilation, whereas the standard PyTorch backend assembled the Hessian sequentially by row-wise automatic differentiation of the predicted force components across structures. For a batch of $B$ structures with $N$ atoms each, this implementation evaluates $3BN$ Hessian rows serially, without vectorization across samples, so its E/F/H throughput remains nearly constant as batch size increases (Table~\ref{tab:si-throughput-efh}).

The Gaussian 16 B.01 baseline used RB3LYP/6-31+G(d) with symmetry disabled, tight SCF convergence, and an ultrafine integration grid. E/F jobs used \texttt{Force}, and E/F/H jobs used \texttt{Freq=NoRaman}. Each job used four Intel Xeon Gold 6530 CPU cores and 14~GB memory. The recorded wall time spans the Gaussian subprocess; Table~\ref{tab:si-inference-latency} gives the arithmetic mean over 32 separate jobs for each atom count and output mode.

\begin{table}[H]
\centering
\caption{EF throughput by atom count and batch size}
\label{tab:si-throughput-ef}
\begingroup\small\setlength{\tabcolsep}{4pt}
\begin{tabular}{lrrrr}
\toprule
Atoms & Batch & JAX & PyTorch & JAX/PyTorch\\
\midrule
8 & 1 & 86.276 & 18.517 & 4.659\\
8 & 8 & 447.692 & 145.856 & 3.069\\
8 & 32 & 860.775 & 533.664 & 1.613\\
12 & 1 & 81.803 & 16.635 & 4.918\\
12 & 8 & 367.813 & 133.061 & 2.764\\
12 & 32 & 605.405 & 434.000 & 1.395\\
18 & 1 & 73.672 & 16.944 & 4.348\\
18 & 8 & 295.995 & 133.715 & 2.214\\
18 & 32 & 420.998 & 322.818 & 1.304\\
24 & 1 & 69.959 & 16.865 & 4.148\\
24 & 8 & 250.159 & 134.124 & 1.865\\
24 & 32 & 330.137 & 260.006 & 1.270\\
\bottomrule
\end{tabular}
\endgroup
\par\smallskip\begin{minipage}{\linewidth}\footnotesize Throughput is in structures s$^{-1}$. Each row averages ten timed passes over the same 32 structures.\end{minipage}
\end{table}

\begin{table}[H]
\centering
\caption{EFH throughput by atom count and batch size}
\label{tab:si-throughput-efh}
\begingroup\small\setlength{\tabcolsep}{4pt}
\begin{tabular}{lrrrr}
\toprule
Atoms & Batch & JAX & PyTorch & JAX/PyTorch\\
\midrule
8 & 1 & 17.439 & 0.470 & 37.124\\
8 & 8 & 56.311 & 0.483 & 116.641\\
8 & 32 & 80.826 & 0.482 & 167.792\\
12 & 1 & 10.214 & 0.328 & 31.145\\
12 & 8 & 29.547 & 0.334 & 88.587\\
12 & 32 & 34.085 & 0.333 & 102.277\\
18 & 1 & 6.274 & 0.223 & 28.072\\
18 & 8 & 13.754 & 0.224 & 61.269\\
18 & 32 & 15.202 & 0.224 & 67.922\\
24 & 1 & 4.472 & 0.167 & 26.778\\
24 & 8 & 8.453 & 0.167 & 50.548\\
24 & 32 & 8.853 & 0.167 & 53.137\\
\bottomrule
\end{tabular}
\endgroup
\par\smallskip\begin{minipage}{\linewidth}\footnotesize Throughput is in structures s$^{-1}$. Each row averages ten timed passes over the same 32 structures.\end{minipage}
\end{table}

\begin{table}[H]
\centering
\caption{Timings for single structures with model inference and DFT on four CPU cores}
\label{tab:si-inference-latency}
\begingroup\small\setlength{\tabcolsep}{4pt}
\begin{tabular}{rlrrrr}
\toprule
Atoms & Outputs & JAX / s & PyTorch / s & DFT / s & DFT SD / s\\
\midrule
8 & EF & 0.0116 & 0.0540 & 7.6816 & 1.7405\\
8 & EFH & 0.0573 & 2.1287 & 26.1519 & 4.6141\\
12 & EF & 0.0122 & 0.0601 & 15.3223 & 2.7683\\
12 & EFH & 0.0979 & 3.0493 & 73.8293 & 15.4726\\
18 & EF & 0.0136 & 0.0590 & 24.4353 & 2.8801\\
18 & EFH & 0.1594 & 4.4745 & 153.5759 & 13.4381\\
24 & EF & 0.0143 & 0.0593 & 30.6225 & 2.8757\\
24 & EFH & 0.2236 & 5.9880 & 223.8644 & 20.1470\\
\bottomrule
\end{tabular}
\endgroup
\par\smallskip\begin{minipage}{\linewidth}\footnotesize GPU batch size is 1. DFT SD is the population standard deviation across the 32 geometries. EF denotes energy and forces; EFH also includes the full Cartesian Hessian.\end{minipage}
\end{table}

\clearpage
\subsection{Hessian Row Blocks and Numerical Comparison}
\label{sec:si-row-blocks}
To bound peak Hessian memory on the GPU while allowing a single StableHLO export with symbolic array shapes (polymorphic in batch size $B$ and atom count $N$) to serve variable molecular sizes without recompilation, the chunked JAX export compiles a \texttt{vmap} of fixed width $c$ Cartesian rows per block call, clamping out-of-range row indices in any partial final block to $3N-1$ and setting padded rows to zero before assembly, after an initial energy and force pass. By contrast, the unchunked reference ($c=0$) evaluates energy, forces, and all $3N$ Hessian rows in a single fused call. Consequently, block sizes exceeding $3N$ (such as $c=32$ or $64$ at $N=8$, and $c=64$ at $N=12$ or $18$) or leaving large tail remainders (such as two 64-row blocks for $3N=72$ at $N=24$) evaluate $\lceil 3N/c\rceil c > 3N$ derivative rows and exhibit throughput ratios below unity. The separate JAX sweep used $c=1, 2, 4, 8, 16, 32$, and $64$, with relative throughput in main Figure~3c defined as $T(c,N,B)/T(0,N,B)$ at the same $N$ and $B$. Row blocks of eight balance launch overhead against tail padding, retaining 82--88\% of the unchunked throughput at batch size 32.

\begin{table}[H]
\centering
\caption{Relative Hessian throughput for 8 atoms}
\label{tab:si-chunk-8}
\begingroup\small\setlength{\tabcolsep}{4pt}
\begin{tabular}{lrrr}
\toprule
Row block & Batch 1 & Batch 8 & Batch 32\\
\midrule
0 & 1.0000 & 1.0000 & 1.0000\\
1 & 0.0948 & 0.2245 & 0.4097\\
2 & 0.1604 & 0.3345 & 0.5426\\
4 & 0.2631 & 0.4906 & 0.7164\\
8 & 0.4749 & 0.6713 & 0.8691\\
16 & 0.5337 & 0.6350 & 0.7104\\
32 & 0.7269 & 0.6883 & 0.7043\\
64 & 0.5191 & 0.3643 & 0.3343\\
\bottomrule
\end{tabular}
\endgroup
\par\smallskip\begin{minipage}{\linewidth}\footnotesize Row block 0 is the normalization reference.\end{minipage}
\end{table}

\begin{table}[H]
\centering
\caption{Relative Hessian throughput for 12 atoms}
\label{tab:si-chunk-12}
\begingroup\small\setlength{\tabcolsep}{4pt}
\begin{tabular}{lrrr}
\toprule
Row block & Batch 1 & Batch 8 & Batch 32\\
\midrule
0 & 1.0000 & 1.0000 & 1.0000\\
1 & 0.0892 & 0.2482 & 0.4720\\
2 & 0.1495 & 0.3667 & 0.6203\\
4 & 0.2509 & 0.5292 & 0.7795\\
8 & 0.4049 & 0.6854 & 0.8362\\
16 & 0.5071 & 0.6215 & 0.7228\\
32 & 0.5113 & 0.5164 & 0.5470\\
64 & 0.6202 & 0.4593 & 0.4923\\
\bottomrule
\end{tabular}
\endgroup
\par\smallskip\begin{minipage}{\linewidth}\footnotesize Row block 0 is the normalization reference.\end{minipage}
\end{table}

\begin{table}[H]
\centering
\caption{Relative Hessian throughput for 18 atoms}
\label{tab:si-chunk-18}
\begingroup\small\setlength{\tabcolsep}{4pt}
\begin{tabular}{lrrr}
\toprule
Row block & Batch 1 & Batch 8 & Batch 32\\
\midrule
0 & 1.0000 & 1.0000 & 1.0000\\
1 & 0.1044 & 0.3312 & 0.5191\\
2 & 0.1724 & 0.4784 & 0.6264\\
4 & 0.2829 & 0.6560 & 0.7775\\
8 & 0.4577 & 0.7564 & 0.8225\\
16 & 0.5683 & 0.7723 & 0.7668\\
32 & 0.7066 & 0.7538 & 0.7727\\
64 & 0.7603 & 0.6903 & 0.6857\\
\bottomrule
\end{tabular}
\endgroup
\par\smallskip\begin{minipage}{\linewidth}\footnotesize Row block 0 is the normalization reference.\end{minipage}
\end{table}

\begin{table}[H]
\centering
\caption{Relative Hessian throughput for 24 atoms}
\label{tab:si-chunk-24}
\begingroup\small\setlength{\tabcolsep}{4pt}
\begin{tabular}{lrrr}
\toprule
Row block & Batch 1 & Batch 8 & Batch 32\\
\midrule
0 & 1.0000 & 1.0000 & 1.0000\\
1 & 0.1213 & 0.3822 & 0.5744\\
2 & 0.2004 & 0.5278 & 0.6920\\
4 & 0.3351 & 0.7549 & 0.8448\\
8 & 0.5204 & 0.8454 & 0.8808\\
16 & 0.6256 & 0.8428 & 0.8441\\
32 & 0.6328 & 0.6654 & 0.6856\\
64 & 0.4846 & 0.4592 & 0.4581\\
\bottomrule
\end{tabular}
\endgroup
\par\smallskip\begin{minipage}{\linewidth}\footnotesize Row block 0 is the normalization reference.\end{minipage}
\end{table}

Table~\ref{tab:si-chunk-numerics} gives the mean and maximum absolute differences between energy, force, and Hessian outputs obtained with blocks of eight rows and without blocking on the same structures.
Across all seven block sizes and four atom counts, the largest Hessian mean absolute difference from the unblocked calculation was $7.6\times10^{-4}$~eV~\AA$^{-2}$, and the largest absolute difference for an individual Hessian element was $4.7\times10^{-2}$~eV~\AA$^{-2}$.

\begin{table}[H]
\centering
\caption{Differences between outputs obtained with blocks of eight rows and without blocking}
\label{tab:si-chunk-numerics}
\begingroup\small\setlength{\tabcolsep}{4pt}
\begin{tabular}{rlrr}
\toprule
Atoms & Quantity & MAE & Maximum\\
\midrule
8 & energy & 5.255e-05 & 1.982e-04\\
8 & force & 7.786e-05 & 6.698e-04\\
8 & hessian & 3.383e-04 & 1.116e-02\\
12 & energy & 4.795e-05 & 1.351e-04\\
12 & force & 6.837e-05 & 5.584e-04\\
12 & hessian & 2.073e-04 & 1.505e-02\\
18 & energy & 4.390e-05 & 1.821e-04\\
18 & force & 5.744e-05 & 5.333e-04\\
18 & hessian & 1.264e-04 & 9.903e-03\\
24 & energy & 4.022e-05 & 1.517e-04\\
24 & force & 3.760e-05 & 3.194e-04\\
24 & hessian & 8.208e-05 & 1.062e-02\\
\bottomrule
\end{tabular}
\endgroup
\par\smallskip\begin{minipage}{\linewidth}\footnotesize Units are eV for energy, eV \AA$^{-1}$ for forces, and eV \AA$^{-2}$ for Hessians. The columns report the mean and maximum absolute differences between JAX evaluations of the same structures with and without Hessian row blocking.\end{minipage}
\end{table}

\clearpage
\subsection{JAX Service Execution and Timing Boundaries}
\label{sec:si-jax-performance}
\label{sec:si-timing-boundaries}
\noindent\textbf{Serving models and request shape.}
The pathway calculations used two inference exports of the final HARP (EFH) checkpoint after $10^6$ updates: an E/F export for gradient requests and an E/F/H export for Hessian requests. The inference exports used JAX 0.8.1 and revision \texttt{22e053d6c} of the customized DeePMD-kit v3 JAX backend\cite{Zeng2025DeePMDkit} (\url{https://github.com/jinzhezenggroup/deepmd-kit}, \texttt{harp} branch). The descriptor and fitting networks use float32 precision. Incoming coordinates are converted to NumPy float64, and the E/F/H service also converts its output arrays to float64. Each socket request supplies one 12-atom KHP geometry. A gradient request returns energy and forces, whereas a Hessian request returns energy, forces, and the full $36\times36$ Cartesian Hessian. Hessian inference evaluates blocks of eight Cartesian rows. Each persistent server processes requests sequentially. Parallel pathway workers use separate server processes.

\medskip\noindent\textbf{Execution configurations.}
Each job was allocated one GPU in the H200 compute group, 20 CPUs, and 200~GiB host memory. The combined search and NEB validation configurations additionally specified 64~GiB shared memory. The later search and validation configurations set \texttt{OMP\_NUM\_THREADS}, \texttt{MKL\_NUM\_THREADS}, and \texttt{OPENBLAS\_NUM\_THREADS} to one and disabled XLA client memory preallocation. Table~\ref{tab:si-jax-execution} lists the worker configurations.

\begin{table}[htbp]
\centering
\caption{Worker configurations for KHP searches and validation}
\label{tab:si-jax-execution}
\small
\begin{tabular}{p{0.28\textwidth}p{0.62\textwidth}}
\toprule
Batch / stage & Execution organization \\
\midrule
\raggedright Combined search, 512 shards & 64 launch groups, each configured to run eight logical shards concurrently. \\
\raggedright Separate E/F searches & 64 launch groups, each launching eight NEB and eight DE-GSM workers concurrently, with independent services. \\
\raggedright NEB TS/frequency/IRC & 64 jobs with one GPU each, running one validation worker per job. \\
\raggedright NEB/DE-GSM searches & 64 jobs with one GPU each: eight NEB workers per job; seven jobs additionally launch one DE-GSM worker. \\
\raggedright NEB/DE-GSM TS/frequency/IRC & 64 jobs with one GPU each; NEB and DE-GSM stages within a job run sequentially, with one active validation worker. \\
\raggedright SE-GSM search and validation & One GPU and one active worker per job; candidates are processed sequentially. Search and validation use separate persistent E/F and E/F/H services. \\
\bottomrule
\end{tabular}
\end{table}

\medskip\noindent\textbf{Timing boundaries and aggregation.}
The server uses \texttt{time.perf\_counter} to time each evaluation. Timing begins after the socket connection is accepted and before the request is received and decoded. It includes geometry construction, model execution, transfer of results to host arrays, unit conversion, and construction of the response lists. Timing ends before response JSON serialization, socket transmission, and writing of the request log. Host conversion synchronizes the evaluated outputs. The reported quantity is therefore elapsed model service time under the recorded worker concurrency.

E/F and Hessian calls form separate categories. An E/F/H request contributes one Hessian call and its full service time to the Hessian category. Server loading is timed separately. The E/F/H server performs an explicit startup sequence comprising an E/F evaluation, an E/F consistency evaluation using the Hessian export, and a Hessian evaluation; this warm-up is recorded before the server becomes ready. These startup evaluations are accounted for separately from the request totals in Tables~\ref{tab:si-search-cost} and~\ref{tab:si-validation-cost}. The E/F service starts accepting requests after loading, so compilation during its first request contributes to the measured service time. Further compilation triggered within ordinary requests likewise contributes to those requests.

For each method and stage, the reported mean is the sum of attributed calls or elapsed times divided by the number of unique candidates in the timed cohort for that stage. Distinct executed retries contribute to the numerator; references that reuse an existing result retain the original execution. Candidate inclusion follows stage entry, including paths that subsequently fail optimization or chemical validation. The search cohorts contain 7,271 NEB, 6,723 DE-GSM, and 7,269 SE-GSM candidates (Table~\ref{tab:si-search-cost}). For DE-GSM, this cohort comprises the candidates with independently recorded search timings. All 7,271 pairs served as DE-GSM input, and 7,255 gave model TS validation results (Table~\ref{tab:si-search-funnel}). The TS, frequency, and IRC cohorts contain 7,271, 5,049, and 6,774 candidates (Table~\ref{tab:si-validation-cost}), and the DE-GSM cohort comprises the candidates whose timings for these stages are separable from the search stage. DE-GSM timings include 6,740 attempts for 6,723 unique candidates. Search worker times sum individual pathway execution timers. Validation worker times sum matched shard timers for that stage and are divided by the corresponding candidate count. Concurrent workers each contribute their own elapsed time. Table~\ref{tab:si-group-cost} separately aggregates the selected model representatives and associated DFT stages by the 1,329 candidate groups; its denominator and timing unit follow that accounting by candidate group.

\clearpage
\subsection{Computational Costs of KHP Exploration}
\label{sec:si-exploration-costs}
Mean values per candidate in Tables~\ref{tab:si-search-cost} and~\ref{tab:si-validation-cost} include failed attempts and executed retries and are divided by the number of unique candidates in each timed cohort, using the service and worker timing intervals defined in Section~\ref{sec:si-timing-boundaries}.

\begin{table}[H]
\centering
\caption{Mean costs of the pathway search stage on the model surface}
\label{tab:si-search-cost}
\small\begin{tabular}{lrrrr}
\toprule
Method & $N$ & EF calls & Model / s & Worker / s\\
\midrule
NEB & 7271 & 26381.31 & 1167.41 & 1194.19\\
DE-GSM & 6723 & 1780.72 & 40.91 & 260.61\\
SE-GSM & 7269 & 670.40 & 8.41 & 99.51\\
\bottomrule
\end{tabular}
\par\medskip\begin{minipage}{\linewidth}\footnotesize
EF calls evaluate energy and forces. All three search cohorts have zero Hessian requests. $N$ counts unique candidates in each timed search cohort. For DE-GSM, $N$ comprises the candidates with independently recorded search timings.
\end{minipage}
\end{table}

\begin{table}[H]
\centering
\caption{Mean costs of model TS optimization, frequencies, and IRC}
\label{tab:si-validation-cost}
\small\begin{tabular}{lrrrrrr}
\toprule
Method & $N$ & EF calls & H calls & H / s & Model / s & Worker / s\\
\midrule
NEB & 7271 & 426.81 & 366.87 & 37.01 & 41.91 & 47.50\\
DE-GSM & 5049 & 465.96 & 397.26 & 41.17 & 46.71 & 50.79\\
SE-GSM & 6774 & 405.47 & 335.74 & 32.22 & 36.56 & 44.67\\
\bottomrule
\end{tabular}
\par\medskip\begin{minipage}{\linewidth}\footnotesize
H denotes a full Hessian request. Model time is the service time on the server for EF and Hessian requests, and worker time sums the matched stage timers. $N$ counts unique candidates with timings for model TS optimization, frequency analysis, and IRC. For DE-GSM, $N$ is the subset of 5,049 candidates whose timings for these stages are separable from the search stage. Means exclude server warm-up. Cohorts differ from the search cohorts.
\end{minipage}
\end{table}

\begin{table}[H]
\centering
\caption{Observed cumulative stage costs per candidate group}
\label{tab:si-group-cost}
\small\begin{tabular}{lrrrrr}
\toprule
Representative & $N$ & Search / s & Validation / s & Model / s & DFT / s\\
\midrule
NEB & 314 & 1131.39 & 79.04 & 1210.43 & 9136.99\\
DE-GSM & 383 & 238.62 & 67.05 & 305.67 & 9789.54\\
SE-GSM & 632 & 115.51 & 67.23 & 182.74 & 9041.09\\
All groups & 1329 & 391.01 & 69.97 & 460.98 & 9279.44\\
\bottomrule
\end{tabular}
\par\medskip\begin{minipage}{\linewidth}\footnotesize
Each candidate group contributes one representative HARP pathway and is classified by the search method that produced it. $N$ is the number of groups. Search and Validation give the mean times for pathway search and for subsequent transition state optimization, frequency analysis, and IRC tracing, respectively. Model is their sum. DFT gives the mean per group of the recorded validation stage times, summed over all attempts within each group, including repeated and unsuccessful calculations. All times are in seconds.
\end{minipage}
\end{table}

\clearpage
\section{Reaction Searches, Stationary Point Classification, and Inventory Coverage}
\label{sec:si-search}

\subsection{Reaction Searches and DFT Validation}
\label{sec:si-search-funnel-sec}
\begin{figure}[htbp]
\centering
\includegraphics[width=\linewidth]{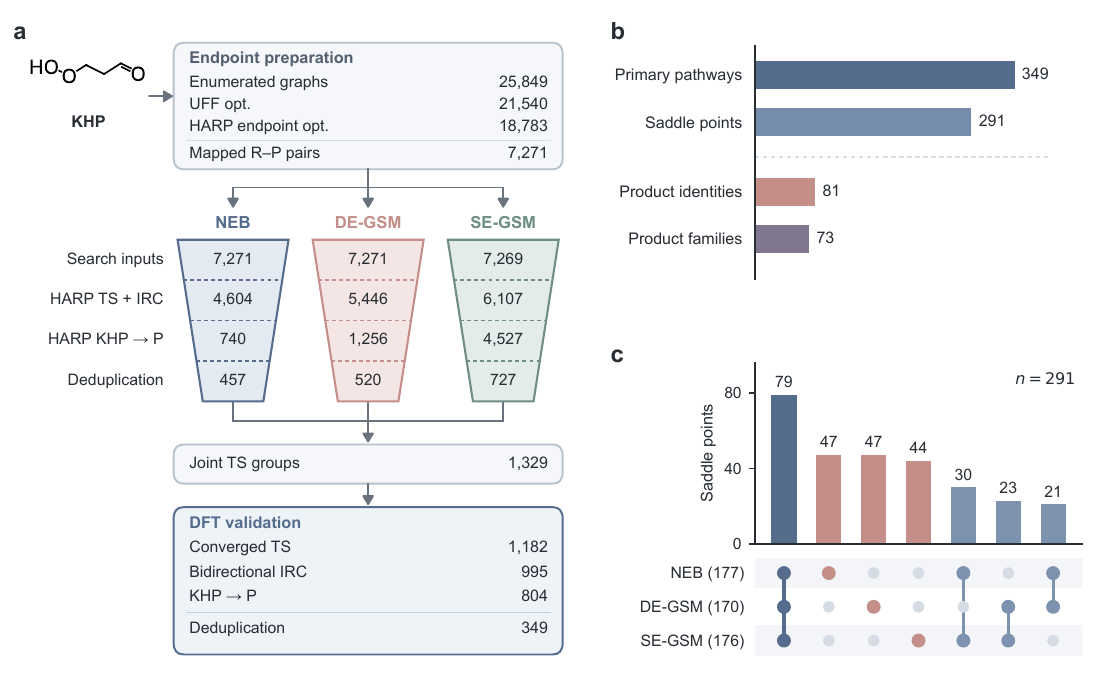}
\caption{Multistage reaction search and DFT validation workflow for KHP. (a) Retention counts from YARP connectivity enumeration (25,849 topologies) through UFF geometry screening (21,540), HARP endpoint optimization (18,783), and resonance grouping with atom mappings (7,271 R--P pairs), followed by parallel NEB, DE-GSM, and SE-GSM searches, HARP transition state and bidirectional IRC screening, joint grouping (1,329 candidate groups), and restricted singlet B3LYP/6-31+G(d) validation and deduplication (349 primary pathways; Table~\ref{tab:si-search-funnel}). (b) Resulting stationary point and product inventories, separating pathway counts and saddle point counts after merging mirror pairs (349 and 291, left of dashed line) from physical product identities and connectivity families (81 and 73, right). (c) Intersection of the 291 distinct saddle points across NEB (177), DE-GSM (170), and SE-GSM (176), highlighting saddle points located exclusively by a single search method.}
\label{fig:si-search-funnel}
\end{figure}

Figure~\ref{fig:si-search-funnel} and Table~\ref{tab:si-search-funnel} summarize the candidates, groups, pathways, and saddle points retained at each stage of the search and validation.

\begin{table}[htbp]
\centering
\caption{Enumeration, pathway search, DFT validation, and coverage stratified by barrier for KHP}
\label{tab:si-search-funnel}
\begin{minipage}{\linewidth}
\singlespacing\footnotesize
\setlength{\tabcolsep}{3.2pt}
\renewcommand{\arraystretch}{0.95}
\textbf{A. Stage-by-stage candidate, group, and pathway counts}\par\smallskip
\begin{tabular*}{\linewidth}{@{}p{0.56\linewidth}@{\extracolsep{\fill}}rrrr@{}}
\toprule
Stage & NEB & DE-GSM & SE-GSM & Total\\
\midrule
\multicolumn{5}{@{}l}{\textit{Common pool}}\\
YARP topologies with up to three broken and three formed bonds & & & & 25,849\\
Passed UFF geometry and connectivity checks & & & & 21,540\\
Converged model endpoints & & & & 18,783\\
Mapped reactant--product pairs after identity reassignment and deduplication & & & & 7,271\\
\addlinespace[2pt]
\multicolumn{5}{@{}l}{\textit{Model searches}}\\
Pairs used as search input & 7,271 & 7,271 & 7,269\textsuperscript{\emph{a}} & \\
Candidates with model TS validation results & 7,271 & 7,255 & 6,774 & \\
Converged TS with one projected frequency below $-20$~cm$^{-1}$ and both IRC directions meeting the force criterion or reaching the step limit & 4,604 & 5,446 & 6,107 & \\
IRC connecting KHP to a different product & 740 & 1,256 & 4,527 & 6,523\\
Groups from clustering within each method & 457 & 520 & 727 & \\
\addlinespace[2pt]
\multicolumn{5}{@{}l}{\textit{Joint model groups}}\\
Joint groups selected for DFT validation & & & & 1,329\\
\quad With at least one fully converged bidirectional IRC & & & & 992\\
\quad With only candidates reaching the IRC step limit & & & & 337\\
\addlinespace[2pt]
\multicolumn{5}{@{}l}{\textit{DFT validation of groups}}\\
Converged TS with one imaginary frequency & & & & 1,182\\
Bidirectional IRC with both endpoints optimized to identified minima & & & & 995\\
\quad Connecting KHP to a different product & & & & 804\\
\quad Connections between other species & & & & 66\\
\quad Same identity at both endpoints & & & & 125\\
\addlinespace[2pt]
\multicolumn{5}{@{}l}{\textit{DFT pathways and saddle points}}\\
Distinct DFT records for the 804 direct KHP groups & & & & 762\\
Pathways after deduplication & & & & 349\\
Saddle points after merging 58 enantiomeric pairs & & & & 291\\
Distinct product identities & & & & 81\\
Product families defined by atomic connectivity & & & & 73\\
\bottomrule
\end{tabular*}
\smallskip\raggedright
DFT counts refer to restricted singlet B3LYP/6-31+G(d). Model groups and DFT pathways were clustered under a common endpoint atom mapping by proper rotation, with a TS RMSD threshold of 0.05~\AA{} for heavy atoms (model) or all atoms (DFT). Several groups can share a DFT record. Product identities retain electronic and stereochemical distinctions. Section~\ref{sec:si-data-index} identifies the candidate and group records underlying these counts.\par
\smallskip
\textsuperscript{\emph{a}}Two pairs gave no instructions for forming or breaking bonds.\par
\end{minipage}
\end{table}

\begin{table}[htbp]
\ContinuedFloat
\centering
\caption{Enumeration, pathway search, DFT validation, and coverage stratified by barrier for KHP (continued)}
\begin{minipage}{\linewidth}
\singlespacing\footnotesize
\setlength{\tabcolsep}{3.2pt}
\renewcommand{\arraystretch}{0.95}
\textbf{B. Coverage across search methods stratified by local electronic barrier (\kcalmol)}\par\smallskip
\begin{tabular*}{\linewidth}{@{}l@{\extracolsep{\fill}}rrrrrrccr@{}}
\toprule
 & \multicolumn{6}{c}{Distinct saddle points ($n=291$)} & \multicolumn{2}{c}{Families ($n=73$)\textsuperscript{\emph{b}}} & Grambow\\
\cmidrule(lr){2-7}\cmidrule(lr){8-9}
Barrier bin & $n$ & NEB & DE & SE & All 3 & Single only & Reached & 800~K lead & TS match\textsuperscript{\emph{c}}\\
\midrule
$<50$      &   7 &   6 &   6 &   7 &  5 &   0 (0.0\%)  &  4/4/4   &  4/4/4   &  4/4 (100\%)\\
$50$--$70$ &  77 &  53 &  52 &  58 & 31 &  22 (28.6\%) & 15/16/18 & 14/12/16 & 17/23 (73.9\%)\\
$70$--$90$ & 138 &  77 &  78 &  79 & 32 &  74 (53.6\%) & 27/27/29 & 22/20/19 & 15/26 (57.7\%)\\
$\geq90$   &  69 &  41 &  34 &  32 & 11 &  42 (60.9\%) & 15/9/10  & 11/8/10  &  6/11 (54.5\%)\\
\midrule
Total      & 291 & 177 & 170 & 176 & 79 & 138 (47.4\%) & 61/56/61 & 51/44/49 & 42/64 (65.6\%)\\
\bottomrule
\end{tabular*}
\smallskip\raggedright
A search method is credited with a distinct saddle point when at least one model candidate from that method belongs to a candidate group validated to that saddle point. Abbreviations: DE, DE-GSM; SE, SE-GSM.\par
\smallskip
\textsuperscript{\emph{b}}Binned by family minimum local electronic barrier ($n=4,18,33,18$ families across the four bins); entries are ordered NEB/DE-GSM/SE-GSM for any saddle point in the family (Reached) and for the saddle point with the largest harmonic TST contribution with Wigner tunneling correction at 800~K (800~K lead; Section~\ref{sec:si-tst-rates}).\par
\textsuperscript{\emph{c}}Strictly matched channels over the 64 reference channels with published atom mappings, binned by published barrier.\par
\end{minipage}
\end{table}

YARP enumeration of up to three deleted and three added connectivity edges generated 25,849 mapped candidate topologies.\cite{Zhao2021YARP} After UFF geometry preparation,\cite{Rappe1992UFF} bonds were assigned using distance cutoffs of 1.00~\AA{} (H--H), 1.30~\AA{} (C--H), 1.25~\AA{} (O--H), 1.90~\AA{} (C--C), 1.80~\AA{} (C--O), and 2.00~\AA{} (O--O). The resulting bond graph indexed by atom matched the enumerated graph for 21,540 candidates. ASE FIRE endpoint optimization\cite{Larsen2017ASE,Bitzek2006FIRE} used a maximum of 300 steps, a maximum step of 0.05~\AA{}, and a maximum force threshold of 0.002~$E_h$~\AA$^{-1}$. The 18,783 converged endpoints were grouped by Lewis resonance family with atom mapping, accounting for formal charges, nonbonded electrons, bond orders, and $R/S$ and $E/Z$ stereochemistry. This procedure yielded 7,271 mapped endpoint pairs, comprising 1,200 identities retained from the original assignments and 6,071 additional identities assigned from the optimized structures. Within each mapped identity, the endpoint of lowest energy was selected, with reaction index used to resolve ties. Connectivity was free to change during endpoint optimization and subsequent transition state refinement and IRC following. In Figure~5a, $m$ and $n$ count the decreases and increases in endpoint bond orders, respectively, including changes in multiple bonds. The 349 pathways contain nine $b_4f_4$, four $b_5f_5$, and four $b_6f_6$ paths. Nine of these 17 paths also exceed three connectivity edge changes in at least one direction; the other eight remain within that edge count limit. Merging enantiomeric pairs gives the eight $b_4f_4$, three $b_5f_5$, and three $b_6f_6$ saddle points shown in Figure~5a (Section~\ref{sec:si-reference-matching}).

MAPLE IDPP/NEB/CI-NEB\cite{Wang2026MAPLE,Smidstrup2014IDPP,Henkelman2000CINEB} searches used the optimized reactant and product geometries, 12 total images, dynamic springs, and up to 500 iterations per stage. Maximum/RMS force thresholds were 0.02/0.01~$E_h$~\AA$^{-1}$ for NEB and 0.003/0.002~$E_h$~\AA$^{-1}$ for CI-NEB. The resulting TS guesses were passed to model TS refinement, including guesses retained when the path search reached its iteration limit.

DE-GSM\cite{Zimmerman2013GSM} used the optimized mapped endpoint pairs with \texttt{SM\_TYPE=\allowbreak GSM} and \texttt{NNODES=\allowbreak 12}. SE-GSM\cite{Zimmerman2015SEGSM} started from the reactant geometry and used ADD/BREAK instructions derived from the connectivity difference between each endpoint pair, with \texttt{SM\_TYPE=\allowbreak SSM} and a node limit of 30. Two pairs produced no ADD/BREAK instructions, giving 7,269 SE-GSM launches from the pool of 7,271 pairs. Both modes used \texttt{MAX\_OPT\_ITERS=\allowbreak 100}, \texttt{STEP\_OPT\_ITERS=\allowbreak 100}, \texttt{CONV\_TOL=\allowbreak 0.0005}, and \texttt{ADD\_NODE\_TOL=\allowbreak 0.1}. Final TS refinement within GSM used \texttt{TS\_FINAL\_OPT=\allowbreak 150}, \texttt{TS\_CONV\_TOL=\allowbreak 0.0001}, and \texttt{TS\_GRAD\_MAX\_TOL=\allowbreak 0.005}.

MAPLE RS-PRFO\cite{Wang2026MAPLE} refined model transition states for up to 256 iterations using the full Cartesian Hessian. Maximum/RMS force thresholds were 0.0095/0.005~$E_h$~\AA$^{-1}$, and maximum/RMS displacement thresholds were 0.0018/0.0012~\AA. Exactly one projected frequency below $-20$~cm$^{-1}$ was required. Bidirectional Gonzalez--Schlegel IRC calculations\cite{Gonzalez1989IRC} used up to 150 steps per direction and Hessian recalculation at each microstep, with maximum/RMS force thresholds of 0.002/0.0005~$E_h$~\AA$^{-1}$. Candidates whose model IRCs met the force criterion in both directions and supplementary candidates whose model IRCs reached the step limit entered the DFT candidate pool. Model paths were grouped by joint endpoint identity and atom mapping, using connected components of the TS heavy-atom RMSD $\leq0.05$~\AA{} relation under proper rotation. These criteria yielded 1,329 candidate groups for DFT validation (Table~\ref{tab:si-search-funnel}).

A search method is credited with a DFT saddle point if one of its model candidates belongs to a group linked to that saddle point. Stratified by local electronic barrier (Table~\ref{tab:si-search-funnel}B), all seven distinct saddle points below 50~\kcalmol{} were located by at least two methods (five by all three), and every method recovered the 800~K leading saddle point in all four families in this regime, as well as all four mappable Grambow reference transition states. Saddle points found by a single method account for 28.6\% (22/77: 5 NEB, 9 DE-GSM, 8 SE-GSM) at 50--70~\kcalmol{}, 53.6\% (74/138: 25 NEB, 25 DE-GSM, 24 SE-GSM) at 70--90~\kcalmol{}, and 60.9\% (42/69: 17 NEB, 13 DE-GSM, 12 SE-GSM) at or above 90~\kcalmol{}, where double-ended NEB reaches 15 of the 18 families in this regime compared with nine for DE-GSM and ten for SE-GSM. Because the RMSD used for grouping includes only heavy atoms, we compared individual transition structures to assess the orientation of the hydroperoxy hydrogen (H$_B$, atom H12). For R33, the SE-GSM candidate used to initiate the DFT optimization of P116 (D0033) had an H12$\cdots$O2 distance of 1.72~\AA, which shortened to 1.70~\AA{} upon optimization. A DE-GSM candidate in a separate group linked to P116 had an H12$\cdots$O2 distance of 4.50~\AA. For R70, four of the five model candidates in the group linked to P102 (D0019) were closest to P102. The fifth, a DE-GSM candidate, was closest to P132 (D0050), with an all-atom RMSD of 0.145~\AA{} after alignment by proper rotation using a common atom mapping for both endpoints. The C5--O8--O11--H$_B$ dihedral angles in the DFT structures of P102 and P132 were $-102^\circ$ and $+160^\circ$, respectively.

Gaussian 16 Revision B.01\cite{Frisch2016Gaussian16} calculations used four CPU cores and 14~GB memory. The primary set used B3LYP/6-31+G(d),\cite{Becke1993B3LYP,Lee1988LYP,Frisch1984Basis} charge zero, and the restricted Kohn--Sham (RKS) singlet surface for transition states, IRCs, endpoint optimizations, and harmonic frequencies. The baseline stages were as follows; all used \texttt{NoSymm}.
\begin{description}
\item[TS optimization:] \texttt{Opt=\allowbreak (TS,\allowbreak CalcAll,\allowbreak NoEigenTest,\allowbreak MaxCycles=\allowbreak 100) Freq}.
\item[Bidirectional IRC:] \mbox{}\par
{\small\texttt{IRC=\allowbreak (Forward/Reverse,\allowbreak LQA,\allowbreak CalcAll,\allowbreak MaxPoints=\allowbreak 150)}}\par
with \texttt{Geom=\allowbreak AllCheck Guess=\allowbreak Read} from the same optimized TS checkpoint.
\item[Endpoint optimization:] \mbox{}\par
\texttt{Opt=\allowbreak (CalcFC,\allowbreak Tight,\allowbreak MaxCycles=\allowbreak 200) Freq},\par
\texttt{SCF=\allowbreak (Tight,\allowbreak XQC,\allowbreak MaxCycle=\allowbreak 512)}, and \texttt{Int=\allowbreak UltraFine}.
\end{description}
Individual paths were completed through continuation and reoptimization at the same level of theory. IRC continuations used \texttt{IRC=\allowbreak (Restart,\allowbreak Forward/Reverse,\allowbreak LQA,\allowbreak CalcAll,\allowbreak MaxPoints=\allowbreak 450)}. Endpoint reoptimizations extended the optimization limit to 600 cycles using \texttt{MaxCycles=\allowbreak 600} and \texttt{IOp(1/152=\allowbreak 600)}; Runs in Cartesian coordinates additionally used \texttt{Cartesian,\allowbreak CalcAll,\allowbreak MaxStep=\allowbreak 10}. These endpoint calculations retained \texttt{Tight} optimization, \texttt{SCF=\allowbreak (Tight,\allowbreak XQC,\allowbreak MaxCycle=\allowbreak 512)}, and \texttt{Int=\allowbreak UltraFine}. Separate frequency calculations characterized endpoints completed in earlier optimization stages.

DFT acceptance required a converged TS with one imaginary frequency, bidirectional IRC connection evidence, and optimized endpoints with zero imaginary frequencies. Table~\ref{tab:si-ts-wavefunction-stability} summarizes the available wavefunction stability results for the transition structures. For R33, Table~\ref{tab:si-r33-uks} compares RKS and stable UKS electronic energies at the fixed RKS geometries of P116 (D0033), P171 (D0091), and P239 (D0471) and their respective reactant minima. All-atom TS RMSD $\leq0.05$~\AA{}, proper rotation, and joint endpoint chemical, electronic, and stereochemical mappings defined internal DFT path identity, with paths grouped by connected components.

\subsection{Product Families, Enantiomers, and Reactant Conformers}
\label{sec:si-families-conformers}
\label{sec:si-enantiomers}
\label{sec:si-conformers}
Physical product identities retain electronic and stereochemical distinctions. For comparison with the Grambow inventory,\cite{Grambow2018KHP} product connectivity families use graphs labeled by element with explicit hydrogens, with bond orders, charges, stereochemistry, and electronic states recorded separately. The 349 current pathways yield 81 physical product identities that map to 73 product connectivity families (Figure~\ref{fig:si-family-atlas}): 65 families each contain one identity, and 8 each contain two. The 73 current families and 54 reference families share 46 families, leaving 27 families unique to this work and 8 unique to the reference inventory. Their union therefore contains $46+27+8=81$ product connectivity families.

Evaluated on the restricted singlet surface in the gas phase, two enantiomeric pathways (D0027 and D0260 in F48, representing one distinct saddle point) yield \ce{O2} and cyclopropanol on the closed-shell singlet surface rather than triplet \ce{O2} in its ground state, and eight pathways across four families (three in R31, three in F2, one in N05, and one in N10) dissociate heterolytically into separated \ce{OH-} and cationic fragments with nonzero net fragment charges. Neutral dipolar species such as \ce{CO} and carbonyl oxides carry zero net fragment charge and are not classified as separated ion pairs. These pathways are retained for completeness of the RKS stationary point inventory.

\medskip\noindent\textbf{Enantiomeric transition structures.}
Pathway deduplication used proper rotations only, so mirror image transition structures were retained as separate pathways. Two transition structures of the same product family were identified as an enantiomeric pair when their electronic energies agreed within 0.02~\kcalmol, all 66 interatomic distances agreed within 0.01~\AA{} after sorting by element pair, and every well-defined signed volume spanned by four heavy atoms, evaluated in the common chemical numbering, changed sign. Fifty-eight pairs satisfy these criteria. Within the pairs, the largest interatomic distance deviation is 0.0042~\AA, the largest energy difference 0.0016~\kcalmol, and the largest frequency difference 2.7~cm$^{-1}$, whereas the closest pair of transition structures not assigned as enantiomers differs by 0.24~\AA{} in at least one interatomic distance. Merging the pairs gives 291 saddle points that are distinct up to reflection. Table~1 of the main text reports method coverage on this basis, and network statistics treat each enantiomeric pair as one saddle point. The nine R70 pathways, the 12 pathways in the R33 product family F13, and the R40 case pathways contain no enantiomeric pairs.

\medskip\noindent\textbf{Reactant conformer families.}
The 349 optimized KHP reactant minima were clustered by all-atom RMSD after optimal superposition, with permutation of equivalent hydrogens. Under proper rotation they form 41 conformers; allowing reflection merges these into 22 conformer families (Table~\ref{tab:si-conformers}). Both counts are unchanged for RMSD thresholds from 0.02 to 0.20~\AA; within a cluster, the largest RMSD is 0.0021~\AA{} and the largest energy spread 0.0024~\kcalmol. All 349 minima have 30 real harmonic frequencies. The families span 2.09~\kcalmol{} in electronic energy. DE-GSM pathways start from all 22 families and NEB and SE-GSM pathways from 20 each. P132 starts from RF12 (1.38~\kcalmol) and P207 from RF04 (0.52~\kcalmol), so the lower P132 barrier does not arise from a more stable starting conformer. Because every local barrier is referenced to a conformer within 2.09~\kcalmol{} of the lowest one, placing all saddle points on a common energy scale changes no barrier by more than this amount.

\begin{table}[H]
\centering
\caption{KHP reactant conformer families of the 349 pathways}\label{tab:si-conformers}
\footnotesize
\begin{tabular}{lrrrrrrrr}
\toprule
Family & $\Delta E$ & Paths & Conformers & DE-GSM & NEB & SE-GSM & $\tau_{\mathrm{C1C3C5O8}}$ & $\tau_{\mathrm{C5O8O11H_B}}$\\
\midrule
RF01 & 0.00 & 31 & 2 & 21 & 17 & 17 & 62 & 74\\
RF02 & 0.02 & 32 & 2 & 17 & 17 & 19 & $-$175 & $-$121\\
RF03 & 0.26 & 28 & 2 & 10 & 17 & 14 & $-$70 & $-$126\\
RF04 & 0.52 & 28 & 2 & 14 & 17 & 10 & $-$43 & 97\\
RF05 & 0.68 & 7 & 2 & 4 & 0 & 4 & $-$179 & $-$119\\
RF06 & 0.92 & 14 & 2 & 4 & 8 & 8 & $-$77 & $-$111\\
RF07 & 0.93 & 26 & 2 & 17 & 13 & 18 & $-$75 & $-$129\\
RF08 & 0.96 & 53 & 2 & 36 & 35 & 43 & 77 & $-$103\\
RF09 & 1.10 & 25 & 2 & 14 & 13 & 9 & 62 & 126\\
RF10 & 1.21 & 7 & 2 & 3 & 3 & 4 & 64 & $-$131\\
RF11 & 1.35 & 14 & 2 & 2 & 9 & 8 & $-$66 & $-$135\\
RF12 & 1.38 & 18 & 2 & 12 & 6 & 12 & $-$75 & 123\\
RF13 & 1.41 & 8 & 2 & 3 & 7 & 5 & 61 & 131\\
RF14 & 1.50 & 11 & 2 & 5 & 8 & 5 & 174 & $-$127\\
RF15 & 1.62 & 12 & 2 & 5 & 8 & 8 & 72 & $-$124\\
RF16 & 1.64 & 3 & 2 & 3 & 0 & 0 & 174 & 142\\
RF17 & 1.71 & 13 & 2 & 5 & 8 & 7 & $-$70 & $-$124\\
RF18 & 1.73 & 4 & 1 & 3 & 2 & 1 & $-$167 & $-$124\\
RF19 & 1.79 & 5 & 2 & 1 & 2 & 2 & $-$170 & 122\\
RF20 & 1.93 & 6 & 2 & 4 & 4 & 4 & $-$79 & 125\\
RF21 & 2.02 & 2 & 1 & 1 & 1 & 0 & 169 & 126\\
RF22 & 2.09 & 2 & 1 & 1 & 1 & 1 & 167 & $-$133\\
\bottomrule
\end{tabular}
\par\medskip\begin{minipage}{\linewidth}\footnotesize
$\Delta E$ is the B3LYP/6-31+G(d) electronic energy in \kcalmol{} relative to the lowest family. Conformers counts sampled mirror image members distinguished under proper rotation. A value of one for RF18, RF21, or RF22 denotes sampling of one enantiomer; every family has optical degeneracy two, which cancels in the rate estimates as described in Section~\ref{sec:si-tst-rates}. Method columns count pathways starting from each family; a pathway found by several methods is counted for each. Dihedral angles (degrees) are given for the representative structure; the sign is reversed for its mirror image.
\end{minipage}
\end{table}

\begin{figure}[p]
\centering
\captionsetup{font={footnotesize,singlespacing}}
\includegraphics[page=1,width=\linewidth,height=0.79\textheight,keepaspectratio]{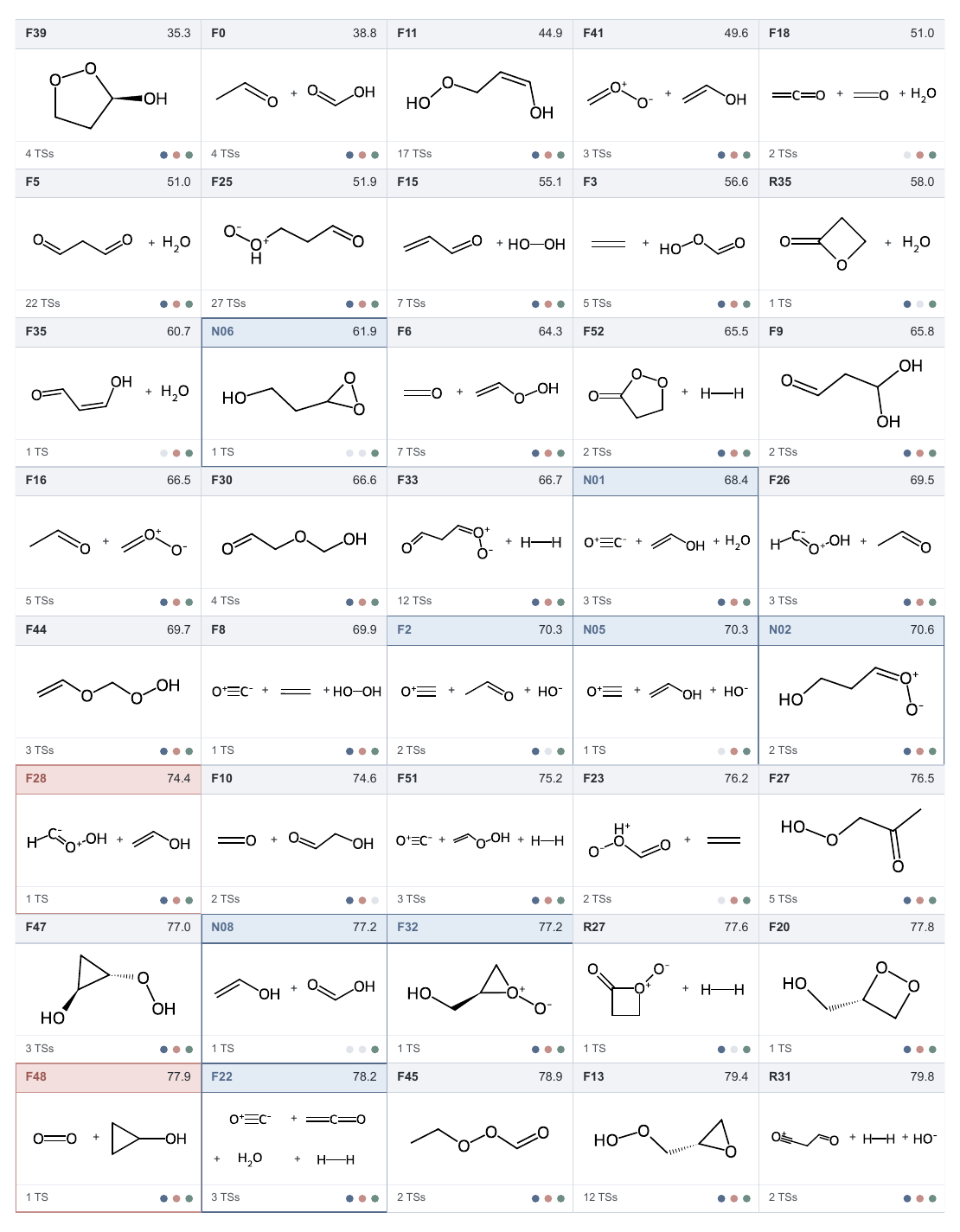}
\caption{Atlas of all 73 KHP product connectivity families located in this work, ordered by lowest local electronic barrier ($\Delta E^\ddagger$ in \kcalmol{} at restricted B3LYP/6-31+G(d), top right of each card). Header colors distinguish the 46 families shared with the Grambow inventory (gray),\cite{Grambow2018KHP} 19 additional families reported in the SC-AFIR, 2021 YARP, or Koerstz inventories (slate blue),\cite{Maeda2019AFIR,Zhao2021YARP,Koerstz2021KHP} and eight previously unreported families corresponding to main Figure~4b (coral). Card footers list the number of saddle points distinct up to reflection in each family (summing to 291 across the 73 families) and search method coverage dots for NEB, DE-GSM, and SE-GSM.}
\label{fig:si-family-atlas}
\end{figure}

\begin{figure}[p]
\ContinuedFloat
\centering
\includegraphics[page=2,width=\linewidth,height=0.86\textheight,keepaspectratio]{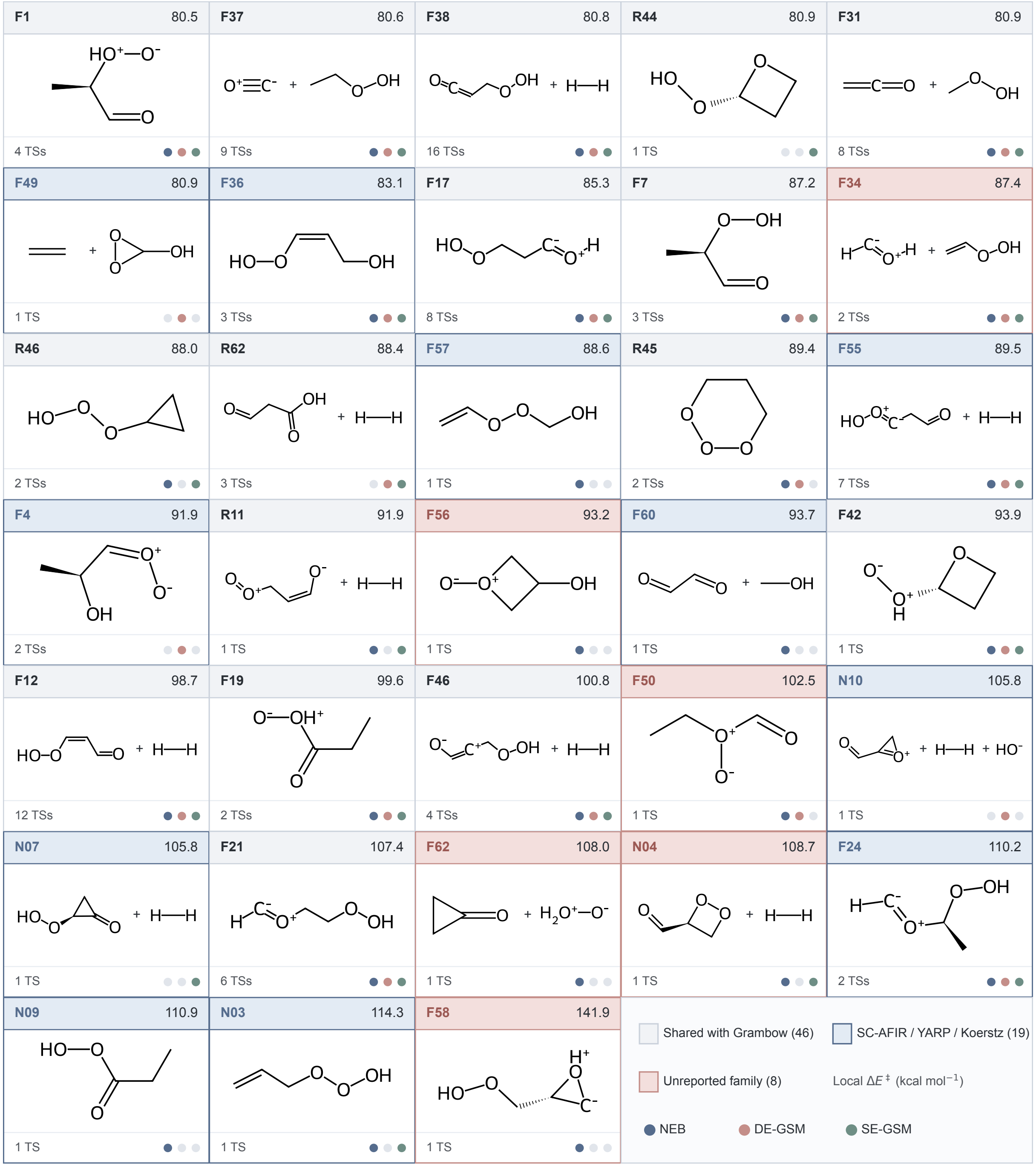}
\caption{Atlas of all 73 KHP product connectivity families located in this work (continued).}
\end{figure}

\clearpage
\subsection{Comparison with the Grambow, YARP, and SC-AFIR Inventories}
\label{sec:si-yarp-comparison}
\label{sec:si-grambow-absent}
Zhao and Savoie explored a multistep KHP decomposition network using YARP.\cite{Zhao2021YARP} We compared the current product families with the 104 products listed in their Supplementary Figure~4 and Table~5. Their Source Data Figure~4 supplies the network edges and the reported routes of lowest barrier from KHP, labeled node 0. Molecular graphs were obtained from the accompanying author repository.

Matching used graph isomorphism labeled by element with all hydrogen atoms and all product fragments retained. Bond orders, formal charges, stereochemistry, and electronic states were treated as separate attributes, following the connectivity family definition used for the current and Grambow inventories.\cite{Grambow2018KHP} Each matched YARP product was then linked to its published route and checked for a direct network edge to node 0. The published route columns retain the authors' route selection based on Gibbs barriers. Of the 104 YARP products, 16 have a direct edge to KHP. The reported routes to the other 88 take two steps for 65 products, three steps for 19, and four steps for four. The three inventories in main Figure~4 include 19 of these 88 products. Seventeen belong to families reached here in one step. The remaining two are R75 (YARP product 59), reported by both Grambow and SC-AFIR (entry 69), and A68 (YARP product 69), contributed to the union by SC-AFIR alone (entry 68). The 18 families contributed solely by SC-AFIR were assigned to the same net transformation classes using the product graphs with explicit hydrogens in Table~SI1. For single acyclic products lacking an atom mapping, heavy-atom graph isomorphism distinguishes hydrogen redistribution on the KHP skeleton from a skeletal rearrangement. A family with several net changes occupies one sector; for example, entry 70 forms a ring containing an O--O bond and releases \ce{H2}, and appears under peroxide cyclization.

Six of the 27 current families absent from the Grambow inventory match products in the YARP network: F36, F57, F60, N03, N08, and N09 correspond to YARP products 126, 31, 71, 27, 96, and 10, respectively (main Figure~4c and Table~\ref{tab:si-yarp-families}A). YARP's reported routes of lowest barrier reach these products through two or three elementary steps. Its published edge list contains no direct connection between these six products and KHP. The current dataset contains eight validated DFT pathways directly connecting KHP to these six families. The other 21 families have no isomorphic product graph among the 104 YARP products. Across all 17 families reached in one step here that appear only downstream of intermediates in YARP (six absent from Grambow and 11 shared with Grambow), Table~\ref{tab:si-yarp-families}B compares each family's lowest local electronic barrier for direct reaction, barrier with zero-point correction, and 298.15~K Gibbs barrier ($\Delta G^\ddagger_{298}$) with the individual and highest step B3LYP/6-31+G(d) $\Delta G^\ddagger$ values along the published YARP route: the direct $\Delta G^\ddagger_{298}$ is lower by 8.25--21.39~\kcalmol{} in four families shared with Grambow (F0, 38.93 versus 48.02~\kcalmol{}; F18, 45.58 versus 66.97~\kcalmol{}; F51, 68.82 versus 82.81~\kcalmol{}; and F21, 105.45 versus 113.70~\kcalmol{}), similar in F35 ($56.85$ versus $58.68$~\kcalmol{}), and higher by 4.18--37.05~\kcalmol{} across the remaining 12 families, including all six families absent from Grambow in main Figure~4c.

We also compared the 27 product families with the product strings retaining explicit hydrogens in Table~SI1 of Maeda and Harabuchi.\cite{Maeda2019AFIR} Sixteen have isomorphic product graphs with an SC-AFIR2 entry. Of the six families present downstream in the 2021 YARP network, F36, F57, N08, and N09 correspond to entries 48, 53, 29, and 83, respectively. Of the other 21 families, 12 occur in the SC-AFIR table. One of these 12, N07, also occurs in the GFN2-xTB search of Alfonso-Ramos and Stuyver. Their initial search records R13 and R14 yield 2-hydroperoxycyclopropan-1-one and \ce{H2}.\cite{Alfonso2026NBO} Of the nine families outside all three inventories, N06 (D0298) matches reaction 7 in the coordinate archive accompanying Figure~9 of Koerstz and coworkers, with a common endpoint mapping and a TS RMSD of 0.000085~\AA.\cite{Koerstz2021KHP} Another of the nine, F28 (P37, D0166), yields vinyl alcohol and \ce{HC^-=O^+OH} with an O--O distance of 1.603~\AA{}, which is bonded under our 2.00~\AA{} O--O cutoff but exceeds the $1.20(r_\mathrm{O}+r_\mathrm{O})=1.584$~\AA{} threshold used for SC-AFIR minima; its transition structure matches SC-AFIR2 TS463 (all-atom RMSD 0.00020~\AA{}). Table~\ref{tab:si-fig4b-mechanisms} summarizes the nine distinct saddle points across the eight families shown in main Figure~4b (excluding N06), including their search provenance, elementary bond changes, and forward, reaction, and reverse energies with and without zero-point corrections.

\clearpage
\begin{table}[H]
\centering
\caption{YARP crosswalk for the 27 families absent from Grambow and barrier comparison across all 17 downstream YARP families}
\label{tab:si-yarp-families}
\begin{minipage}{\linewidth}
\singlespacing\scriptsize
\setlength{\tabcolsep}{2.3pt}
\renewcommand{\arraystretch}{0.94}
\textbf{A. Crosswalk for the 27 families absent from the Grambow inventory}\par\smallskip
\begin{tabular*}{\linewidth}{@{}llcl@{\extracolsep{\fill}}llcl@{}}
\toprule
Family & Rep. & YARP & Published route & Family & Rep. & YARP & Published route\\
\midrule
F48 & D0027 & --- & ---             & F32 & D0183 & --- & --- \\
F49 & D0029 & --- & ---             & F34 & D0187 & --- & --- \\
F36 & D0034 & 126 & $0\to12\to126$  & N02 & D0237 & --- & --- \\
F50 & D0036 & --- & ---             & F2  & D0238 & --- & --- \\
F4  & D0083 & --- & ---             & F62 & D0239 & --- & --- \\
F55 & D0094 & --- & ---             & N03 & D0265 &  27 & $0\to1\to27$ \\
N01 & D0096 & --- & ---             & N04 & D0283 & --- & --- \\
F56 & D0124 & --- & ---             & N05 & D0287 & --- & --- \\
F57 & D0131 &  31 & $0\to12\to31$   & N06 & D0298 & --- & --- \\
F58 & D0139 & --- & ---             & N07 & D0302 & --- & --- \\
F22 & D0144 & --- & ---             & N08 & D0435 &  96 & $0\to7\to96$ \\
F60 & D0148 &  71 & $0\to8\to9\to71$& N09 & D0454 &  10 & $0\to8\to9\to10$ \\
F24 & D0161 & --- & ---             & N10 & D0487 & --- & --- \\
F28 & D0166 & --- & ---             &     &       &     &     \\
\bottomrule
\end{tabular*}

\medskip
\textbf{B. Direct barriers from this work versus published YARP multistep routes for all 17 downstream YARP families}\par\smallskip
\begin{tabular*}{\linewidth}{@{}llrrr@{\extracolsep{\fill}}rlrrr@{}}
\toprule
 & & \multicolumn{3}{c}{This work (DFT, one step)} & \multicolumn{4}{c}{Published YARP multistep route} & \\
\cmidrule(lr){3-5}\cmidrule(lr){6-9}
Family & Lowest path & $\Delta E^\ddagger$ & $\Delta E^\ddagger_{\mathrm{ZPE}}$ & $\Delta G^\ddagger_{298}$ & Prod. & Route & Step $\Delta G^\ddagger$ & Max $\Delta G^\ddagger$ & $\Delta(\Delta G^\ddagger)$\\
\midrule
\multicolumn{10}{@{}l}{\textit{Absent from Grambow (main Figure~4c; $n=6$)}}\\
N08 & D0435        &  77.16 &  74.29 &  75.14 &  96 & $0\to7\to96$     & 56.0 / 56.5        &  56.51 & $+18.63$\\
F36 & D0193 (P63)  &  83.08 &  78.49 &  79.29 & 126 & $0\to12\to126$   & 70.4 / 67.9        &  70.37 & $+8.93$\\
F57 & D0131 (P213) &  88.58 &  86.24 &  87.42 &  31 & $0\to12\to31$    & 70.4 / 42.2        &  70.37 & $+17.05$\\
F60 & D0148 (P232) &  93.68 &  89.12 &  87.85 &  71 & $0\to8\to9\to71$ & 52.6 / 50.4 / 69.3 &  69.29 & $+18.56$\\
N09 & D0454        & 110.92 & 105.67 & 105.38 &  10 & $0\to8\to9\to10$ & 52.6 / 50.4 / 68.3 &  68.33 & $+37.05$\\
N03 & D0265        & 114.26 & 109.68 & 110.25 &  27 & $0\to1\to27$     & 77.2 / 95.0        &  94.96 & $+15.29$\\
\addlinespace[2pt]
\multicolumn{10}{@{}l}{\textit{Shared with Grambow ($n=11$)}}\\
F0  & D0015 (P0)   &  38.80 &  37.32 &  38.93 &  72 & $0\to14\to72$    & 48.0 / 43.4        &  48.02 & $-9.10$\\
F18 & D0120 (P20)  &  50.96 &  45.06 &  45.58 &  61 & $0\to14\to61$    & 48.0 / 67.0        &  66.97 & $-21.39$\\
F35 & D0188        &  60.75 &  56.20 &  56.85 & 104 & $0\to14\to104$   & 48.0 / 58.7        &  58.68 & $-1.83$\\
F9  & D0017        &  65.85 &  59.73 &  59.45 &  15 & $0\to14\to15$    & 48.0 / 45.9        &  48.02 & $+11.43$\\
F8  & D0068        &  69.87 &  64.95 &  65.09 &  98 & $0\to7\to98$     & 56.0 / 60.9        &  60.91 & $+4.18$\\
F10 & D0037        &  74.63 &  69.87 &  69.78 &   4 & $0\to5\to4$      & 65.4 / 43.6        &  65.42 & $+4.36$\\
F51 & D0474        &  75.25 &  68.28 &  68.82 & 127 & $0\to12\to127$   & 70.4 / 82.8        &  82.81 & $-14.00$\\
F45 & D0038        &  78.85 &  75.50 &  77.06 &  18 & $0\to7\to18$     & 56.0 / 45.9        &  55.99 & $+21.07$\\
F17 & D0041        &  85.31 &  81.31 &  81.42 & 152 & $0\to22\to152$   & 36.7 / 60.0        &  59.98 & $+21.43$\\
R62 & D0483        &  88.43 &  80.76 &  81.00 & 140 & $0\to14\to140$   & 48.0 / 73.6        &  73.63 & $+7.37$\\
F21 & D0366        & 107.45 & 105.16 & 105.45 & 153 & $0\to16\to153$   & 83.3 / 113.7       & 113.70 & $-8.25$\\
\bottomrule
\end{tabular*}
\smallskip\raggedright
In panel A, Rep.\ lists the first primary pathway identifier in each family; YARP numbers follow Supplementary Figure~4 and Table~5 of Zhao and Savoie,\cite{Zhao2021YARP} with node~0 denoting KHP and a dash denoting no isomorphic product graph among the 104 published products. In panel B, all barriers are in \kcalmol{}; Lowest path is the pathway of lowest barrier located here in each of the 17 downstream YARP families; $\Delta E^\ddagger$, $\Delta E^\ddagger_{\mathrm{ZPE}}$, and $\Delta G^\ddagger_{298}$ (rigid rotor and harmonic oscillator values at 298.15~K and 1~atm from unscaled restricted B3LYP/6-31+G(d) frequencies) are referenced locally to the KHP conformer connected by each pathway's IRC. Published YARP values were evaluated at B3LYP/6-31+G(d) (298.15~K, 1~atm) following GFN2-xTB growing string searches, with each elementary step referenced to its designated preceding node; Step $\Delta G^\ddagger$ lists the individual step barriers along the reported route, Max $\Delta G^\ddagger$ ($\Delta G^\ddagger_{\min}$ in Table~5 of ref~\citenum{Zhao2021YARP}) is the highest step barrier along that route, and $\Delta(\Delta G^\ddagger)=\Delta G^\ddagger_{298}-\mathrm{Max}\;\Delta G^\ddagger$ (computed before rounding).\par
\end{minipage}
\end{table}

\clearpage

\begin{table}[H]
\centering
\caption{Elementary transformations and barriers for the eight families in main Figure~4b}
\label{tab:si-fig4b-mechanisms}
\begin{minipage}{\linewidth}
\footnotesize\singlespacing
\setlength{\tabcolsep}{3pt}
\begin{tabular*}{\linewidth}{@{}lllp{0.31\linewidth}@{\extracolsep{\fill}}rrr@{}}
\toprule
Family & Path & Search & \raggedright Elementary bond changes and product motif & $\Delta E^\ddagger$ & $\Delta E$ & $\Delta E^\ddagger_{\mathrm{rev}}$ \\
\midrule
F28 & D0166 & All & \raggedright C5--H9 $\to$ O2, C3--C5 cleavage (\ce{CH2=CHOH + HC^-=O^+OH}) & 74.41 (69.21) & 64.37 (60.19) & 10.05 (9.02) \\
F48 & D0027\textsuperscript{a} & All & \raggedright C1--C5 closure, O11--H12 $\to$ O2, C5--O8 cleavage (cyclopropanol + singlet \ce{O2}) & 77.92 (74.84) & 72.48 (70.71) & 5.44 (4.14) \\
F34 & D0262 & NEB & \raggedright C5--H9 $\to$ O2, C1--C3 cleavage (\ce{CH2=CHOOH + HCOH}) & 87.37 (82.60) & 76.49 (73.26) & 10.89 (9.33) \\
F34 & D0187 & All & \raggedright C5--H9 $\to$ O2, C1--C3 cleavage (\ce{CH2=CHOOH + HCOH}, conformer) & 87.54 (83.25) & 79.01 (75.76) & 8.53 (7.49) \\
F56 & D0124 & NEB & \raggedright C1--C5 and C3--O8 closures, C3--C5 cleavage, O11--H12 $\to$ O2 (oxetane $O$-oxide) & 93.23 (90.15) & 56.23 (57.29) & 37.00 (32.86) \\
F50 & D0036 & DE, NEB & \raggedright C1--C3 cleavage, C1--O8 acyl shift, O11--H12 $\to$ C3 (\ce{EtO^+(O^-)CHO}) & 102.50 (99.16) & 32.22 (32.23) & 70.28 (66.92) \\
F62 & D0239 & NEB & \raggedright C1--C5 closure, C1--H4 $\to$ O11, C5--O8 cleavage (cyclopropanone + \ce{H2O^+-O^-}) & 107.96 (103.09) & 68.70 (66.57) & 39.26 (36.52) \\
N04 & D0283 & NEB, SE & \raggedright C3--H6 + O11--H12 $\to$ \ce{H2}, C3--O11 dioxetane closure & 108.67 (102.42) & 42.71 (36.39) & 65.96 (66.03) \\
F58 & D0139 & NEB & \raggedright C3--H6 $\to$ O2, O2--C3 closure, C1--O2 elongation (three-membered oxonium ylide) & 141.85 (136.38) & 96.48 (95.29) & 45.38 (41.09) \\
\bottomrule
\end{tabular*}
\smallskip\raggedright
Energies in \kcalmol{} at restricted B3LYP/6-31+G(d), with values including unscaled zero-point corrections in parentheses; $\Delta E^\ddagger_{\mathrm{rev}}=E_{\mathrm{TS}}-E_P$. Atom numbering follows the unified KHP order ($\mathrm{O2{=}C1(H4){-}C3(H6,H7){-}C5(H9,H10){-}O8{-}O11{-}H12}$). Search abbreviations: DE, DE-GSM; SE, SE-GSM; All, all three search methods.\par
\smallskip
\textsuperscript{a}Enantiomeric pair with D0260 (D0260 located by all three methods; electronic values agree within 0.002~\kcalmol{} and values with zero-point correction within 0.01~\kcalmol{}).\par
\end{minipage}
\end{table}

\subsection{Barriers with Zero-Point Corrections across the 349 Pathways}
\label{sec:si-zpe-barriers}
Zero-point energies were computed from the unscaled B3LYP/6-31+G(d) harmonic frequencies archived for every stationary point. Over the 349 primary pathways, zero-point correction lowers the local barrier by a median of 4.44~\kcalmol{} (range 0.39--9.16~\kcalmol{}); the median local barrier decreases from 78.19 to 74.56~\kcalmol{}, and the lowest from 35.31 to 33.46~\kcalmol. Selected values are 89.89 (P103) and 74.56~\kcalmol{} (P222) for R40, 75.92 (P116) and 80.67~\kcalmol{} (P239) for R33, 86.24~\kcalmol{} for P213, 89.12~\kcalmol{} for P232, 78.49~\kcalmol{} for P63, and 77.93~\kcalmol{} for P112.

\clearpage
\section{Reference Channel Matching, Barrier Spread, and Wavefunction Stability}
\label{sec:si-shared-products}

\subsection{Reference Channel Matching and Saddle Point Counterparts}
\label{sec:si-reference-matching}
R48 and R49 in the Grambow inventory\cite{Grambow2018KHP} are self-exchange channels; the remaining 73 reference channels form distinct products and define the comparison. Product matches occur for 65 channels. Strict matching additionally requires a common reactant/product mapping and all-atom TS RMSD $\leq0.05$~\AA{}, allowing reflections. Atom mappings in the published Supporting Information are available for 64 channels; R10, R11, R12, R27, R31, R32, R34, R45, and R62 have unavailable mappings. The set of strict matches contains 42 reference channels and 57 current representatives. Table~\ref{tab:si-reference} lists results for each channel using the published channel numbers.\cite{Grambow2018KHP}

Main Figure~5a,b shows the 282 distinct saddle points representing 339 pathways to 65 product connectivity families reported in the Grambow, SC-AFIR, or YARP inventories, including downstream YARP products, or in the independently verified N06 correspondence to Koerstz et al.\cite{Grambow2018KHP,Maeda2019AFIR,Zhao2021YARP,Koerstz2021KHP} Enantiomeric pairs are counted once. A saddle point is classified as matched if any member has a strict Grambow match or an SC-AFIR TS geometry match at all-atom RMSD $\leq0.05$~\AA{}, allowing reflections; this gives 210 matched and 72 unmatched saddle points. The remaining nine distinct saddle points (10 pathways) belong to the eight families in Figure~4b; one of them, P37 (D0166) in F28, matches SC-AFIR2 TS463 in transition state geometry (all-atom RMSD 0.00020~\AA{}), accounting for the 211 matched and 80 unmatched counts across all 291 saddle points (Section~\ref{sec:si-grambow-absent}). YARP TS correspondence is not assessed in this classification. The $b_1f_1$, $b_2f_2$, $b_3f_2$, $b_3f_3$, $b_4f_4$, $b_5f_5$, and $b_6f_6$ counts are 39, 171, 4, 54, 8, 3, and 3, respectively. Energies in panel b are those of the selected representative pathway, referenced to its own connected reactant minimum.

In Table~\ref{tab:si-reference}, product matching compares connectivity families, TS matching applies the joint endpoint mapping and geometric criterion described above, a dash denotes an atom mapping unavailable in the published Supporting Information, and local reference energies are in \kcalmol{}.
\begingroup\singlespacing\small
\begin{longtable}{lllrr}
\caption{Product and transition state matches to the reference channels}\label{tab:si-reference}\\
\toprule
Channel & Product match & TS match & $\Delta E$ & $\Delta E^\ddagger$\\
\midrule\endfirsthead
\multicolumn{5}{l}{Table \thetable\ continued}\\
\toprule
Channel & Product match & TS match & $\Delta E$ & $\Delta E^\ddagger$\\
\midrule\endhead
\midrule\multicolumn{5}{r}{Continued on next page}\\\endfoot
\bottomrule\endlastfoot
R1 & Yes & Yes & -49.50 & 51.00\\
R2 & Yes & Yes & -50.00 & 59.50\\
R3 & Yes & Yes & -49.40 & 67.10\\
R4 & Yes & No & -49.40 & 63.00\\
R5 & Yes & No & -50.00 & 89.80\\
R6 & Yes & Yes & 52.50 & 85.80\\
R7 & No & No & 86.50 & 89.00\\
R8 & Yes & Yes & 62.20 & 108.60\\
R9 & Yes & No & 66.50 & 106.80\\
R10 & No & --- & 14.90 & 50.10\\
R11 & Yes & --- & 86.20 & 91.50\\
R12 & Yes & --- & 98.40 & 100.60\\
R13 & No & No & 88.70 & 92.80\\
R14 & Yes & No & 54.30 & 68.60\\
R15 & Yes & Yes & 52.10 & 67.40\\
R16 & Yes & Yes & 42.20 & 65.10\\
R17 & Yes & Yes & 48.00 & 48.70\\
R18 & Yes & No & 36.50 & 75.40\\
R19 & Yes & No & 41.10 & 51.40\\
R20 & Yes & No & 61.50 & 70.10\\
R21 & Yes & Yes & 41.90 & 80.40\\
R22 & Yes & Yes & 26.70 & 100.00\\
R23 & No & No & 70.40 & 85.60\\
R24 & Yes & Yes & 56.40 & 94.30\\
R25 & Yes & No & 56.20 & 101.80\\
R26 & Yes & Yes & 36.10 & 78.40\\
R27 & Yes & --- & 65.90 & 76.40\\
R28 & Yes & Yes & -24.90 & 50.50\\
R29 & Yes & Yes & 38.40 & 75.20\\
R30 & Yes & Yes & 25.60 & 69.70\\
R31 & Yes & --- & 42.70 & 78.20\\
R32 & Yes & --- & 17.70 & 77.80\\
R33 & Yes & Yes & 25.10 & 85.30\\
R34 & Yes & --- & 24.60 & 102.70\\
R35 & Yes & No & -56.50 & 76.00\\
R36 & Yes & Yes & -56.50 & 58.10\\
R37 & Yes & Yes & -7.20 & 34.40\\
R38 & Yes & No & -7.10 & 67.20\\
R39 & Yes & Yes & 1.80 & 65.40\\
R40 & Yes & Yes & 22.10 & 93.80\\
R41 & No & No & 42.60 & 106.80\\
R42 & No & No & 47.80 & 89.30\\
R43 & No & No & -35.80 & 65.50\\
R44 & Yes & No & 14.20 & 71.60\\
R45 & Yes & --- & 41.90 & 89.00\\
R46 & Yes & Yes & 68.60 & 88.30\\
R47 & Yes & Yes & 11.40 & 68.80\\
R50 & Yes & Yes & -6.30 & 80.00\\
R51 & Yes & Yes & -15.80 & 78.90\\
R52 & Yes & Yes & -47.30 & 66.80\\
R53 & Yes & Yes & 9.70 & 44.10\\
R54 & Yes & No & -62.00 & 63.60\\
R55 & Yes & Yes & -1.60 & 87.20\\
R56 & Yes & Yes & 13.30 & 68.70\\
R57 & Yes & Yes & -60.70 & 65.80\\
R58 & Yes & Yes & 29.30 & 99.70\\
R59 & Yes & Yes & 34.10 & 84.70\\
R60 & Yes & Yes & 33.10 & 81.80\\
R61 & Yes & Yes & 32.60 & 98.40\\
R62 & Yes & --- & -56.00 & 79.90\\
R63 & Yes & Yes & -55.10 & 60.30\\
R64 & Yes & Yes & -38.60 & 74.70\\
R65 & Yes & Yes & 19.60 & 89.60\\
R66 & Yes & Yes & 19.10 & 80.40\\
R67 & Yes & No & 28.40 & 80.30\\
R68 & Yes & No & 27.50 & 72.40\\
R69 & Yes & Yes & -68.60 & 38.80\\
R70 & Yes & Yes & 0.30 & 83.80\\
R71 & Yes & Yes & 10.00 & 56.60\\
R72 & Yes & No & 10.00 & 85.50\\
R73 & Yes & Yes & 27.90 & 63.40\\
R74 & Yes & Yes & 17.20 & 55.00\\
R75 & No & No & 17.40 & 97.60\\
\end{longtable}\endgroup

\clearpage
\subsection{Barrier Spread within Families and Comparison with Reported Barriers}
\label{sec:si-barrier-spread}
Forty-seven connectivity families are reached through two or more distinct saddle points, comprising 265 saddle points and 317 pathways (Table~\ref{tab:si-family-spread}). The range of local electronic barriers within each family has a median of 5.0~\kcalmol{} and an interquartile range of 1.7--17.1~\kcalmol; it exceeds 5~\kcalmol{} in 24 families and 10~\kcalmol{} in 18. For a saddle point chosen at random within one of these families, the expected excess over the family's lowest barrier is 5.9~\kcalmol{} on average (median 2.2~\kcalmol).

For the 57 pathways that strictly match a reported saddle point, the local barriers reproduce the values reported by Grambow et al.\cite{Grambow2018KHP} with a median absolute deviation of 0.42~\kcalmol, and 90\% of them agree within 1.6~\kcalmol. Larger offsets occur for two channels whose lowest published barriers come from KinBot, which used a designated uniform reactant conformer reference whereas FSM, GSM, and SSM used separate reference definitions in the published protocol.\cite{Grambow2018KHP} For R70 (F37), Grambow et al. report electronic barriers of 86.6, 86.3, and 83.8~\kcalmol{} from FSM, SSM, and KinBot, respectively; P207 matches the published KinBot saddle point (all-atom RMSD 0.0024~\AA{}) and gives a local barrier of 86.72~\kcalmol{} here (+2.92~\kcalmol{} relative to KinBot), whereas our lowest R70 pathway P132 lies at 80.63~\kcalmol{} ($-3.17$~\kcalmol{} versus the published KinBot value and $-6.09$~\kcalmol{} versus P207). For R73 (F6), Grambow et al. report 69.9, 72.8, 66.4, and 63.4~\kcalmol{} from FSM, GSM, SSM, and KinBot, respectively; P215 (D0061, with mirror partner P49 [D0179]) strictly matches the published KinBot saddle point and gives a local barrier of 69.92~\kcalmol{} here (+6.52~\kcalmol{} relative to KinBot), whereas our lowest F6 pathway P192 (D0112) lies at 64.28~\kcalmol{} (+0.88~\kcalmol{} versus the published KinBot value, and $-5.64$~\kcalmol{} below P215). Although the reoptimized barriers for P207 and P215 are close to the published FSM values, coordinate matching alone does not establish the specific cause of the KinBot offsets (which exceed the 2.09~\kcalmol{} electronic energy span of our sampled KHP conformers), so we retain the lowest published values when comparing across studies ($\Delta_\mathrm{low}$ in Table~\ref{tab:si-family-spread}) while using our reoptimized stationary points for internal comparisons. Across the 46 shared families, $\Delta_\mathrm{low}$ lies within 1~\kcalmol{} in 34 families and is more negative than $-1$~\kcalmol{} in five: R40 ($-16.84$), R33 ($-5.86$), R50 ($-3.49$), R70 ($-3.17$), and R58 ($-1.04$~\kcalmol).

\begingroup\footnotesize\setlength{\tabcolsep}{4pt}
\begin{longtable}{lrrrrrrrrr}
\caption{Barrier statistics within product families and harmonic TST rate factors for the families reached by two or more distinct saddle points}\label{tab:si-family-spread}\\
\toprule
Family & Paths & SP & Lowest & Highest & Range & Reported & $\Delta_\mathrm{low}$ & $\Sigma/k_{\max}$ & $\Sigma/k_\mathrm{ref}$\\
\midrule\endfirsthead
\toprule
Family & Paths & SP & Lowest & Highest & Range & Reported & $\Delta_\mathrm{low}$ & $\Sigma/k_{\max}$ & $\Sigma/k_\mathrm{ref}$\\
\midrule\endhead
\bottomrule\endfoot
F0 & 6 & 4 & 38.80 & 74.74 & 35.95 & 38.80 & 0.00 & 1.25 & 1.25\\
F1 & 4 & 4 & 80.46 & 82.16 & 1.70 & 80.40 & 0.06 & 2.77 & 2.77\\
F2 & 3 & 2 & 70.29 & 70.55 & 0.26 & -- & -- & 1.12 & --\\
F3 & 6 & 5 & 56.61 & 73.67 & 17.07 & 56.60 & 0.01 & 1.38 & 1.38\\
F4 & 2 & 2 & 91.86 & 92.66 & 0.80 & -- & -- & 1.63 & --\\
F5 & 33 & 22 & 51.05 & 92.60 & 41.55 & 51.00 & 0.05 & 3.67 & 3.67\\
F6 & 9 & 7 & 64.28 & 102.41 & 38.13 & 63.40 & 0.88 & 2.68 & 12.53\\
F7 & 3 & 3 & 87.21 & 90.36 & 3.15 & 87.20 & 0.01 & 1.97 & 1.97\\
F9 & 3 & 2 & 65.85 & 70.87 & 5.02 & 63.60 & 2.25 & 1.08 & --\\
F10 & 2 & 2 & 74.63 & 77.67 & 3.04 & 74.70 & $-$0.07 & 1.79 & 1.79\\
F11 & 20 & 17 & 44.91 & 75.47 & 30.56 & 44.10 & 0.81 & 1.00 & 1.00\\
F12 & 15 & 12 & 98.66 & 109.06 & 10.40 & 99.70 & $-$1.04 & 1.83 & 1.83\\
F13 & 12 & 12 & 79.44 & 114.58 & 35.14 & 85.30 & $-$5.86 & 4.17 & 11.60\\
F15 & 9 & 7 & 55.10 & 126.60 & 71.51 & 55.00 & 0.10 & 2.96 & 2.96\\
F16 & 7 & 5 & 66.49 & 70.42 & 3.93 & 65.10 & 1.39 & 3.10 & 3.10\\
F17 & 9 & 8 & 85.31 & 87.02 & 1.71 & 85.80 & $-$0.49 & 4.67 & 4.97\\
F18 & 2 & 2 & 50.96 & 63.74 & 12.79 & 50.50 & 0.46 & 1.00 & 1.00\\
F19 & 2 & 2 & 99.58 & 104.68 & 5.10 & 100.00 & $-$0.42 & 1.13 & 1.13\\
F21 & 6 & 6 & 107.45 & 118.20 & 10.76 & 106.80 & 0.65 & 1.12 & --\\
F22 & 4 & 3 & 78.21 & 80.19 & 1.98 & -- & -- & 2.09 & --\\
F23 & 2 & 2 & 76.20 & 77.74 & 1.53 & 70.10 & 6.10 & 1.92 & --\\
F24 & 2 & 2 & 110.23 & 113.24 & 3.02 & -- & -- & 1.15 & --\\
F25 & 27 & 27 & 51.87 & 98.86 & 46.99 & 51.40 & 0.47 & 5.25 & --\\
F26 & 3 & 3 & 69.54 & 77.52 & 7.98 & 68.60 & 0.94 & 2.11 & --\\
F27 & 6 & 5 & 76.51 & 87.53 & 11.03 & 80.00 & $-$3.49 & 2.40 & 4.24\\
F30 & 6 & 4 & 66.60 & 66.79 & 0.19 & 66.80 & $-$0.20 & 3.44 & 3.44\\
F31 & 10 & 8 & 80.88 & 93.07 & 12.19 & 80.40 & 0.48 & 1.25 & 1.14\\
F33 & 16 & 12 & 66.72 & 70.67 & 3.95 & 67.40 & $-$0.68 & 3.87 & 31.37\\
F34 & 2 & 2 & 87.37 & 87.54 & 0.16 & -- & -- & 1.86 & --\\
F36 & 3 & 3 & 83.08 & 88.91 & 5.83 & -- & -- & 1.51 & --\\
F37 & 9 & 9 & 80.63 & 87.64 & 7.01 & 83.80 & $-$3.17 & 4.02 & $3.9\times10^{2}$\\
F38 & 20 & 16 & 80.83 & 100.44 & 19.61 & 81.80 & $-$0.97 & 2.31 & 4.23\\
F39 & 4 & 4 & 35.31 & 176.35 & 141.04 & 34.40 & 0.91 & 1.23 & 1.23\\
F41 & 4 & 3 & 49.63 & 60.48 & 10.85 & 48.70 & 0.93 & 1.95 & 1.95\\
F44 & 3 & 3 & 69.66 & 72.77 & 3.10 & 68.70 & 0.96 & 2.10 & 2.10\\
F45 & 2 & 2 & 78.85 & 80.45 & 1.60 & 78.90 & $-$0.05 & 1.50 & 1.50\\
F46 & 4 & 4 & 100.83 & 101.72 & 0.89 & 100.60 & 0.23 & 2.16 & --\\
F47 & 3 & 3 & 76.96 & 98.83 & 21.87 & 93.80 & $-$16.84 & 1.00 & $9.1\times10^{3}$\\
F51 & 4 & 3 & 75.25 & 77.64 & 2.40 & 75.20 & 0.05 & 1.96 & 1.96\\
F52 & 3 & 2 & 65.46 & 65.96 & 0.51 & 65.40 & 0.06 & 1.50 & 1.50\\
F55 & 8 & 7 & 89.51 & 91.30 & 1.79 & -- & -- & 3.26 & --\\
N01 & 4 & 3 & 68.42 & 70.42 & 2.00 & -- & -- & 2.35 & --\\
N02 & 3 & 2 & 70.64 & 113.29 & 42.65 & -- & -- & 1.00 & --\\
R31 & 3 & 2 & 79.78 & 81.20 & 1.42 & 78.20 & 1.58 & 1.34 & --\\
R45 & 2 & 2 & 89.43 & 96.75 & 7.32 & 89.00 & 0.43 & 1.04 & --\\
R46 & 3 & 2 & 88.05 & 88.49 & 0.45 & 88.30 & $-$0.25 & 1.89 & 2.12\\
R62 & 4 & 3 & 88.43 & 91.39 & 2.96 & 79.90 & 8.53 & 1.30 & --\\
\end{longtable}
\par\noindent Barriers are local B3LYP/6-31+G(d) electronic barriers in \kcalmol. SP, distinct saddle points after merging mirror image transition structures; Reported, lowest barrier reported for the family by Grambow et al.;\cite{Grambow2018KHP} $\Delta_\mathrm{low}$, lowest barrier located here minus the lowest reported barrier. $\Sigma/k_{\max}$ and $\Sigma/k_\mathrm{ref}$ are the family rate constant summed over the distinct saddle points located here divided by that through the leading saddle point (largest rate contribution with Wigner tunneling correction) alone and through the reoptimized strictly matched reference saddle points alone, respectively, evaluated at 800~K on the common B3LYP/6-31+G(d) free energy scale relative to the equilibrated reactant pool (Section~\ref{sec:si-tst-rates}); $\Sigma/k_\mathrm{ref}$ is given only where the lowest reported channel of the family was structurally reproduced. Values at 600~K and for families reached by a single pathway are given in the accompanying data.
\endgroup

\clearpage
\subsection{Wavefunction Stability and R33 Unrestricted Single-Point Energies}
\label{sec:si-wavefunction-stability}
\begin{figure}[H]
\centering
\includegraphics[width=\linewidth]{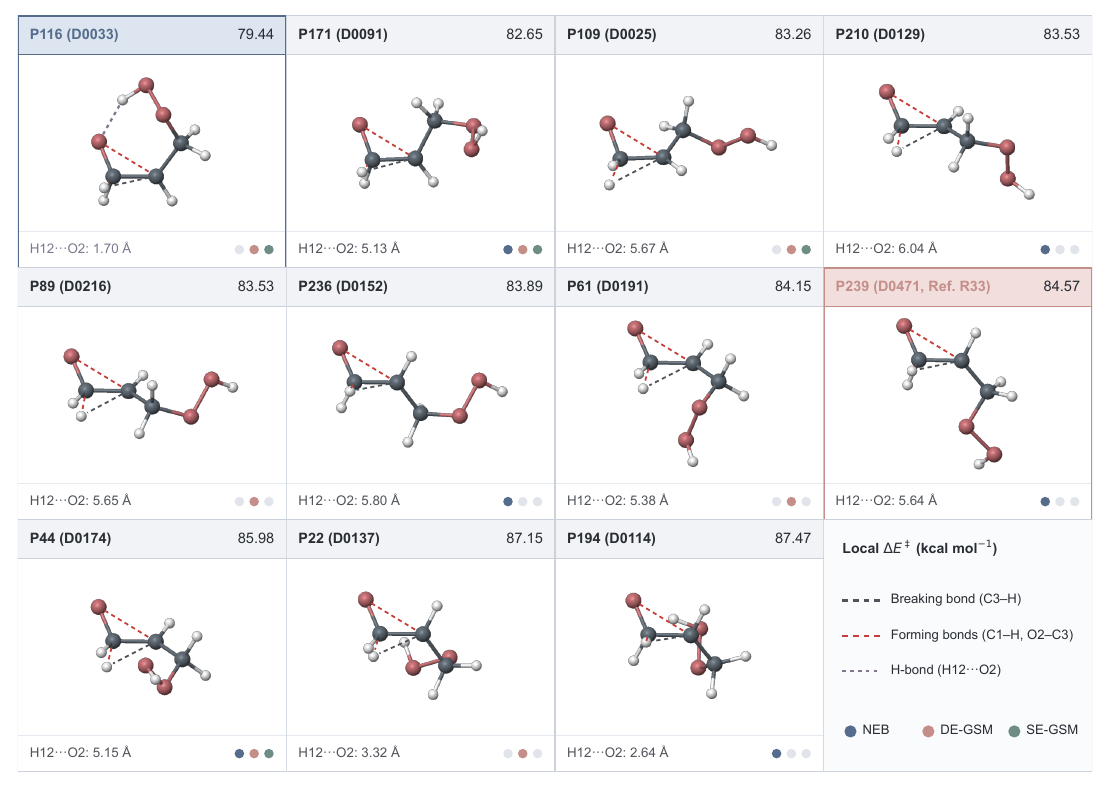}
\caption{Transition structures of the 11 R33 saddle points in family F13 forming 2-(hydroperoxymethyl)oxirane, ordered by local electronic barrier ($\Delta E^\ddagger$ in \kcalmol{} at restricted B3LYP/6-31+G(d), top right of each card). P116 (D0033, slate blue header) forms an intramolecular H12$\cdots$O2 hydrogen bond (1.70~\AA{}), whereas P239 (D0471, coral header) reproduces the published Grambow reference saddle point.\cite{Grambow2018KHP} Dashed gray, red, and purple lines indicate breaking C3--H7, forming C1--H7 and O2--C3, and H12$\cdots$O2 contacts, respectively; footers give the H12$\cdots$O2 distance (\AA) and search method provenance.}
\label{fig:si-r33-atlas}
\end{figure}

\begin{table}[H]
\centering
\caption{Wavefunction stability tests of transition structures on the restricted singlet surface.}
\label{tab:si-ts-wavefunction-stability}
\begin{minipage}{\linewidth}
\small\singlespacing
\textbf{A. Stability records for the 349 primary pathways}\par\smallskip
\begin{tabular*}{\linewidth}{@{}l@{\extracolsep{\fill}}rrr@{}}
\toprule
Evidence & Stable & Unstable & Pathways\\
\midrule
RB3LYP, representative TS & 130 & 80 & 210\\
RB3LYP, other TS record for the same pathway only & 14 & 8 & 22\\
Independent UB3LYP, representative TS & 3 & 0 & 3\\
Not available & --- & --- & 114\\
\midrule
Total & 147 & 88 & 349\\
\bottomrule
\end{tabular*}

\medskip
\textbf{B. Selected saddle points}\par\smallskip
\begin{tabular*}{\linewidth}{@{}l@{\extracolsep{\fill}}lll@{}}
\toprule
Saddle point & Pathway & Evidence & Result\\
\midrule
P222  & D0140 & RB3LYP, representative TS & Stable\\
P103  & D0020 & RB3LYP, same pathway\textsuperscript{a} & Stable\\
P116  & D0033 & RB3LYP, same pathway\textsuperscript{a} & RKS to UKS instability\\
P171  & D0091 & RB3LYP, representative TS & RKS to UKS instability\\
P239  & D0471 & RB3LYP, representative TS & RKS to UKS instability\\
P132  & D0050 & UB3LYP, representative TS & Stable closed-shell solution\\
P66   & D0196 & UB3LYP, representative TS & Stable closed-shell solution\\
P207  & D0092 & UB3LYP, representative TS & Stable closed-shell solution\\
\bottomrule
\end{tabular*}

\smallskip\footnotesize\raggedright
Each pathway is counted once. Stable and unstable refer to orbital stability at the geometry tested. All 88 unstable restricted solutions showed an RKS to UKS instability. For P132, P66, and P207, independent unrestricted calculations on the complete molecule returned the restricted energies and stable closed-shell solutions ($\langle S^2\rangle=0.0000$ at the reported precision). \emph{Not available} indicates that no corresponding TS stability record could be verified.\par
\smallskip
\textsuperscript{a}The tested structures and the representative TS geometries differ by all-atom RMSDs of 0.000047~\AA{} for P103 and 0.000124~\AA{} for P116.\par
\end{minipage}
\end{table}
\clearpage
Figure~\ref{fig:si-r33-atlas} displays the 11 distinct R33 transition structures located in family F13, ordered by local electronic barrier, and Table~\ref{tab:si-r33-uks} compares restricted and unrestricted electronic energies for P116, P171, and P239.

\begin{table}[!ht]
\centering
\caption{R33 electronic energies and spin expectation values at fixed RKS geometries.}
\label{tab:si-r33-uks}
\begin{minipage}{\linewidth}
\small\singlespacing
\textbf{A. Reactant (R) and transition structure (TS) energies}\par\smallskip
\begin{tabular*}{\linewidth}{@{}ll@{\extracolsep{\fill}}rrrr@{}}
\toprule
Pathway & Point & $E_{\mathrm{RKS}}$ & $E_{\mathrm{UKS}}$ & $\Delta E_{\mathrm{U-R}}$ & $\langle S^2\rangle_{\mathrm{UKS}}$\\
 & & (hartree) & (hartree) & (\kcalmol) & \\
\midrule
P116 & R  & $-343.500584962$ & $-343.500584962$ & 0.000 & 0.000\\
     & TS & $-343.373983387$ & $-343.377361690$ & $-2.120$ & 0.404\\
P171 & R  & $-343.500550144$ & $-343.500550144$ & 0.000 & 0.000\\
     & TS & $-343.368841375$ & $-343.375868382$ & $-4.410$ & 0.553\\
P239 & R  & $-343.497855515$ & $-343.497855515$ & 0.000 & 0.000\\
     & TS & $-343.363085251$ & $-343.371549566$ & $-5.311$ & 0.596\\
\bottomrule
\end{tabular*}

\medskip
\textbf{B. Energy differences between transition structures and reactants (\kcalmol)}\par\smallskip
\begin{tabular*}{\linewidth}{@{}l@{\extracolsep{\fill}}rrrr@{}}
\toprule
 & \multicolumn{2}{c}{$E(\mathrm{TS})-E(\mathrm{R})$} & \multicolumn{2}{c}{Difference from P116}\\
\cmidrule(lr){2-3}\cmidrule(l){4-5}
Pathway & RKS & UKS & RKS & UKS\\
\midrule
P116  & 79.444 & 77.324 & 0.000 & 0.000\\
P171  & 82.649 & 78.239 & 3.205 & 0.915\\
P239  & 84.570 & 79.258 & 5.126 & 1.934\\
\bottomrule
\end{tabular*}

\smallskip\footnotesize\raggedright
All energies were evaluated at B3LYP/6-31+G(d) with Gaussian~16 Revision B.01, using the RKS stationary geometries, six Cartesian $d$ functions, seven spherical $f$ functions, the ultrafine integration grid, tight SCF convergence, and no spatial symmetry. UKS calculations used mixed initial orbitals, orbital stability optimization, and an independent stability test of the converged solution. All six UKS solutions were stable. The three TS solutions are broken-symmetry determinants with the unprojected energies and $\langle S^2\rangle$ values shown above; the reactant solutions converge to the closed-shell RKS states. $\Delta E_{\mathrm{U-R}}=E_{\mathrm{UKS}}-E_{\mathrm{RKS}}$ at the same geometry. Each energy difference in panel B uses the corresponding pathway's own reactant minimum and the same electronic method for R and TS. P116, P171, and P239 correspond to primary pathways D0033, D0091, and D0471 (Table~\ref{tab:si-path-labels}). Frequencies, thermal corrections, and rate estimates reported for R33 use the RKS surface.\par
\end{minipage}
\end{table}

\clearpage
\section{R70 Pathway Set, Correlated Energies, and Orbital Analysis}
\label{sec:si-r70-electronic}
\label{sec:si-r70-p66}

\subsection{Classification of the Nine R70 Pathways and Case Comparisons}
\label{sec:si-r70-classification}
\begin{figure}[htbp]
\centering
\includegraphics[width=\linewidth]{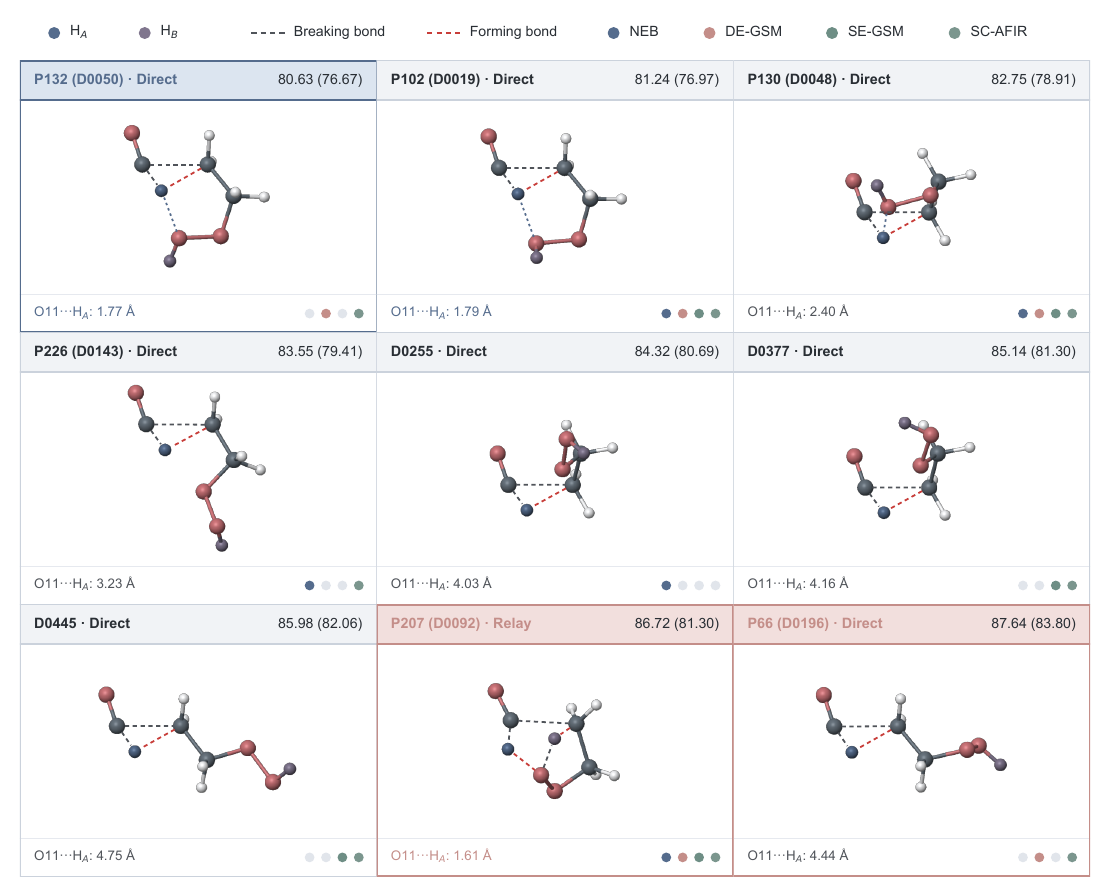}
\caption{Transition structures of the nine R70 saddle points in family F37 yielding CO and ethyl hydroperoxide, ordered by local electronic barrier ($\Delta E^\ddagger$ in \kcalmol{} at restricted B3LYP/6-31+G(d), with barriers including unscaled zero-point corrections in parentheses; Table~\ref{tab:si-r70-nine}). The slate blue header highlights the lowest direct pathway P132 (D0050), and coral headers mark the relay pathway P207 (D0092), which reproduces the Grambow reference saddle point,\cite{Grambow2018KHP} and the reoriented direct pathway P66 (D0196). Dashed gray and red lines indicate breaking and forming bonds; footers list the O11$\cdots$H$_A$ distance (\AA) and pathway provenance across NEB, DE-GSM, SE-GSM, and SC-AFIR.}
\label{fig:si-r70-atlas}
\end{figure}

Nine of the 349 primary pathways connect KHP to CO and ethyl hydroperoxide. Table~\ref{tab:si-r70-nine} and Figure~\ref{fig:si-r70-atlas} classify each by the final positions of the aldehydic hydrogen H$_A$ and the hydroperoxy hydrogen H$_B$, which were followed from the optimized reactant to the optimized product with the atom order retained along each IRC. Eight pathways are direct and one (D0092, labelled P207 in the main text) is relay. The local electronic barriers of the direct pathways span 80.63--87.64~\kcalmol{}, or 76.67--83.80~\kcalmol{} after zero-point correction; the relay barrier lies inside both ranges. Among the direct pathways, the two lowest barriers occur at transition states with O11$\cdots$H$_A$ distances near 1.8~\AA{}, and the four highest at distances above 4~\AA.

\begin{table}[H]
\centering
\caption{The nine R70 pathways to CO and ethyl hydroperoxide}
\label{tab:si-r70-nine}
\small\begin{tabular}{llcrrrrr}
\toprule
Path & Label & Transfer & $\Delta E^\ddagger$ & $\Delta E^\ddagger_\mathrm{ZPE}$ & $d$(C1--C3) & $d$(C3--H$_A$) & $d$(O11$\cdots$H$_A$)\\
\midrule
D0050 & P132 & direct & 80.63 & 76.67 & 2.19 & 1.81 & 1.77\\
D0019 & P102 & direct & 81.24 & 76.97 & 2.19 & 1.81 & 1.79\\
D0048 & P130 & direct & 82.75 & 78.91 & 2.16 & 1.78 & 2.40\\
D0143 & P226 & direct & 83.55 & 79.41 & 2.22 & 1.84 & 3.23\\
D0255 & -- & direct & 84.32 & 80.69 & 2.15 & 1.79 & 4.03\\
D0377 & -- & direct & 85.14 & 81.30 & 2.14 & 1.77 & 4.16\\
D0445 & -- & direct & 85.98 & 82.06 & 2.14 & 1.80 & 4.75\\
D0092 & P172;P207 & relay & 86.72 & 81.30 & 2.20 & 2.52 & 1.61\\
D0196 & P66 & direct & 87.64 & 83.80 & 2.13 & 1.80 & 4.44\\
\bottomrule
\end{tabular}
\par\medskip\begin{minipage}{\linewidth}\footnotesize
Local electronic barriers $\Delta E^\ddagger$ and barriers with zero-point correction $\Delta E^\ddagger_\mathrm{ZPE}$ (unscaled frequencies) are in \kcalmol{} at B3LYP/6-31+G(d), referenced to each path's own reactant minimum. Transition state distances are in \AA. Direct: H$_A$ ends on C3 and H$_B$ on O11; relay: H$_B$ ends on C3. Assignments follow the atom order retained along each IRC.
\end{minipage}
\end{table}

For R70 in the published 2021 YARP network,\cite{Zhao2021YARP} YARP product 16 is CO plus ethyl hydroperoxide, and the network includes the direct edge $0\to16$ (Table~\ref{tab:si-yarp-cases}). The original \texttt{pp\_16\_0} IRC endpoints show that the aldehydic hydrogen transfers to the carbon skeleton while the hydroperoxy hydrogen remains attached to its oxygen. Using the original atom labels, the aldehydic H10--C3 distance changes from 1.111 to 2.478~\AA{}, H10--C2 changes from 2.231 to 1.095~\AA{}, and the hydroperoxy H7--O5 distance remains 0.974~\AA{}. These records establish that the direct atom transfer mechanism was already represented in the YARP calculations. P132 has the same hydrogen destinations as the 2021 YARP pathway but a different transition state geometry: using joint reactant/product connectivity mappings and allowing reflections, the minimum all-atom RMSD between its TS and the YARP TS is 1.694~\AA{}. The YARP output records an RB3LYP/6-31+G(d) stationary point with one imaginary frequency at $-1691.96$~cm$^{-1}$. P207 transfers the aldehydic hydrogen to the hydroperoxy oxygen and the original hydroperoxy hydrogen to the carbon skeleton.

Comparison with the SC-AFIR archive used Tables~SI6--SI11 of Maeda and Harabuchi.\cite{Maeda2019AFIR} Allowing reflections and applying an all-atom RMSD threshold of 0.05~\AA{}, we found that 256 of the 349 pathway transition structures match an archived SC-AFIR structure, all within 0.005~\AA{}. Counting each of the 53 matched enantiomeric pairs once gives counterparts for 203 of the 291 distinct saddle points. Of the 291, 80 have neither an SC-AFIR counterpart nor a strict match in the Grambow inventory.\cite{Grambow2018KHP} These 80 include the lowest saddle point located here for 24 of the 73 product families. For the archived minima, a bond joined atoms separated by less than 1.20 times the sum of their covalent radii (H, 0.31; C, 0.76; O, 0.66~\AA). Both endpoints were matched under the same atom permutation, then the centered all-atom TS RMSD was minimized over the compatible mappings and orthogonal transformations. P213 matches SC-AFIR2 TS179 (EQ3 to EQ123, RMSD 0.00013~\AA). P132 matches SC-AFIR1+ TS124 (EQ20 to EQ95, RMSD 0.00039~\AA), and P207 matches SC-AFIR2 TS308 (EQ5 to EQ194, RMSD 0.00233~\AA). The reported TS electronic energies yield a direct minus relay difference of $-5.23$~\kcalmol{}. The SC-AFIR local electronic barriers are 81.75~\kcalmol{} from EQ20 to TS124 and 86.72~\kcalmol{} from EQ5 to TS308. Main Figure~7e shows the local DFT electronic barriers of 80.63~\kcalmol{} for P132 and 86.72~\kcalmol{} for P207, each measured from the KHP reactant minimum connected by its own IRC. EQ20 lies 1.12~\kcalmol{} below the P132 reactant and differs from it by an all-atom RMSD of 0.387~\AA{}, whereas EQ5 matches the P207 reactant to 0.001~\AA{}.

\begin{table}[htbp]
\centering
\caption{Correspondence of the principal cases to the YARP network}
\label{tab:si-yarp-cases}
\small
\begin{tabular}{p{0.13\textwidth}p{0.30\textwidth}p{0.46\textwidth}}
\toprule
Case & Published YARP correspondence & Current comparison \\
\midrule
R40 & No match to the product graph among the 104 listed products. & P103 and P222 resolve two direct cyclization pathways and their different TS geometries. \\
R33 & No match to the product graph among the 104 listed products. & P116 and P239 (D0471) share the hydrogen shift and epoxide ring closure. P116 forms a hydrogen bond from the hydroperoxy group to the oxygen involved in ring closure. \\
R70 & Product 16; direct edge $0\to16$. Archived IRC shows direct transfer of the aldehydic H. & P132 shares this atom transfer pattern but has a different TS geometry; P207 relays two hydrogens. \\
\bottomrule
\end{tabular}
\end{table}

\clearpage
\subsection{Energy References and Coupled Cluster Calculations}
\label{sec:si-r70-correlated}
We compare the lowest direct pathway P132 (D0050), the relay pathway P207 (D0092), and the reoriented direct pathway P66 (D0196). The three paths connect different optimized KHP conformers to CO and ethyl hydroperoxide. Table~\ref{tab:si-r70-reference} places all three paths on the P207 reactant energy reference. For any pair of pathways $a$ and $b$, the relation between separately referenced local barriers and the TS energy difference on a common reference scale is
\begin{equation}
\Delta\Delta E^\ddagger_{\mathrm{local}}(a-b)
=(E_{\mathrm{TS},a}-E_{\mathrm{TS},b})
-(E_{\mathrm{R},a}-E_{\mathrm{R},b}).
\end{equation}

\begin{table}[H]
\centering
\caption{R70 DFT electronic energies on a common reactant reference}
\label{tab:si-r70-reference}
\small\begin{tabular}{lrrr}
\toprule
Stationary point & Direct P132 & Relay P207 & Direct P66\\
\midrule
Reactant & 0.8562 & 0.0000 & 0.9760\\
Transition state & 81.4844 & 86.7157 & 88.6192\\
Product endpoint & -0.7612 & -0.7524 & 0.7528\\
\bottomrule
\end{tabular}
\par\medskip\begin{minipage}{\linewidth}\footnotesize
Values are in \kcalmol{} relative to the optimized P207 KHP conformer at B3LYP/6-31+G(d). Relative to the P132 reactant minimum, the P66 reactant, transition state, and product lie at $0.1198$, $87.7630$, and $-0.1034$~\kcalmol{}, respectively.
\end{minipage}
\end{table}

\begin{table}[H]
\centering
\caption{R70 local barriers and TS energy differences across levels of theory}
\label{tab:si-r70-energies}
\small\resizebox{\linewidth}{!}{%
\begin{tabular}{lrrrrrrr}
\toprule
Level & \multicolumn{3}{c}{Local barrier $\Delta E^\ddagger$} & \multicolumn{2}{c}{$\Delta\Delta E^\ddagger_{\mathrm{local}}$} & \multicolumn{2}{c}{$\Delta E_{\mathrm{TS}}$}\\
\cmidrule(lr){2-4}\cmidrule(lr){5-6}\cmidrule(l){7-8}
 & P132 & P207 & P66 & P132 $-$ P207 & P66 $-$ P132 & P132 $-$ P207 & P66 $-$ P132\\
\midrule
DFT electronic & 80.628 & 86.716 & 87.643 & $-6.087$ & $+7.015$ & $-5.231$ & $+7.135$\\
DFT + ZPE & 76.666 & 81.305 & 83.803 & $-4.638$ & $+7.136$ & $-4.514$ & $+7.331$\\
DFT RRHO Gibbs & 76.718 & 81.157 & 83.079 & $-4.439$ & $+6.361$ & $-4.924$ & $+6.176$\\
UCCSD(T) electronic & 82.214 & 88.457 & 88.480 & $-6.242$ & $+6.266$ & $-4.282$ & $+6.853$\\
RCCSD(T) electronic & 80.509 & 88.457 & 86.721 & $-7.948$ & $+6.212$ & $-5.987$ & $+6.799$\\
\bottomrule
\end{tabular}}
\par\medskip\begin{minipage}{\linewidth}\footnotesize
All values are in \kcalmol{}. DFT uses B3LYP/6-31+G(d); coupled cluster methods use cc-pVTZ at the DFT geometries with six frozen C/O 1s core orbitals. Local barriers are measured from each pathway's own reactant minimum. RRHO uses unscaled DFT frequencies at 298.15~K and 1~atm. UCCSD(T) uses stable UHF references; RCCSD(T) uses restricted closed-shell RHF references at all stationary points (Tables~\ref{tab:si-nevpt2} and~\ref{tab:si-nevpt2-endpoints}).
\end{minipage}
\end{table}

Coupled cluster calculations\cite{Raghavachari1989CCSDT} used the spherical cc-pVTZ basis set\cite{Dunning1989Basis} (264 atomic orbitals, 48 electrons) in PySCF~2.12.0\cite{Sun2020PySCF} and froze six C/O 1s core orbitals (36 correlated electrons). UCCSD(T) calculations used stable UHF references verified by internal, UHF to GHF, and real to complex stability analyses. Both direct transition states have broken-symmetry UHF references: the P132 TS has $\langle S^2\rangle=0.508294$ and a UCCSD(T) total energy of $-342.850292153351$~$E_h$, and the P66 TS has $\langle S^2\rangle=0.503734$ and a UCCSD(T) total energy of $-342.839371852959$~$E_h$. The P207 TS returns to the RHF limit ($T_1=0.021985$, $D_1=0.098576$) and has a total energy of $-342.843469026361$~$E_h$.

RCCSD(T)/cc-pVTZ calculations used internally stable RHF references. Figures~6a and~\ref{fig:si-p66-energy}a display both the restricted and unrestricted coupled cluster energies. Relaxing the RHF reference to the broken-symmetry UHF reference lowers the Hartree--Fock energy by 5.316~\kcalmol{} at the P132 TS and 5.727~\kcalmol{} at the P66 TS, and increases the resulting CCSD(T) total energy by 1.706~\kcalmol{} at the P132 TS and 1.759~\kcalmol{} at the P66 TS. Because these shifts cancel to within 0.054~\kcalmol{}, the P66 minus P132 transition state and local barrier differences are virtually identical between UCCSD(T) ($+6.853$ and $+6.266$~\kcalmol{}) and RCCSD(T) ($+6.799$ and $+6.212$~\kcalmol{}). Table~\ref{tab:si-nevpt2} summarizes the transition state coupled cluster energies and diagnostics, and Table~\ref{tab:si-nevpt2-endpoints} lists the corresponding endpoint values.

All six reactant and product minima returned to the RHF limit under UHF stability testing and were evaluated with RCCSD(T). Relative to the P207 reactant ($-342.984434148516$~$E_h$), the P132 and P66 reactants lie at 1.961 and 2.548~\kcalmol{}, the P132, P207, and P66 transition states lie at 84.175, 88.457, and 91.028~\kcalmol{} with UCCSD(T) (82.470, 88.457, and 89.268~\kcalmol{} with RCCSD(T)), and their product endpoints lie at $-4.432$, $-4.403$, and $-3.120$~\kcalmol{}, respectively.

\begin{table}[H]
\centering
\caption{Coupled cluster energies and reference diagnostics for the R70 transition states}
\label{tab:si-nevpt2}
\setlength{\tabcolsep}{5.8pt}
\small\begin{tabular}{lrrr}
\toprule
Quantity & Direct P132 TS & Relay P207 TS & Direct P66 TS\\
\midrule
RHF energy / $E_h$ & $-341.523906753552$ & $-341.500459622208$ & $-341.516604519763$\\
Stable UHF energy / $E_h$ & $-341.532377554150$ & $-341.500459622208$ & $-341.525730610987$\\
UHF $\langle S^2\rangle$ & $0.508294$ & $0.000000$ & $0.503734$\\
UCCSD energy / $E_h$ & $-342.789436894378$ & $-342.778994189511$ & $-342.779572991607$\\
UCCSD(T) triples / $E_h$ & $-0.060855258973$ & $-0.064474836850$ & $-0.059798861352$\\
UCCSD(T) total energy / $E_h$ & $-342.850292153351$ & $-342.843469026361$ & $-342.839371852959$\\
UCCSD $T_1$ diagnostic & $0.043981$ & $0.021985$ & $0.042799$\\
\midrule
RCCSD energy / $E_h$ & $-342.791659220481$ & $-342.778994189511$ & $-342.781909137631$\\
RCCSD(T) triples / $E_h$ & $-0.061351171191$ & $-0.064474836850$ & $-0.060266614624$\\
RCCSD(T) total energy / $E_h$ & $-342.853010391672$ & $-342.843469026361$ & $-342.842175752255$\\
RCCSD $T_1$ diagnostic & $0.016120$ & $0.021985$ & $0.015638$\\
RCCSD $\max|t_1|$ / $\max|t_2|$ & $0.0358$ / $0.0885$ & $0.0504$ / $0.0686$ & $0.0364$ / $0.1066$\\
\bottomrule
\end{tabular}
\par\medskip\begin{minipage}{\linewidth}\footnotesize
All calculations use cc-pVTZ at the B3LYP/6-31+G(d) transition state geometries with six frozen C/O 1s core orbitals. At the P207 TS, the stable UHF reference collapses to the RHF limit, so UCCSD(T) and RCCSD(T) are identical.
\end{minipage}
\end{table}

\begin{table}[H]
\centering
\caption{Coupled cluster endpoint energies and diagnostics}
\label{tab:si-nevpt2-endpoints}
\begingroup\footnotesize\setlength{\tabcolsep}{3.5pt}
\begin{tabular}{llrrrrr}
\toprule
Path & Point & RHF / $E_h$ & RCCSD / $E_h$ & Triples / $E_h$ & RCCSD(T) / $E_h$ & $T_1$\\
\midrule
P132 & R & $-341.685886313$ & $-342.928591627$ & $-0.052717635$ & $-342.981309262415$ & 0.01374\\
P132 & P & $-341.707260990$ & $-342.939613305$ & $-0.051883898$ & $-342.991497203419$ & 0.01386\\
P207 & R & $-341.686633466$ & $-342.931171104$ & $-0.053263044$ & $-342.984434148516$ & 0.01410\\
P207 & P & $-341.707231120$ & $-342.939569875$ & $-0.051880432$ & $-342.991450307106$ & 0.01385\\
P66  & R & $-341.685460497$ & $-342.927752269$ & $-0.052622008$ & $-342.980374277017$ & 0.01357\\
P66  & P & $-341.706593329$ & $-342.937783050$ & $-0.051623315$ & $-342.989406365258$ & 0.01381\\
\bottomrule
\end{tabular}
\endgroup
\par\smallskip\begin{minipage}{\linewidth}\footnotesize All six endpoint UHF stability tests collapsed to the RHF limit ($\langle S^2\rangle\leq 1.7\times10^{-11}$) and were evaluated with RCCSD(T)/cc-pVTZ using six frozen C/O 1s core orbitals.\end{minipage}
\end{table}

\clearpage
\subsection{Natural Bond Orbitals, Bond Indices, and Comparison with P66}
\label{sec:si-r70-orbital-eda}
\label{sec:si-r70-nbo}
Natural bond orbital (NBO) analysis\cite{Reed1988NBO} used the built-in NBO 3.1 implementation in Gaussian 16 B.01\cite{Frisch2016Gaussian16} on the B3LYP/6-31+G(d) densities at the accepted DFT geometries. Wiberg bond indices were read from the total density in the natural atomic orbital basis. Atom labels follow the canonical order C1, O2, C3, H$_A$, C5, H6, H7, O8, H9, H10, O11, H$_B$. Thus H$_A$ and H$_B$ correspond to atom numbers 4 and 12 in the NBO output. Table~\ref{tab:si-nbo-bonds} lists the interatomic distances and Wiberg bond indices for both transition states in main Figure~6b,c.

NBOs were exported from the converged density using Gaussian's \texttt{SaveNBOs} option and converted to grids in real space with \texttt{cubegen}. Main Figure~6b,c displays isosurfaces at $|\psi|=0.06$~a.u.; the two colors denote opposite orbital phases. Table~\ref{tab:si-nbo-orbitals} lists the displayed orbitals and their occupancies, and Table~\ref{tab:si-nbo-donation} gives the second-order O11 lone pair donation terms into $\sigma^*$(C1--H$_A$).

\begin{table}[H]
\centering
\caption{Transition state distances and Wiberg bond indices}
\label{tab:si-nbo-bonds}
\begingroup\small\setlength{\tabcolsep}{4pt}
\begin{tabular}{lrrrr}
\toprule
Atom pair & $r_{132}$ / \AA & $r_{207}$ / \AA & WBI$_{132}$ & WBI$_{207}$\\
\midrule
C1--C3 & 2.1880 & 2.2005 & 0.6059 & 0.3509\\
C1--H$_A$ & 1.1295 & 1.1596 & 0.7464 & 0.7434\\
C3--H$_A$ & 1.8087 & 2.5178 & 0.0747 & 0.0245\\
O11--H$_A$ & 1.7745 & 1.6137 & 0.0715 & 0.1296\\
O11--H$_B$ & 0.9740 & 1.3633 & 0.7275 & 0.3082\\
C3--H$_B$ & 3.4880 & 1.3135 & 0.0005 & 0.4668\\
C1--O2 & 1.1685 & 1.1562 & 2.0747 & 2.1302\\
O8--O11 & 1.4813 & 1.4382 & 0.9561 & 1.0062\\
\bottomrule
\end{tabular}
\endgroup
\par\smallskip\begin{minipage}{\linewidth}\footnotesize Wiberg indices are dimensionless. Distances and Wiberg bond indices refer to the same transition state geometries.\end{minipage}
\end{table}

\begin{table}[H]
\centering
\caption{Orbitals displayed in main Figure~6b,c}
\label{tab:si-nbo-orbitals}
\begingroup\small\setlength{\tabcolsep}{4pt}
\begin{tabular}{llr}
\toprule
Path & Orbital & Occupancy\\
\midrule
P132 & $n_2$(O11) & 1.93770\\
P132 & $\sigma^*$(C1--H$_A$) & 0.09221\\
P132 & $\sigma$(C1--C3) & 1.90590\\
P207 & $n_3$(O11) & 1.67214\\
P207 & $\sigma^*$(C1--H$_A$) & 0.14068\\
P207 & $\sigma$(C3--H$_B$) & 1.71141\\
\bottomrule
\end{tabular}
\endgroup
\par\smallskip\begin{minipage}{\linewidth}\footnotesize Occupancies are in electrons.\end{minipage}
\end{table}

\begin{table}[H]
\centering
\caption{O11 lone pair donation into $\sigma^*$(C1--H$_A$)}
\label{tab:si-nbo-donation}
\begingroup\small\setlength{\tabcolsep}{4pt}
\begin{tabular}{llrrrr}
\toprule
Path & Donor & Occupancy & $E^{(2)}$ & $\epsilon_j-\epsilon_i$ & $F_{ij}$\\
\midrule
P132 & $n_1$(O11) & 1.99482 & 1.51 & 0.92 & 0.034\\
P132 & $n_2$(O11) & 1.93770 & 25.02 & 0.88 & 0.134\\
P207 & $n_1$(O11) & 1.97799 & 6.50 & 1.04 & 0.075\\
P207 & $n_2$(O11) & 1.89099 & 15.33 & 0.56 & 0.083\\
P207 & $n_3$(O11) & 1.67214 & 15.88 & 0.66 & 0.096\\
\bottomrule
\end{tabular}
\endgroup
\par\smallskip\begin{minipage}{\linewidth}\footnotesize $E^{(2)}$ is in \kcalmol{}; orbital energy gaps and Fock matrix elements are in atomic units. These are NBO second-order donor--acceptor estimates. The sobEDA orbital contribution in Section~\ref{sec:si-fragment-protocol} is the total relaxation contribution for the fixed fragment partition.\end{minipage}
\end{table}

\begin{figure}[H]
\centering
\includegraphics[width=0.82\linewidth]{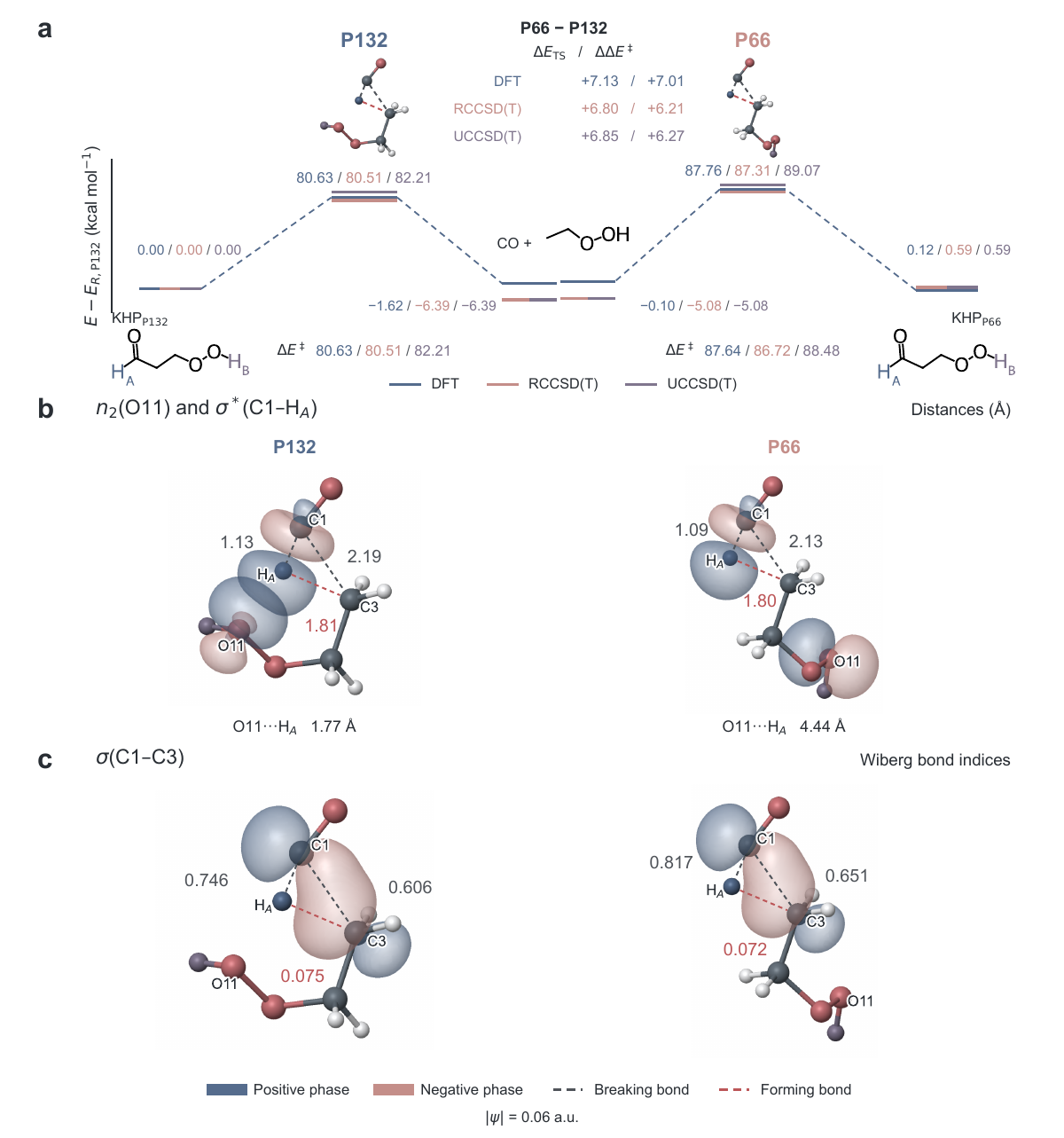}
\caption{Energy profiles and electronic structure of the two direct R70 pathways P132 and P66. (a) Electronic energies in \kcalmol{} at B3LYP/6-31+G(d) (blue), RCCSD(T)/cc-pVTZ (rose), and UCCSD(T)/cc-pVTZ (purple), ordered DFT/RCCSD(T)/UCCSD(T) at the DFT geometries. Vertical spacing is schematic; labels give the calculated energies. Coincident levels share a bar segmented by method color. Each method uses its P132 reactant as zero; local barriers use each pathway's own reactant. Upper values are P66 minus P132 differences. Products are the optimized IRC endpoints. RCCSD(T) uses internally stable RHF references, while UCCSD(T) uses stable UHF references at the TSs ($\langle S^2\rangle=0.51$ and $0.50$). The two treatments coincide at the endpoints and freeze six C/O core orbitals (Tables~\ref{tab:si-r70-energies} and~\ref{tab:si-nevpt2}). (b) The O11 lone pair and the $\sigma^*(\mathrm{C1{-}H}_A)$ NBO at each transition state. The second-order donor--acceptor term is 25.02~\kcalmol{} for P132 and falls below the 0.50~\kcalmol{} reporting threshold for P66. Labels on the dashed bonds give distances in \AA. (c) The $\sigma(\mathrm{C1{-}C3})$ NBO and Wiberg bond indices at the same geometries. Orbital isovalues are $\pm0.06$~a.u. Dark gray and red dashed lines indicate bonds broken and formed along the forward reaction, respectively.}
\label{fig:si-p66-energy}
\end{figure}

P66 (D0196) and P132 (D0050) both transfer H$_A$ from C1 to C3 while H$_B$ remains on O11. At the B3LYP/6-31+G(d) level, the P66 reactant and transition state lie 0.12 and 7.13~\kcalmol{} above those of P132, so the local electronic barrier of P66 is 7.01~\kcalmol{} higher (87.64 versus 80.63~\kcalmol{}; Figure~\ref{fig:si-p66-energy}a); with zero-point correction the difference is 7.13~\kcalmol{}. At the same DFT geometries, UCCSD(T)/cc-pVTZ places the P66 reactant and transition state 0.59 and 6.85~\kcalmol{} above those of P132, giving local electronic barriers of 88.48 and 82.21~\kcalmol{} ($\Delta\Delta E^\ddagger=+6.27$~\kcalmol{}; Tables~\ref{tab:si-r70-energies}, \ref{tab:si-nevpt2}, and~\ref{tab:si-nevpt2-endpoints}). With restricted closed-shell RCCSD(T)/cc-pVTZ references at both transition states, the local barriers are 86.72 and 80.51~\kcalmol{}, giving $\Delta E_{\mathrm{TS}}=+6.80$~\kcalmol{} and $\Delta\Delta E^\ddagger=+6.21$~\kcalmol{}. At the transition states, the forming C3--H$_A$ distances are nearly equal (1.80 and 1.81~\AA), but O11$\cdots$H$_A$ is 4.44~\AA{} in P66 and 1.77~\AA{} in P132. The second-order NBO donation from the O11 lone pair into $\sigma^*(\mathrm{C1{-}H}_A)$ is 25.02~\kcalmol{} in P132 and below the 0.50~\kcalmol{} printing threshold in P66 (Figure~\ref{fig:si-p66-energy}b). P66 reaches its saddle point at a shorter C1--C3 distance (2.13 versus 2.19~\AA) with a shorter C1--H$_A$ bond (1.09 versus 1.13~\AA); the corresponding Wiberg indices are 0.651 and 0.606 for C1--C3, 0.817 and 0.746 for C1--H$_A$, and 0.072 and 0.075 for C3--H$_A$ (Figure~\ref{fig:si-p66-energy}c).

\clearpage
\section{R70 Fragment Energy Decomposition and Geometric Controls}
\label{sec:si-r70-eda}

\subsection{Fragment Definition and sobEDA Decomposition along P132, P207, and P66}
\label{sec:si-fragment-protocol}
The fragment assignment in main Figure~7a is A = C1/O2/H$_A$ and B = the remaining nine atoms, retained at every sampled geometry. Fragment single points used neutral doublets at the geometries extracted from the complete molecule, in their own basis sets. Opposite fragment spin orientations gave an $M_S=0$ combined state; the frozen state was a broken-symmetry determinant. The final solutions for the complete molecule at the reactant minima and transition states converged to the closed-shell RKS limit. Calculations followed the sobEDA stage definitions\cite{Lu2023sobEDA} using Gaussian 16 B.01, UB3LYP/6-31+G(d), Cartesian d functions (6D), 7F, and \texttt{Integral=(UltraFine,Acc2E=12)}. Fragment and complete molecule SCF solutions used a convergence threshold of $10^{-8}$ and stability checks.

\begin{figure}[p]
\centering
\includegraphics[width=\linewidth]{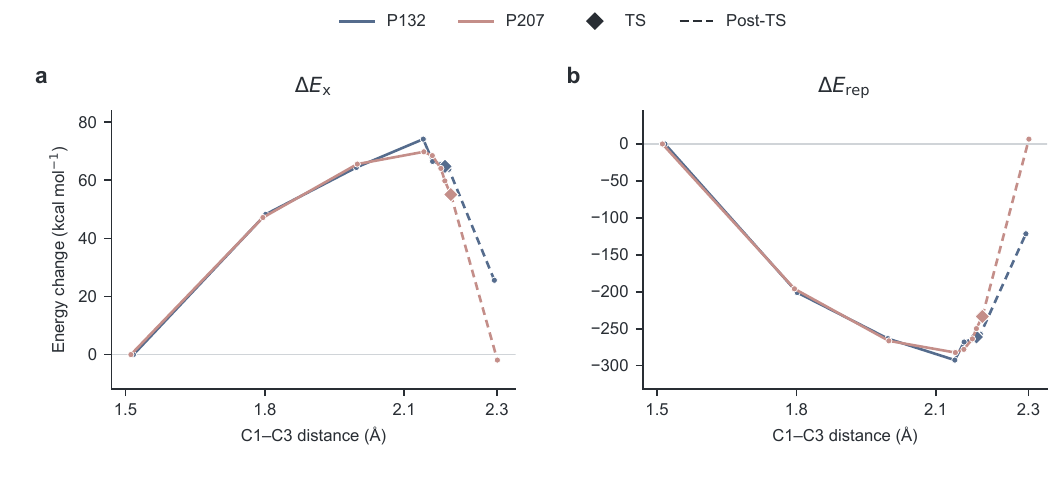}
\caption{Separate exchange and Pauli repulsion energy changes along the direct P132 (blue) and relay P207 (rose) IRCs. Changes are relative to each path's own reactant. Diamonds mark the respective transition states; dashed segments connect the samples beyond each transition state. Their sum is shown in main Figure~7g.}
\label{fig:si-exchange-pauli}
\end{figure}

The interfragment interaction is
\begin{equation}
E_{\mathrm{int}}=E_{\mathrm{whole}}-E_A-E_B
=E_{\mathrm{els}}+E_{\mathrm{x}}+E_{\mathrm{rep}}+E_{\mathrm{orb}}+E_{\mathrm{DFTc}}.
\end{equation}
No explicit dispersion correction was used. The Pauli repulsion term is the energy of the frozen state minus the promolecular energy, and the orbital term is the energy of the final state minus that of the frozen state. The latter includes reorganization of spin density during electron pairing, together with orbital polarization and charge redistribution. At the P132, P66, and P207 reactant geometries, the $\langle S^2\rangle$ values of the frozen state are 0.7215, 0.7256, and 0.7221; at their transition structures they are 0.9681, 0.9656, and 0.9793. All six final solutions have $\langle S^2\rangle=0.0000$ at the reported precision. The d functions are Cartesian (6D), as in the original Gaussian B3LYP/6-31+G(d) stationary point calculations. Main Figure~7g combines $E_{\mathrm{x}}+E_{\mathrm{rep}}$; Table~\ref{tab:si-eda-interaction} and Figure~\ref{fig:si-exchange-pauli} retain the separate terms.

For path $p$, every plotted component uses $\Delta E_{k,p}(q)=E_{k,p}(q)-E_{k,p}(R_p)$, where $R_p$ is that path's own reactant minimum. Consequently,
\begin{equation}
\Delta E_{\mathrm{total},p}=\Delta E_{A,p}+\Delta E_{B,p}+\Delta E_{\mathrm{int},p}.
\end{equation}
At every sampled geometry of P132, P207, and P66, the fragment and interaction energy changes reproduced the total energy change within 0.002~\kcalmol{}, and the five interaction terms reproduced the interaction energy change to the same tolerance.
For P132 and P66, C1--C3 breaks across the fragment boundary and C3--H$_A$ forms across it; C1--H$_A$ breaks within A, while O11--H$_B$ remains intact within B. In P207, O11--H$_A$ forms across the boundary, and O11--H$_B$ cleavage and C3--H$_B$ formation occur within B. Fragment and interaction contributions are interpreted using these assignments and each pathway's own reactant reference.
The geometric controls in Section~\ref{sec:si-geometric-controls} instead compare paths using common fragment references and interpolation at prescribed C--C distances. The native IRC profiles below use each calculated geometry at its actual C1--C3 distance; straight segments connect the samples. Nine geometries per path include the reactant, the respective transition state, and points beyond the transition state. Tables~\ref{tab:si-eda-fragments} and~\ref{tab:si-eda-interaction} give the fragment and interaction energy changes, respectively, for the same IRC geometries, and Tables~\ref{tab:si-eda-ts} and~\ref{tab:si-eda-paired} summarize the transition state and paired stage comparisons.

\begin{table}[H]
\centering
\caption{Native IRC fragment and total energy changes}
\label{tab:si-eda-fragments}
\begingroup\small\setlength{\tabcolsep}{4pt}
\begin{tabular}{lrrrrr}
\toprule
Geometry & $r_{\mathrm{CC}}$ & $\Delta E_A$ & $\Delta E_B$ & $\Delta E_{\mathrm{int}}$ & $\Delta E_{\mathrm{total}}$\\
\midrule
P132 R & 1.51696 & 0.000 & 0.000 & 0.000 & 0.000\\
P132 f93 & 1.80190 & -0.225 & 2.950 & 17.442 & 20.166\\
P132 f103 & 1.99707 & 4.766 & 0.071 & 33.402 & 38.239\\
P132 f114 & 2.14120 & 25.841 & -2.083 & 49.416 & 73.173\\
P132 f116 & 2.16130 & 24.644 & -2.385 & 55.519 & 77.778\\
P132 f118 & 2.17965 & 21.167 & -2.651 & 61.782 & 80.298\\
P132 TS & 2.18797 & 18.940 & -2.763 & 64.451 & 80.628\\
P132 f120 & 2.19630 & 16.651 & -2.872 & 66.512 & 80.290\\
P132 f133 & 2.29430 & 14.563 & -3.030 & 26.216 & 37.749\\
P207 R & 1.51153 & 0.000 & 0.000 & 0.000 & 0.000\\
P207 f132 & 1.79581 & -0.549 & 10.004 & 24.014 & 33.469\\
P207 f145 & 1.99916 & -1.185 & 8.667 & 42.097 & 49.579\\
P207 f156 & 2.14245 & 0.746 & 9.828 & 55.652 & 66.225\\
P207 f158 & 2.16072 & 2.047 & 10.970 & 57.320 & 70.338\\
P207 f161 & 2.17909 & 4.038 & 15.876 & 58.366 & 78.280\\
P207 f163 & 2.18770 & 5.290 & 18.187 & 59.970 & 83.447\\
P207 TS & 2.20054 & 7.567 & 12.984 & 66.164 & 86.716\\
P207 f181 & 2.30077 & 32.030 & -15.717 & 27.922 & 44.235\\
\bottomrule
\end{tabular}
\endgroup
\par\smallskip\begin{minipage}{\linewidth}\footnotesize Distances are in \AA{} and energies in \kcalmol{} relative to each path\textquotesingle s reactant geometry. R and TS denote the reactant minimum and transition state; f labels preserve the original IRC frame index.\end{minipage}
\end{table}

\begin{table}[H]
\centering
\caption{Native IRC sobEDA interaction components}
\label{tab:si-eda-interaction}
\begingroup\small\setlength{\tabcolsep}{4pt}
\begin{tabular}{lrrrrr}
\toprule
Geometry & $\Delta E_{\mathrm{els}}$ & $\Delta E_{\mathrm{x}}$ & $\Delta E_{\mathrm{rep}}$ & $\Delta E_{\mathrm{orb}}$ & $\Delta E_{\mathrm{DFTc}}$\\
\midrule
P132 R & 0.000 & 0.000 & 0.000 & 0.000 & 0.000\\
P132 f93 & 86.564 & 48.299 & -201.110 & 78.916 & 4.773\\
P132 f103 & 112.414 & 64.443 & -263.466 & 113.298 & 6.714\\
P132 f114 & 135.561 & 74.187 & -292.512 & 122.532 & 9.649\\
P132 f116 & 121.705 & 66.503 & -268.080 & 127.149 & 8.244\\
P132 f118 & 122.720 & 65.545 & -264.165 & 129.393 & 8.290\\
P132 TS & 122.829 & 64.795 & -261.244 & 129.836 & 8.236\\
P132 f120 & 122.593 & 63.820 & -257.554 & 129.526 & 8.127\\
P132 f133 & 87.393 & 25.595 & -121.606 & 32.396 & 2.438\\
P207 R & 0.000 & 0.000 & 0.000 & 0.000 & 0.000\\
P207 f132 & 87.503 & 47.188 & -196.073 & 81.025 & 4.371\\
P207 f145 & 119.099 & 65.591 & -266.478 & 116.961 & 6.925\\
P207 f156 & 129.486 & 69.823 & -282.331 & 130.706 & 7.967\\
P207 f158 & 129.285 & 68.506 & -277.975 & 129.523 & 7.981\\
P207 f161 & 127.223 & 64.094 & -263.805 & 122.828 & 8.025\\
P207 f163 & 125.545 & 59.812 & -249.937 & 116.463 & 8.088\\
P207 TS & 124.923 & 55.109 & -233.501 & 111.551 & 8.082\\
P207 f181 & 60.513 & -1.886 & 6.551 & -38.799 & 1.543\\
\bottomrule
\end{tabular}
\endgroup
\par\smallskip\begin{minipage}{\linewidth}\footnotesize All values are in \kcalmol{} relative to the respective reactant. The five terms sum to $\Delta E_{\mathrm{int}}$ in Table~\ref{tab:si-eda-fragments}; explicit dispersion is zero.\end{minipage}
\end{table}

\begin{table}[H]
\centering
\caption{Energy changes at the respective transition states}
\label{tab:si-eda-ts}
\begingroup\small\setlength{\tabcolsep}{4pt}
\begin{tabular}{lrrr}
\toprule
Component & P132 & P207 & P132 $-$ P207\\
\midrule
$\Delta E_A$ & 18.940 & 7.567 & 11.373\\
$\Delta E_B$ & -2.763 & 12.984 & -15.747\\
$\Delta E_{\mathrm{els}}$ & 122.829 & 124.923 & -2.094\\
$\Delta E_{\mathrm{x}}$ & 64.795 & 55.109 & 9.686\\
$\Delta E_{\mathrm{rep}}$ & -261.244 & -233.501 & -27.743\\
$\Delta E_{\mathrm{x+rep}}$ & -196.449 & -178.393 & -18.057\\
$\Delta E_{\mathrm{orb}}$ & 129.836 & 111.551 & 18.285\\
$\Delta E_{\mathrm{DFTc}}$ & 8.236 & 8.082 & 0.154\\
$\Delta E_{\mathrm{int}}$ & 64.451 & 66.164 & -1.713\\
$\Delta E_{\mathrm{total}}$ & 80.628 & 86.716 & -6.087\\
\bottomrule
\end{tabular}
\endgroup
\par\smallskip\begin{minipage}{\linewidth}\footnotesize Units are \kcalmol{}. Each path uses its own reactant reference and its own TS geometry. Exchange plus Pauli repulsion and total interaction rows are subtotals. Differences and sums were calculated before rounding.\end{minipage}
\end{table}

\clearpage

\begin{table}[H]
\centering
\caption{Comparison of native geometries along the two paths}
\label{tab:si-eda-paired}
\begingroup\small\setlength{\tabcolsep}{4pt}
\begin{tabular}{lrrrrr}
\toprule
Stage & $r_{132}$ & $r_{207}$ & $\delta E_{A+B}$ & $\delta E_{\mathrm{int}}$ & $\delta E_{\mathrm{total}}$\\
\midrule
R & 1.51696 & 1.51153 & 0.000 & 0.000 & 0.000\\
1.80 & 1.80190 & 1.79581 & -6.730 & -6.572 & -13.302\\
2.00 & 1.99707 & 1.99916 & -2.645 & -8.695 & -11.339\\
2.14 & 2.14120 & 2.14245 & 13.184 & -6.236 & 6.948\\
2.16 & 2.16130 & 2.16072 & 9.242 & -1.802 & 7.440\\
2.18 & 2.17965 & 2.17909 & -1.398 & 3.417 & 2.018\\
2.188 & 2.18797 & 2.18770 & -7.299 & 4.481 & -2.819\\
TS & 2.18797 & 2.20054 & -4.374 & -1.713 & -6.087\\
2.30 & 2.29430 & 2.30077 & -4.780 & -1.705 & -6.486\\
\bottomrule
\end{tabular}
\endgroup
\par\smallskip\begin{minipage}{\linewidth}\footnotesize Distances are in \AA{} and energy differences in \kcalmol{}. $\delta$ denotes P132 minus P207 for changes referenced to each path\textquotesingle s own reactant. Each row compares the two listed native geometries; no interpolation is used. The TS row compares the respective saddle points.\end{minipage}
\end{table}

\begin{figure}[H]
\centering
\includegraphics[width=0.92\linewidth]{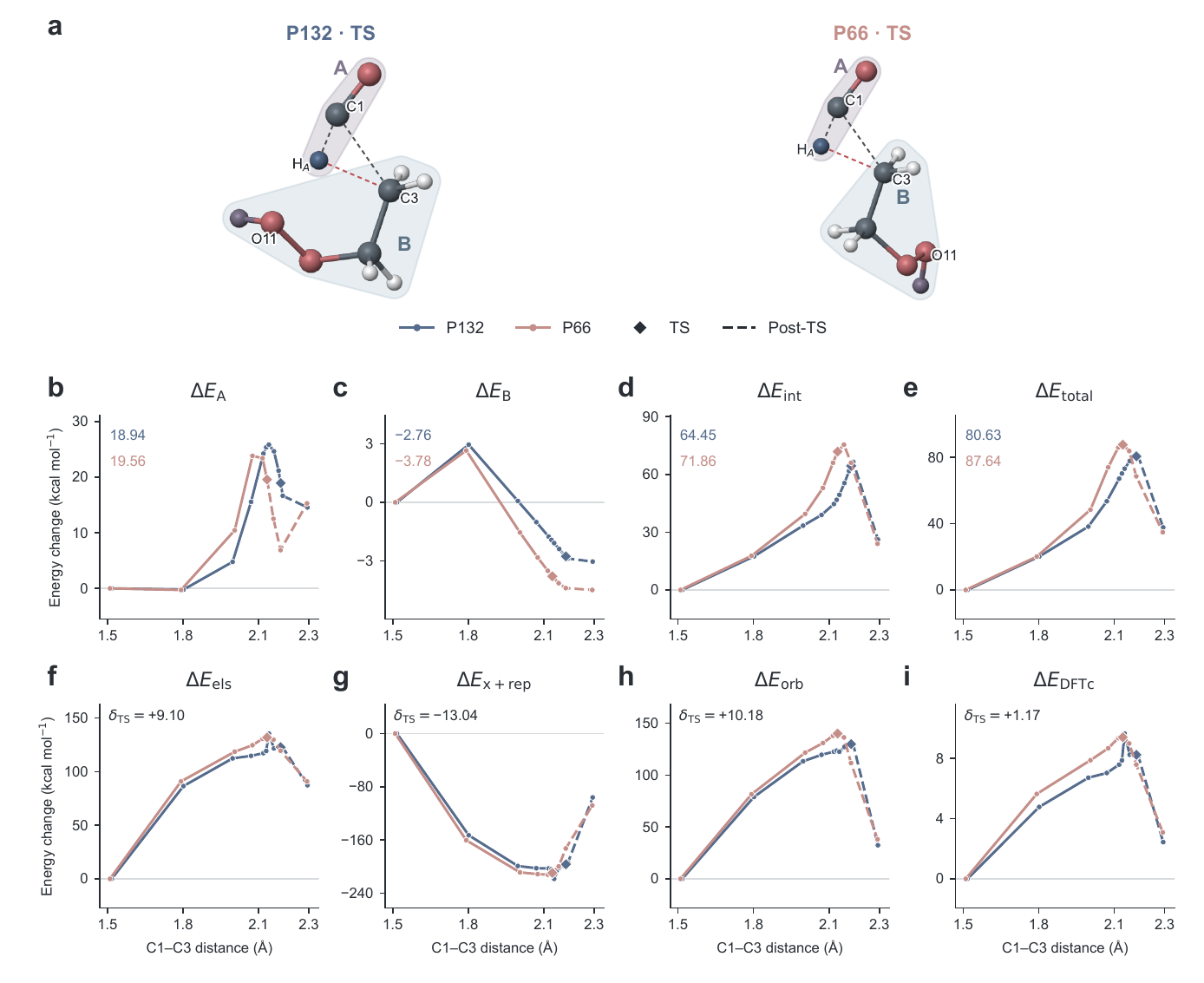}
\caption{Fragment and interaction energy changes along the P132 and P66 IRCs. (a) Transition states with fragment A (C1, O2, and H$_A$) and fragment B (the remaining nine atoms); fragment membership is fixed along each IRC. (b--e) Energy changes for fragment A, fragment B, the interaction between them, and the full system, relative to the reactant minimum of each pathway; colored values are evaluated at the corresponding transition state. (f--i) Electrostatic, exchange--repulsion ($E_x+E_\mathrm{rep}$), orbital, and DFT correlation contributions to the interaction energy change. The horizontal axis is the C1--C3 distance, and dashed extensions show sampled IRC points on the product side. Diamonds locate the transition states. $\delta_\mathrm{TS}$ values are P66 minus P132, each referenced to its own reactant. Energies are in \kcalmol.}
\label{fig:si-p66-eda}
\end{figure}

Applying the same HCO/rest partition and sobEDA protocol to P66 (Figure~\ref{fig:si-p66-eda}a), Table~\ref{tab:si-p66-decomposition} lists the P66 minus P132 differences at the reactants, at the transition states, and in the changes between them. Of the 7.01~\kcalmol{} barrier increment, the interaction term contributes $+7.41$~\kcalmol{} and the two fragment terms $-0.40$~\kcalmol{} in total. The decomposition of the P207 increment relative to P132 is given in main Table~2.

\begin{table}[H]
\centering
\caption{P66 minus P132 energy differences in the HCO/rest partition}
\label{tab:si-p66-decomposition}
\small\begin{tabular}{lrrr}
\toprule
Component & At reactants & At transition states & Difference of local changes\\
\midrule
Fragment A (HCO) & 0.14 & 0.77 & 0.62\\
Fragment B (rest) & $-0.28$ & $-1.30$ & $-1.02$\\
Interaction & 0.25 & 7.66 & 7.41\\
\quad electrostatic & $-0.80$ & 8.30 & 9.10\\
\quad exchange & $-1.69$ & 5.37 & 7.06\\
\quad Pauli repulsion & 6.09 & $-14.01$ & $-20.09$\\
\quad exchange--repulsion & 4.40 & $-8.64$ & $-13.04$\\
\quad orbital & $-3.99$ & 6.19 & 10.18\\
\quad DFT correlation & 0.64 & 1.81 & 1.17\\
\midrule
Total & 0.12 & 7.13 & 7.01\\
\bottomrule
\end{tabular}
\par\medskip\begin{minipage}{\linewidth}\footnotesize
Values in \kcalmol{} at B3LYP/6-31+G(d). The last column equals the transition state difference minus the reactant difference. Exchange--repulsion is the sum of the exchange and Pauli repulsion rows. Section~\ref{sec:si-data-index} identifies the source table with unrounded differences.
\end{minipage}
\end{table}

\clearpage
\subsection{Geometric Controls at Matched Distances and HCO Angles}
\label{sec:si-geometric-controls}
For the fixed atom partition A = C1/O2/H$_A$ (HCO) and B = the remaining nine atoms, evaluated as neutral doublets at the corresponding extracted geometries,
\begin{align}
E_{\mathrm{prep}}&=(E_A-E_A^\ast)+(E_B-E_B^\ast),\\
E_{\mathrm{int}}&=E_{\mathrm{whole}}-E_A-E_B.
\end{align}
The common reference energies $E_A^\ast$ and $E_B^\ast$ cancel when taking differences between the direct and relay pathways. Preparation terms include structural and internal electronic reorganization. Scalar energies are interpolated between existing sampled points at C1--C3 distances of 2.15 and 2.20~\AA{} (Tables~\ref{tab:si-decomposition}--\ref{tab:si-opening}). At the latter coordinate P132 is just beyond its TS and P207 is just before its TS.

\begin{table}[H]
\centering
\caption{Differences in DFT energy components between the direct and relay pathways}
\label{tab:si-decomposition}
\small\begin{tabular}{lrrrrr}
\toprule
$r_{\mathrm{CC}}$ / \AA & HCO & B & Preparation & Interaction & Total\\
\midrule
2.15 & 23.954 & -13.473 & 10.481 & -2.065 & 8.416\\
2.20 & 7.667 & -17.313 & -9.647 & 3.628 & -6.018\\
Change & -16.287 & -3.841 & -20.128 & 5.693 & -14.434\\
\bottomrule
\end{tabular}
\par\medskip\begin{minipage}{\linewidth}\footnotesize
Energies are in \kcalmol{}. Change denotes the value at 2.20 \AA{} minus that at 2.15 \AA.
\end{minipage}
\end{table}

\begin{table}[H]
\centering
\caption{HCO angle controls at $150^\circ$}
\label{tab:si-angle}
\small\begin{tabular}{lrrrr}
\toprule
$r_{\mathrm{CC}}$ / \AA & $\theta_{\mathrm{direct}}$ & $\theta_{\mathrm{relay}}$ & $\Delta E_A$ (IRC) & $\Delta E_A$ ($150^\circ$)\\
\midrule
2.15 & 176.77 & 136.53 & 23.954 & -0.048\\
2.20 & 157.92 & 146.63 & 7.667 & -0.734\\
\bottomrule
\end{tabular}
\par\medskip\begin{minipage}{\linewidth}\footnotesize
Angles are in degrees and energy differences in \kcalmol{}. The controls retain the C--O and C--H lengths of each geometry.
\end{minipage}
\end{table}

\begin{table}[H]
\centering
\caption{Changes in the local cost of opening the HCO angle}
\label{tab:si-opening}
\small\begin{tabular}{lrrr}
\toprule
Anchor angle & Native O11 effect & C--C effect, native & C--C effect, reoriented\\
\midrule
$143.14^\circ$ & -0.549 & -0.355 & -0.397\\
$166.18^\circ$ & -1.136 & -0.617 & -0.660\\
\bottomrule
\end{tabular}
\par\medskip\begin{minipage}{\linewidth}\footnotesize
Values are in \kcalmol{}. The O11 effect is native minus reoriented, averaged over the two C--C distances. The C--C effect is the change in angle opening cost upon increasing the distance by 0.04 \AA. Opening costs themselves remain positive. Reorientation preserves internal OOH geometry and changes paired H$_A\cdots$O11 distances by at most 0.00887 \AA.
\end{minipage}
\end{table}

\clearpage
\section{Harmonic Transition State Theory Rate Estimates}
\label{sec:si-network}
\label{sec:si-tst-rates}
We estimated relative rate constants at 600 and 800~K using conventional transition state theory in the rigid rotor and harmonic oscillator approximation on the B3LYP/6-31+G(d) stationary points of the 349 pathways, with unscaled harmonic frequencies and a Wigner tunneling correction.\cite{Wigner1932Tunneling} For saddle point $i$, the rate contribution $k_i$ and Wigner factor $\kappa_i$ are
\begin{align}
k_i&=\kappa_i\frac{k_\mathrm BT}{h}\exp\!\left[-\frac{G_i^\ddagger-G_\mathrm{R}}{RT}\right], &
\kappa_i&=1+\frac{1}{24}\left(\frac{h|\nu_i^\ddagger|}{k_\mathrm BT}\right)^2 .
\end{align}
Here $G_i^\ddagger$ is the free energy of saddle point $i$, and $|\nu_i^\ddagger|$ is the magnitude of its imaginary frequency in s$^{-1}$. We assumed that KHP conformers interconvert rapidly relative to reaction. All pathways therefore share the free energy $G_\mathrm R$ of the equilibrated reactant pool, which cancels in the rate ratios. Translational contributions also cancel. All 291 transition structures and the representatives of all 22 reactant conformer families have $C_1$ geometry. This assignment was checked by minimizing the all-atom RMSD over all 25,920 permutations preserving atomic elements and proper or improper orthogonal transformations. The smallest RMSDs under improper transformations were 0.318~\AA{} for transition structures and 0.374~\AA{} for reactants. For nonidentity atom permutations under proper rotation, the corresponding minima were 0.308 and 0.592~\AA{}, respectively, all above the 0.01~\AA{} symmetry tolerance. Thus, the rotational symmetry numbers are unity, and every conformer and transition structure has two distinct mirror forms.\cite{FernandezRamos2007Symmetry} For the racemic, equilibrated reactant pool, the common optical degeneracy of two multiplies both the transition state sum and the reactant partition sum and cancels. We therefore counted each mirror family once with unit weight. The 233 transition structures without a sampled mirror partner are chiral structures with an unsampled enantiomer; likewise, the single sampled members of RF18, RF21, and RF22 in Table~\ref{tab:si-conformers} each represent a mirror pair.

\begin{figure}[H]
\centering
\includegraphics[width=8.5cm]{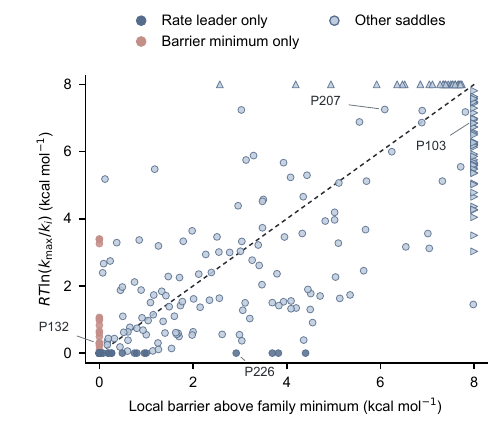}
\caption{Local electronic barrier and rate ordering at 800~K for the 265 distinct saddle points in the 47 product families with two or more located saddle points. The horizontal axis gives each local electronic barrier relative to the lowest in its family, in \kcalmol{}. The vertical axis gives $RT\ln(k_{\max}/k_i)$, where $k_{\max}$ is the largest contribution in the family, from harmonic transition state theory with Wigner corrections, assuming rapid interconversion of KHP conformers. The dashed line marks equal values on both axes. In 15 families, the leading saddle point (dark blue, on the horizontal axis) differs from the saddle point with the lowest local barrier (rose, on the vertical axis). Pale circles mark all other saddle points, including those that satisfy both criteria at the origin. Triangles mark the 79 saddle points with either value above 8~\kcalmol{}, projected radially from the origin onto the plot boundary. Of the nine saddle points in R70 (F37), P226 and P132, which has the lowest local barrier, contribute 24.9\% and 20.9\% of the family rate; P207 (R70) and the radially projected P103 (R40) saddle points are also labeled.}
\label{fig:si-barrier-rate-order}
\end{figure}

For each product family, $\Sigma=\sum_i k_i$ is the sum over the distinct saddle points located here.\cite{Vereecken2003Multirotamer,Zheng2011MST,Yu2011MSVTST,Moller2016MCTST} In Table~\ref{tab:si-family-spread}, $k_{\max}=\max_i k_i$ denotes the contribution of the leading saddle point at 800~K. This saddle point minimizes $G_i^\ddagger-RT\ln\kappa_i$. It need not have the lowest local electronic barrier, which is referenced to the path's own reactant conformer and contains no zero-point, thermal, or tunneling contributions. At 800~K, the two criteria select different saddle points in 15 of the 47 families with two or more located saddle points (Figure~\ref{fig:si-barrier-rate-order}). The reference contribution $k_{\mathrm{ref}}$ is the sum over the strictly matched Grambow saddle points in that family, evaluated from the B3LYP/6-31+G(d) geometries, harmonic frequencies, and common equilibrated reactant pool of this work (counting each mirror image pair, such as P215/P49 [D0061/D0179] in F6, once). We report $\Sigma/k_{\mathrm{ref}}$ in Table~\ref{tab:si-family-spread} for the 33 families in which the lowest reported channel was structurally reproduced.

At 800~K, five families account for 99.1\% of the rate sum with Wigner tunneling corrections across all 291 saddle points on the RKS singlet surface: F39 (78.8\%; 75.3\% without $\kappa_i$), F5 (9.8\%; 10.6\% without $\kappa_i$), F0 (7.3\%; 9.6\% without $\kappa_i$), F18 (1.8\%; 2.0\% without $\kappa_i$), and F25 (1.3\%; 1.4\% without $\kappa_i$), followed by F11 (0.50\%) and F15 (0.30\%), whereas families with minimum local barriers above 60~\kcalmol{} each contribute below $10^{-4}\%$. Across the 47 families with multiple located saddle points, $\Sigma/k_{\max}$ exceeded two in 19 families at 800~K and 14 families at 600~K, including F5 ($\Sigma/k_{\max}=3.67$, $\Sigma/k_{\mathrm{ref}}=3.67$ across 22 saddle points), F15 ($2.96$ and $2.96$ across seven saddle points), and F25 ($\Sigma/k_{\max}=5.25$ across 27 saddle points, where P92 [D0220] contributes 20.0\% versus 15.6\% from P186 [D0106], which has the lowest local barrier). Five families with higher barriers had $\Sigma/k_{\mathrm{ref}}>10$ at both temperatures: R73 (F6; 12.53 at 800~K, reflecting the lower free energy of P192 [D0112], D0045, and D0154 relative to the reoptimized P215/P49 [D0061/D0179] saddle point), R33 (F13; 11.60 at 800~K), R15 (F33; 31.37 at 800~K), R70 (F37; $5.1\times10^{2}$ at 600~K and $3.9\times10^{2}$ at 800~K relative to P207), and R40 (F47; $2.6\times10^{5}$ at 600~K and $9.1\times10^{3}$ at 800~K relative to P103, with P222 accounting for nearly the entire sum).

We also tested the sensitivity of these results to low vibrational frequencies at 800~K by raising real transition state frequencies below a floor of 50 or 100~cm$^{-1}$ to the floor in the vibrational entropy, with zero-point energies, thermal enthalpies, Wigner factors, and the treatment of enantiomeric structures unchanged. The leading saddle point differs from the one with the lowest local electronic barrier in 15 families without a floor and in 13 and 12 families with the two floors, and the median $\Sigma/k_{\max}$ is 1.89, 1.87, and 1.81. In R70, the P226 and P132 shares are 24.9\% and 20.9\% without a floor, 25.0\% and 21.0\% with the 50~cm$^{-1}$ floor, and 24.4\% and 25.0\% with the 100~cm$^{-1}$ floor. The P116/P239 rate ratio in R33 is 1.65, 1.65, and 2.32.

Table~\ref{tab:si-single-saddle} compares the family sum with the sum over a specified subset of saddle points. Taking each of the 265 saddle points in the 47 families in turn as the sole recorded pathway gave a median ratio of 12.5 at 800~K. The ratio exceeded 10 in 55\% of cases, $10^2$ in 32\%, and $10^4$ in 22\%. For the individual searches, ratios were evaluated only in families where the method located at least one saddle point. The ratio exceeded ten in two families for NEB, three for DE-GSM, and one for SE-GSM, spanning four distinct families (F21, F47, N02, and R45). With the Wigner factors held fixed, a change of 1~\kcalmol{} in the relative free energy of two saddle points changes their rate ratio by a factor of 1.88 at 800~K and 2.31 at 600~K.

\begin{table}[H]
\centering
\caption{Error in the rate constant from including only a subset of saddle points}\label{tab:si-single-saddle}
\footnotesize
\setlength{\tabcolsep}{4pt}
\resizebox{\linewidth}{!}{%
\begin{tabular}{rlrrrrrrrr}
\toprule
$T$/K & Recorded saddle points & $n$ & Median & $>10$ & $>10^{2}$ & $>10^{4}$ & Max & Leading missed & No saddle point\\
\midrule
600 & Leading saddle point only & 47 & 1.62 & 0 & 0 & 0 & 4.50 & -- & --\\
600 & One saddle point (any) & 265 & 17.98 & 155 & 91 & 66 & $8.7\times10^{48}$ & -- & --\\
600 & NEB saddle points only & 43 & 1.33 & 4 & 1 & 1 & $5.9\times10^{14}$ & 11 & 4\\
600 & DE-GSM saddle points only & 45 & 1.12 & 3 & 2 & 1 & $2.6\times10^{5}$ & 10 & 2\\
600 & SE-GSM saddle points only & 44 & 1.23 & 2 & 1 & 1 & $2.5\times10^{5}$ & 11 & 3\\
\midrule
800 & Leading saddle point only & 47 & 1.89 & 0 & 0 & 0 & 5.25 & -- & --\\
800 & One saddle point (any) & 265 & 12.53 & 147 & 84 & 57 & $1.3\times10^{36}$ & -- & --\\
800 & NEB saddle points only & 43 & 1.40 & 2 & 1 & 1 & $1.1\times10^{11}$ & 10 & 4\\
800 & DE-GSM saddle points only & 45 & 1.17 & 3 & 1 & 0 & $9.1\times10^{3}$ & 12 & 2\\
800 & SE-GSM saddle points only & 44 & 1.30 & 1 & 1 & 0 & $8.4\times10^{3}$ & 12 & 3\\
\bottomrule
\end{tabular}}
\par\medskip\begin{minipage}{\linewidth}\footnotesize
The error factor is the family rate constant summed over the distinct saddle points located here divided by the rate constant through the recorded saddle point(s), evaluated for the 47 families with two or more distinct saddle points. For ``One saddle point (any)'', $n$ counts every saddle point of these families as the single recorded one. For rows restricted to a single search method, $n$ counts the families in which the method located at least one saddle point; Leading missed counts those of them in which it did not locate the leading saddle point, the one with the largest rate contribution with Wigner tunneling correction at that temperature, and No saddle point counts the families in which it located none. Columns $>10$, $>10^{2}$, and $>10^{4}$ count cases exceeding these factors.
\end{minipage}
\end{table}

\clearpage
\section{Stationary Points and Path Evidence}
\label{sec:si-path-evidence}
Each of the 349 primary pathways comprises an optimized KHP reactant (R), transition state (TS), and product (P), giving 1,047 stationary point records with Cartesian coordinates and complete harmonic frequencies. Table~\ref{tab:si-stationary-energies} gives their absolute electronic energies and the imaginary frequency of each TS. Coordinates are in \AA, energies in hartree, and unscaled frequencies in cm$^{-1}$. Each structure has 30 vibrational modes. Each TS has one negative frequency, and the R and P minima have none. Local barriers and reaction energies follow $E_{\mathrm{TS}}-E_R$ and $E_P-E_R$, with $1~E_h=627.5094740631$~\kcalmol.

Coordinates retain native Gaussian atom order throughout each R/TS/P triplet. For each primary path, the pathway index gives the permutation (indexed from zero) mapping canonical article atom indices to native Gaussian order for the 12 atoms. Table~\ref{tab:si-path-labels} links manuscript labels to primary pathway identifiers.

\begingroup
\small\singlespacing
\setlength{\tabcolsep}{5pt}
\begin{longtable}{lrrrr}
\caption{Absolute electronic energies and imaginary frequencies of the pathway stationary points}\label{tab:si-stationary-energies}\\
\toprule
Path & $E_R/E_h$ & $E_{\mathrm{TS}}/E_h$ & $E_P/E_h$ & $\nu_{\mathrm{imag}}$/cm$^{-1}$\\
\midrule
\endfirsthead
\multicolumn{5}{l}{Table~\thetable{} (continued)}\\
\toprule
Path & $E_R/E_h$ & $E_{\mathrm{TS}}/E_h$ & $E_P/E_h$ & $\nu_{\mathrm{imag}}$/cm$^{-1}$\\
\midrule
\endhead
\midrule\multicolumn{5}{r}{Continued on next page}\\\endfoot
\bottomrule\endlastfoot
D0015 & -343.499057314 & -343.437232757 & -343.622529693 & -391.0125\\
D0016 & -343.500175073 & -343.369249980 & -343.428359059 & -1068.9465\\
D0017 & -343.499056183 & -343.394124321 & -343.590769089 & -1464.8812\\
D0018 & -343.498385732 & -343.339689611 & -343.456481113 & -1372.9710\\
D0019 & -343.499055971 & -343.369586029 & -343.501241878 & -1528.0568\\
D0020 & -343.498004640 & -343.348760405 & -343.463782484 & -1977.4742\\
D0021 & -343.500174002 & -343.371558372 & -343.510763101 & -485.3911\\
D0022 & -343.500549601 & -343.356712673 & -343.470835850 & -381.8541\\
D0023 & -343.500549491 & -343.380488540 & -343.483584145 & -2209.6243\\
D0024 & -343.499750324 & -343.334591396 & -343.455719053 & -1713.7644\\
D0025 & -343.500548817 & -343.367860979 & -343.461081640 & -517.0289\\
D0027 & -343.500582744 & -343.376403299 & -343.385071704 & -489.5274\\
D0028 & -343.500584507 & -343.378262572 & -343.439212741 & -800.3879\\
D0029 & -343.500583343 & -343.371638341 & -343.461499537 & -557.9413\\
D0030 & -343.500584300 & -343.356581915 & -343.502733530 & -1031.2024\\
D0031 & -343.498828820 & -343.360880772 & -343.413129784 & -2038.5075\\
D0032 & -343.499108480 & -343.392178319 & -343.440574011 & -1387.8429\\
D0033 & -343.500584962 & -343.373983387 & -343.464298119 & -645.9819\\
D0034 & -343.499056598 & -343.357364729 & -343.477424654 & -841.8734\\
D0035 & -343.498004607 & -343.391876452 & -343.574903643 & -945.3979\\
D0036 & -343.499108595 & -343.335760113 & -343.447758782 & -573.6010\\
D0037 & -343.497828719 & -343.378893474 & -343.565580864 & -487.2414\\
D0038 & -343.498337941 & -343.372679606 & -343.523380229 & -1609.6179\\
D0039 & -343.499057567 & -343.362997122 & -343.419538711 & -2043.0012\\
D0040 & -343.500548903 & -343.389708420 & -343.588440509 & -1526.6443\\
D0041 & -343.498194817 & -343.362252375 & -343.415399343 & -2043.4113\\
D0042 & -343.499108177 & -343.392231313 & -343.588440614 & -1552.6933\\
D0043 & -343.499751000 & -343.420667544 & -343.421779383 & -183.2971\\
D0044 & -343.500548261 & -343.365851756 & -343.445552191 & -1171.8839\\
D0045 & -343.498004834 & -343.388624784 & -343.464743906 & -965.4623\\
D0046 & -343.498004628 & -343.389504748 & -343.481256278 & -2127.9173\\
D0047 & -343.499056190 & -343.427493240 & -343.485363996 & -1483.8787\\
D0048 & -343.499055749 & -343.367190008 & -343.498382929 & -1630.1496\\
D0049 & -343.498661441 & -343.358721316 & -343.501534353 & -1151.7585\\
D0050 & -343.498385326 & -343.369896035 & -343.500962873 & -1509.5671\\
D0051 & -343.498829169 & -343.322772481 & -343.403541111 & -790.7563\\
D0052 & -343.498828882 & -343.379718541 & -343.615215044 & -1059.8432\\
D0053 & -343.497514515 & -343.400406281 & -343.484891504 & -519.6639\\
D0054 & -343.497367620 & -343.390958743 & -343.574491030 & -901.5776\\
D0055 & -343.500174537 & -343.413894016 & -343.432449229 & -1430.1923\\
D0056 & -343.499108731 & -343.416098503 & -343.588440572 & -1353.9814\\
D0057 & -343.499057462 & -343.370167541 & -343.471150460 & -647.5878\\
D0058 & -343.499505784 & -343.340688396 & -343.452600653 & -1886.5151\\
D0059 & -343.499056724 & -343.349481097 & -343.409255709 & -627.6973\\
D0060 & -343.500174475 & -343.362489021 & -343.414336378 & -2029.9500\\
D0061 & -343.498436974 & -343.387017930 & -343.464744313 & -995.3995\\
D0062 & -343.497855376 & -343.385502704 & -343.484166342 & -2109.2982\\
D0063 & -343.498829280 & -343.385896372 & -343.590174973 & -1620.5507\\
D0064 & -343.498386024 & -343.324582439 & -343.450160677 & -1998.1485\\
D0065 & -343.499506390 & -343.353880298 & -343.464744884 & -903.4101\\
D0067 & -343.499056042 & -343.374450889 & -343.437267672 & -794.2502\\
D0068 & -343.498338366 & -343.386991242 & -343.463931291 & -1392.1714\\
D0070 & -343.499056523 & -343.415677963 & -343.433258380 & -1400.9689\\
D0072 & -343.497828855 & -343.338031056 & -343.445795889 & -328.6837\\
D0073 & -343.497514530 & -343.409710361 & -343.480397292 & -1232.3956\\
D0074 & -343.500549392 & -343.365851328 & -343.445552917 & -1171.9538\\
D0075 & -343.498385126 & -343.361661570 & -343.414963438 & -2037.4732\\
D0076 & -343.498385375 & -343.374652026 & -343.443916130 & -994.7023\\
D0078 & -343.499750126 & -343.362274337 & -343.414603241 & -2037.2316\\
D0080 & -343.499506592 & -343.351189708 & -343.471149508 & -349.9677\\
D0081 & -343.499058178 & -343.375522195 & -343.417437617 & -1007.3574\\
D0082 & -343.500584881 & -343.419486802 & -343.422496548 & -251.2295\\
D0083 & -343.499750607 & -343.353357056 & -343.455602413 & -1068.2772\\
D0084 & -343.499056716 & -343.394742655 & -343.496494637 & -1639.1844\\
D0087 & -343.500549044 & -343.367740986 & -343.473562736 & -926.7466\\
D0089 & -343.500583073 & -343.412587436 & -343.480395982 & -1530.4754\\
D0090 & -343.499059101 & -343.442781304 & -343.510334982 & -1741.8149\\
D0091 & -343.500550144 & -343.368841375 & -343.461730923 & -549.5504\\
D0092 & -343.499749763 & -343.361559529 & -343.500948831 & -1636.1502\\
D0093 & -343.498385472 & -343.387499742 & -343.480950819 & -2145.1653\\
D0094 & -343.499505999 & -343.354002413 & -343.389778721 & -1141.6197\\
D0095 & -343.498660785 & -343.387500344 & -343.481256359 & -2161.8862\\
D0096 & -343.500549707 & -343.388328239 & -343.566955418 & -983.2946\\
D0097 & -343.497971781 & -343.387718571 & -343.588440926 & -1527.7024\\
D0098 & -343.497725917 & -343.391287309 & -343.574902828 & -900.8379\\
D0099 & -343.500174165 & -343.342900873 & -343.445808423 & -294.8617\\
D0100 & -343.500548016 & -343.394593196 & -343.440575769 & -1099.0326\\
D0101 & -343.500549067 & -343.391920079 & -343.440574976 & -1209.6855\\
D0102 & -343.500548085 & -343.356712279 & -343.470835348 & -381.8769\\
D0103 & -343.499108815 & -343.375228903 & -343.392843412 & -318.5335\\
D0104 & -343.499057960 & -343.359563979 & -343.503743550 & -475.2695\\
D0105 & -343.499750325 & -343.379486802 & -343.485367172 & -2193.1061\\
D0106 & -343.499109044 & -343.416451084 & -343.433735061 & -1390.2611\\
D0107 & -343.500174044 & -343.413947982 & -343.588549303 & -1412.9034\\
D0108 & -343.499057983 & -343.389386949 & -343.480950386 & -2125.1337\\
D0109 & -343.499056150 & -343.360388035 & -343.411287150 & -2034.2821\\
D0110 & -343.499058357 & -343.413244288 & -343.432714374 & -1448.4917\\
D0111 & -343.498829420 & -343.368010514 & -343.446163968 & -467.4672\\
D0112 & -343.499749838 & -343.397315499 & -343.465328558 & -999.3553\\
D0113 & -343.498660801 & -343.356012996 & -343.390285897 & -1149.0310\\
D0114 & -343.499750592 & -343.360356646 & -343.464298335 & -744.3141\\
D0115 & -343.500582430 & -343.342774001 & -343.455817718 & -1923.4861\\
D0116 & -343.500174512 & -343.380925352 & -343.483551632 & -2169.2963\\
D0117 & -343.497726197 & -343.391287245 & -343.574901911 & -900.7698\\
D0118 & -343.498386677 & -343.414527710 & -343.431820050 & -1388.8649\\
D0119 & -343.498829001 & -343.387190231 & -343.566955103 & -1002.0742\\
D0120 & -343.499056952 & -343.417851338 & -343.552642384 & -1350.7418\\
D0121 & -343.500548993 & -343.338445056 & -343.341916006 & -366.9922\\
D0122 & -343.499108792 & -343.376101023 & -343.433260026 & -803.9050\\
D0123 & -343.499058352 & -343.335864737 & -343.465329293 & -74.8934\\
D0124 & -343.500583211 & -343.352012790 & -343.410975286 & -508.6157\\
D0125 & -343.499750795 & -343.408184102 & -343.489736852 & -701.9536\\
D0128 & -343.499059216 & -343.368456712 & -343.432238448 & -1051.7246\\
D0129 & -343.498195095 & -343.365089204 & -343.461730692 & -624.0444\\
D0130 & -343.499751104 & -343.389715087 & -343.440606577 & -1146.6351\\
D0131 & -343.499120671 & -343.357954650 & -343.478878712 & -966.3678\\
D0132 & -343.500549162 & -343.388985572 & -343.588440737 & -1486.5545\\
D0134 & -343.498385416 & -343.369131554 & -343.431085901 & -1066.5206\\
D0136 & -343.499750679 & -343.341522412 & -343.446854511 & -383.4468\\
D0137 & -343.500174641 & -343.361295221 & -343.461464860 & -388.6381\\
D0138 & -343.498436896 & -343.409028903 & -343.483760635 & -1225.7193\\
D0139 & -343.500548861 & -343.274492680 & -343.346805348 & -1327.1272\\
D0140 & -343.500549306 & -343.377900605 & -343.462304178 & -172.4113\\
D0141 & -343.498829561 & -343.414356649 & -343.433735139 & -1366.0132\\
D0142 & -343.499750380 & -343.397316594 & -343.465329216 & -999.4811\\
D0143 & -343.498661789 & -343.365516007 & -343.501458595 & -1478.8580\\
D0144 & -343.498829521 & -343.371032086 & -343.530418243 & -1327.1174\\
D0145 & -343.499750255 & -343.382348489 & -343.489736690 & -379.7137\\
D0146 & -343.499055980 & -343.375106846 & -343.470790625 & -676.3950\\
D0147 & -343.498436636 & -343.359684826 & -343.445050252 & -1076.4285\\
D0148 & -343.498337590 & -343.349041120 & -343.565606762 & -114.9854\\
D0149 & -343.498338048 & -343.386990559 & -343.463930692 & -1392.3742\\
D0150 & -343.499120211 & -343.410124476 & -343.480396583 & -1149.9365\\
D0151 & -343.500548406 & -343.384587156 & -343.477838277 & -247.2587\\
D0152 & -343.497829163 & -343.364148218 & -343.461081126 & -640.5200\\
D0153 & -343.500174736 & -343.437858059 & -343.510611162 & -1833.0219\\
D0154 & -343.497855481 & -343.388400107 & -343.464743363 & -960.7991\\
D0155 & -343.499058386 & -343.325950199 & -343.399859767 & -758.9482\\
D0156 & -343.499058879 & -343.370837452 & -343.432267171 & -1050.0835\\
D0157 & -343.499059205 & -343.374420659 & -343.530370279 & -1329.1447\\
D0158 & -343.500174041 & -343.430303440 & -343.622530287 & -415.0979\\
D0159 & -343.500583356 & -343.405947119 & -343.489736537 & -557.8802\\
D0160 & -343.499108486 & -343.377671099 & -343.402968527 & -380.0615\\
D0161 & -343.500583864 & -343.320116951 & -343.409917006 & -1298.6141\\
D0162 & -343.499058127 & -343.414494957 & -343.588548967 & -1389.9294\\
D0163 & -343.499750477 & -343.388935281 & -343.419848410 & -1097.1412\\
D0164 & -343.500175590 & -343.409969366 & -343.484624910 & -493.7841\\
D0166 & -343.499055453 & -343.380472959 & -343.396480781 & -1031.9574\\
D0168 & -343.499056616 & -343.390019451 & -343.566955210 & -1040.4572\\
D0169 & -343.499749676 & -343.352087484 & -343.455601655 & -900.5452\\
D0170 & -343.499056733 & -343.341834011 & -343.455842204 & -1872.8085\\
D0171 & -343.499751051 & -343.375968601 & -343.568126562 & -565.7651\\
D0172 & -343.498829579 & -343.389415919 & -343.588549759 & -1524.1571\\
D0173 & -343.499120197 & -343.392688548 & -343.574490301 & -946.0695\\
D0174 & -343.499056806 & -343.362044437 & -343.457762999 & -558.1504\\
D0175 & -343.499055579 & -343.387436884 & -343.483972127 & -2076.9887\\
D0176 & -343.499057911 & -343.353731911 & -343.470835647 & -339.0544\\
D0178 & -343.498385152 & -343.324581923 & -343.450161817 & -1998.5454\\
D0179 & -343.498436903 & -343.387018500 & -343.464744899 & -995.4920\\
D0180 & -343.500549150 & -343.416560972 & -343.588441366 & -1375.1972\\
D0182 & -343.499750632 & -343.377831997 & -343.510764006 & -600.5372\\
D0183 & -343.500582901 & -343.377537184 & -343.408772498 & -465.6720\\
D0185 & -343.499057150 & -343.387488616 & -343.417991704 & -1033.5235\\
D0186 & -343.499056900 & -343.323397444 & -343.407670972 & -1147.6123\\
D0187 & -343.499108301 & -343.359607824 & -343.373195884 & -364.3868\\
D0188 & -343.499109296 & -343.402298701 & -343.595616531 & -718.0569\\
D0189 & -343.498193370 & -343.384544644 & -343.465710519 & -983.9881\\
D0191 & -343.498829294 & -343.364725325 & -343.460379803 & -494.7032\\
D0192 & -343.500582013 & -343.413651071 & -343.588549043 & -2406.8162\\
D0193 & -343.500548127 & -343.368153588 & -343.474575736 & -1010.1997\\
D0194 & -343.497514187 & -343.391188814 & -343.412208480 & -1137.4309\\
D0195 & -343.499108520 & -343.373957922 & -343.432713713 & -787.6836\\
D0196 & -343.498194415 & -343.358526123 & -343.498550080 & -1697.4489\\
D0197 & -343.500583717 & -343.365188988 & -343.472529646 & -544.5411\\
D0198 & -343.499749700 & -343.370941994 & -343.446619042 & -1159.1353\\
D0199 & -343.498004379 & -343.359024996 & -343.501533629 & -1108.9268\\
D0200 & -343.499750404 & -343.380912520 & -343.510612559 & -876.8997\\
D0202 & -343.499055919 & -343.352641694 & -343.472530434 & -445.3263\\
D0204 & -343.499108769 & -343.336330417 & -343.455286955 & -1886.6418\\
D0205 & -343.499120563 & -343.334215958 & -343.449355688 & -1536.5652\\
D0206 & -343.500584495 & -343.404203090 & -343.421446868 & -1159.4498\\
D0210 & -343.498828841 & -343.388317786 & -343.480419816 & -2133.1166\\
D0211 & -343.500583524 & -343.374904532 & -343.510763574 & -534.7383\\
D0212 & -343.500584884 & -343.364639626 & -343.472529223 & -516.0451\\
D0213 & -343.499057659 & -343.349480672 & -343.409256657 & -627.7456\\
D0214 & -343.500548790 & -343.384780561 & -343.477838749 & -227.8351\\
D0215 & -343.499059046 & -343.373816605 & -343.433733690 & -805.5678\\
D0216 & -343.497258226 & -343.364143292 & -343.460475447 & -633.0420\\
D0218 & -343.500583548 & -343.385593826 & -343.419847621 & -1061.2386\\
D0219 & -343.497855063 & -343.315665999 & -343.394767755 & -781.2921\\
D0220 & -343.499109224 & -343.415667045 & -343.440931713 & -1572.5840\\
D0221 & -343.499108834 & -343.370896370 & -343.523047274 & -1539.3414\\
D0222 & -343.499058435 & -343.337104414 & -343.337255068 & -178.4487\\
D0223 & -343.497971448 & -343.414447065 & -343.588548940 & -1437.4797\\
D0224 & -343.499750044 & -343.362241525 & -343.584394167 & -767.1120\\
D0225 & -343.498828914 & -343.330630451 & -343.455900713 & -1940.8007\\
D0226 & -343.497828447 & -343.359939109 & -343.444991573 & -1171.5904\\
D0227 & -343.498828900 & -343.417478752 & -343.588549760 & -1325.9943\\
D0235 & -343.500173448 & -343.413947942 & -343.588549493 & -1412.9383\\
D0237 & -343.499058137 & -343.318516283 & -343.452258648 & -1101.0700\\
D0238 & -343.500174302 & -343.388163550 & -343.437641481 & -1086.4816\\
D0239 & -343.500173869 & -343.328130622 & -343.390701268 & -1048.5542\\
D0240 & -343.500173670 & -343.333351103 & -343.457023472 & -1362.1574\\
D0242 & -343.500172962 & -343.430303182 & -343.622530302 & -415.4622\\
D0243 & -343.498194162 & -343.321416455 & -343.395037385 & -731.2079\\
D0244 & -343.500584165 & -343.412588117 & -343.480396699 & -1531.5408\\
D0247 & -343.499751604 & -343.403540359 & -343.588549271 & -1615.5274\\
D0248 & -343.500549548 & -343.394593946 & -343.440362068 & -1099.0278\\
D0249 & -343.500174660 & -343.387956388 & -343.440605352 & -1398.1035\\
D0250 & -343.497855002 & -343.405467609 & -343.596925865 & -304.1725\\
D0252 & -343.498829426 & -343.397246787 & -343.552642225 & -1243.0816\\
D0253 & -343.500174913 & -343.219143011 & -343.511567155 & -299.7923\\
D0254 & -343.500582522 & -343.374904816 & -343.510763749 & -534.8346\\
D0255 & -343.498004821 & -343.363624752 & -343.501458253 & -1659.7537\\
D0256 & -343.499749687 & -343.420668179 & -343.421780406 & -183.4511\\
D0257 & -343.498338646 & -343.375981789 & -343.431818322 & -816.8663\\
D0258 & -343.498829061 & -343.410639998 & -343.428133572 & -1370.3244\\
D0259 & -343.498385880 & -343.344206125 & -343.431444243 & -901.6017\\
D0260 & -343.500583418 & -343.376405894 & -343.385072949 & -488.4147\\
D0261 & -343.498829295 & -343.361175635 & -343.444991826 & -1050.5982\\
D0262 & -343.499058600 & -343.359818474 & -343.377165146 & -471.0238\\
D0264 & -343.499748678 & -343.389715678 & -343.440606162 & -1145.8961\\
D0265 & -343.499108920 & -343.317017655 & -343.402838832 & -1041.3503\\
D0266 & -343.500173931 & -343.376570055 & -343.394472334 & -622.0173\\
D0267 & -343.498385300 & -343.393265666 & -343.496661991 & -1650.2105\\
D0270 & -343.498828842 & -343.329162925 & -343.455901618 & -2077.7673\\
D0272 & -343.499506314 & -343.340687850 & -343.452600745 & -1886.3539\\
D0276 & -343.498829253 & -343.400158445 & -343.588549140 & -1649.1464\\
D0277 & -343.498194621 & -343.387872075 & -343.416758332 & -1113.5588\\
D0278 & -343.499057798 & -343.297300633 & -343.480396666 & -713.0458\\
D0280 & -343.499058806 & -343.374274199 & -343.433734572 & -850.0158\\
D0281 & -343.499108756 & -343.388718909 & -343.419006323 & -1108.1056\\
D0283 & -343.498337859 & -343.325158106 & -343.430268537 & -921.8758\\
D0285 & -343.499506442 & -343.372952757 & -343.431951351 & -780.6030\\
D0286 & -343.498661485 & -343.408629792 & -343.474873692 & -1197.2789\\
D0287 & -343.500549066 & -343.388495983 & -343.419240307 & -1325.1260\\
D0288 & -343.499109421 & -343.402298028 & -343.595615762 & -718.3653\\
D0289 & -343.498004812 & -343.390852790 & -343.411824089 & -1124.6683\\
D0290 & -343.499058684 & -343.341561226 & -343.455798397 & -2002.8932\\
D0292 & -343.499058908 & -343.304748991 & -343.472262857 & -403.2349\\
D0293 & -343.500174336 & -343.391143690 & -343.584746124 & -1491.1071\\
D0295 & -343.500173796 & -343.376568985 & -343.394472114 & -622.5885\\
D0296 & -343.498436790 & -343.358122514 & -343.390454756 & -263.3749\\
D0297 & -343.500173849 & -343.362487356 & -343.414336293 & -2029.8264\\
D0298 & -343.500174189 & -343.401496602 & -343.478894380 & -825.5717\\
D0299 & -343.500174532 & -343.365094342 & -343.446757553 & -1136.4042\\
D0300 & -343.500584605 & -343.388016087 & -343.454391772 & -853.2296\\
D0302 & -343.498004851 & -343.329350548 & -343.406268487 & -1343.8296\\
D0303 & -343.499120283 & -343.355859421 & -343.578751047 & -1151.3474\\
D0305 & -343.499109077 & -343.389463967 & -343.588440710 & -1492.1831\\
D0306 & -343.498829440 & -343.387652106 & -343.416709152 & -1101.8375\\
D0308 & -343.498384947 & -343.420633101 & -343.615215198 & -593.9071\\
D0309 & -343.500582795 & -343.361108422 & -343.440934371 & -335.4066\\
D0311 & -343.499057294 & -343.394123374 & -343.590768969 & -1464.9187\\
D0312 & -343.500548413 & -343.356321771 & -343.471362821 & -433.9459\\
D0313 & -343.500584134 & -343.413651830 & -343.588548656 & -2404.1169\\
D0314 & -343.500174290 & -343.387744409 & -343.437962553 & -1033.8105\\
D0317 & -343.500583507 & -343.339753479 & -343.341042013 & -285.3951\\
D0318 & -343.498004637 & -343.385671910 & -343.484166482 & -2093.1766\\
D0319 & -343.498437131 & -343.386724984 & -343.481543553 & -2171.8410\\
D0321 & -343.498436321 & -343.409029732 & -343.483760745 & -1225.5733\\
D0322 & -343.499109251 & -343.392230828 & -343.588440658 & -1552.8791\\
D0323 & -343.498194706 & -343.402003393 & -343.588549284 & -1477.6491\\
D0324 & -343.498338595 & -343.385853622 & -343.480419820 & -2185.8403\\
D0326 & -343.499120186 & -343.367883338 & -343.437267816 & -229.4071\\
D0328 & -343.498338640 & -343.385725703 & -343.414610926 & -1090.0202\\
D0329 & -343.497856235 & -343.385501506 & -343.484165999 & -2109.5689\\
D0330 & -343.497854818 & -343.353378652 & -343.390199198 & -1183.2905\\
D0331 & -343.498829557 & -343.389415384 & -343.588549424 & -1524.1601\\
D0335 & -343.497855728 & -343.405467471 & -343.596927475 & -303.8600\\
D0336 & -343.497854801 & -343.391227505 & -343.411930733 & -1158.2683\\
D0338 & -343.499750485 & -343.373475267 & -343.440933121 & -1845.6944\\
D0339 & -343.497971334 & -343.414446280 & -343.588549200 & -1438.1522\\
D0344 & -343.500583106 & -343.389568677 & -343.477838703 & -409.5462\\
D0345 & -343.500583175 & -343.388017242 & -343.454392413 & -853.3518\\
D0348 & -343.498827894 & -343.388316667 & -343.480419823 & -2133.2027\\
D0349 & -343.500583882 & -343.371710468 & -343.476210728 & -452.7433\\
D0350 & -343.499108721 & -343.399851578 & -343.588549405 & -1123.1206\\
D0354 & -343.499057238 & -343.427492045 & -343.485365999 & -1483.9232\\
D0355 & -343.500548529 & -343.388327599 & -343.566955475 & -983.8019\\
D0356 & -343.499108780 & -343.369709077 & -343.421680802 & -1329.5388\\
D0357 & -343.498829333 & -343.387651576 & -343.416708539 & -1102.1441\\
D0363 & -343.498004337 & -343.355314272 & -343.390372785 & -1167.5862\\
D0364 & -343.499108383 & -343.369709182 & -343.421680709 & -1329.5461\\
D0365 & -343.498828749 & -343.417478142 & -343.588549852 & -1326.8704\\
D0366 & -343.500549572 & -343.329318886 & -343.393096848 & -717.0564\\
D0370 & -343.500549534 & -343.388825068 & -343.419007183 & -1092.1296\\
D0371 & -343.499120940 & -343.355858333 & -343.578750869 & -1151.7382\\
D0372 & -343.497514116 & -343.354511917 & -343.390373012 & -1091.9516\\
D0374 & -343.498194613 & -343.414078652 & -343.430210547 & -1374.9482\\
D0375 & -343.499058164 & -343.370167091 & -343.471150445 & -647.5875\\
D0377 & -343.499120970 & -343.363449081 & -343.499671001 & -1675.9991\\
D0379 & -343.497256802 & -343.360303408 & -343.445743217 & -1134.8226\\
D0383 & -343.498194688 & -343.402002514 & -343.588549355 & -1477.6206\\
D0384 & -343.499055512 & -343.369874489 & -343.509159516 & -355.5770\\
D0386 & -343.499750488 & -343.370944315 & -343.446619233 & -1159.2284\\
D0387 & -343.498384195 & -343.362640964 & -343.445794463 & -1236.8454\\
D0392 & -343.497514654 & -343.391189142 & -343.412208322 & -1137.5956\\
D0393 & -343.498386116 & -343.420632238 & -343.615215044 & -593.8512\\
D0394 & -343.499120728 & -343.387606241 & -343.411885793 & -1091.1805\\
D0398 & -343.499109331 & -343.352590960 & -343.364293901 & -510.0807\\
D0400 & -343.498828723 & -343.384770068 & -343.483583572 & -2116.6378\\
D0401 & -343.497725856 & -343.367503160 & -343.428903469 & -223.4059\\
D0402 & -343.498194439 & -343.387872422 & -343.416757681 & -1113.5722\\
D0406 & -343.497514521 & -343.361524900 & -343.444849335 & -1474.7240\\
D0407 & -343.499121076 & -343.392689053 & -343.574490770 & -946.0512\\
D0408 & -343.498386013 & -343.387068790 & -343.418032909 & -1073.8757\\
D0409 & -343.499120493 & -343.354359738 & -343.389737934 & -1143.3615\\
D0410 & -343.500549441 & -343.373410718 & -343.420128942 & -1238.6840\\
D0412 & -343.500548816 & -343.414461079 & -343.431950994 & -1390.7549\\
D0413 & -343.499749953 & -343.387047644 & -343.480744579 & -2144.7954\\
D0414 & -343.498437430 & -343.358123637 & -343.390455657 & -263.2926\\
D0415 & -343.498436577 & -343.341744026 & -343.445031185 & -349.9508\\
D0416 & -343.497855164 & -343.335202649 & -343.454329413 & -1955.4729\\
D0417 & -343.498660610 & -343.357635504 & -343.395549679 & -266.5387\\
D0418 & -343.500173987 & -343.387745898 & -343.437641388 & -1031.2268\\
D0423 & -343.500174992 & -343.342900440 & -343.445806983 & -294.7931\\
D0425 & -343.499057232 & -343.414494185 & -343.588548612 & -1390.0350\\
D0426 & -343.499108626 & -343.338421441 & -343.341733027 & -342.8045\\
D0427 & -343.499109143 & -343.399851953 & -343.588550363 & -1123.0813\\
D0429 & -343.497367276 & -343.367164267 & -343.437267501 & -222.3913\\
D0430 & -343.499058457 & -343.387068470 & -343.485366694 & -2081.2905\\
D0431 & -343.499120611 & -343.351556527 & -343.585977960 & -432.0282\\
D0432 & -343.500548420 & -343.388985248 & -343.588441618 & -1486.5705\\
D0433 & -343.498437088 & -343.390625185 & -343.410104133 & -1104.7494\\
D0435 & -343.500549244 & -343.377582751 & -343.582152642 & -207.2548\\
D0436 & -343.500584304 & -343.342773511 & -343.455817279 & -1923.3266\\
D0437 & -343.498661139 & -343.333439044 & -343.451075541 & -1669.1501\\
D0439 & -343.499057657 & -343.341511355 & -343.437267519 & -375.7283\\
D0440 & -343.499108832 & -343.388718262 & -343.419006876 & -1108.2095\\
D0441 & -343.498436814 & -343.353938554 & -343.393103744 & -1172.5843\\
D0442 & -343.499750462 & -343.342309638 & -343.440931685 & -184.0882\\
D0443 & -343.500582585 & -343.362274078 & -343.588440849 & -263.7256\\
D0444 & -343.497855098 & -343.353379340 & -343.390198805 & -1183.2816\\
D0445 & -343.497726081 & -343.360701997 & -343.498234460 & -1679.3927\\
D0446 & -343.500549120 & -343.317954447 & -343.461730153 & -362.9482\\
D0447 & -343.499059292 & -343.356540881 & -343.420978837 & -450.6872\\
D0448 & -343.497725897 & -343.412304192 & -343.427605421 & -1348.8803\\
D0454 & -343.498005078 & -343.321240877 & -343.529094161 & -1349.8786\\
D0460 & -343.498436465 & -343.367235577 & -343.426708866 & -202.2272\\
D0462 & -343.500547992 & -343.416561249 & -343.588441049 & -1374.2705\\
D0464 & -343.499057404 & -343.310687223 & -343.393302280 & -901.8027\\
D0465 & -343.498436815 & -343.355253838 & -343.585443877 & -486.9294\\
D0468 & -343.498436830 & -343.361980986 & -343.415195252 & -2043.2058\\
D0471 & -343.497855515 & -343.363085251 & -343.459112671 & -512.6529\\
D0472 & -343.498004704 & -343.377959724 & -343.442415658 & -974.0967\\
D0474 & -343.497854701 & -343.377943156 & -343.442252639 & -985.3328\\
D0477 & -343.498829148 & -343.371032299 & -343.530072218 & -1326.9420\\
D0478 & -343.498385494 & -343.393264705 & -343.496673975 & -1650.3412\\
D0479 & -343.499750965 & -343.382349376 & -343.489736775 & -379.6731\\
D0480 & -343.499506313 & -343.364586419 & -343.445280797 & -1167.6039\\
D0481 & -343.498384720 & -343.374649608 & -343.443914470 & -994.8041\\
D0482 & -343.498385562 & -343.362641144 & -343.445572216 & -1236.7196\\
D0483 & -343.497854856 & -343.356937305 & -343.578751011 & -1176.9459\\
D0484 & -343.498194649 & -343.338138615 & -343.444976791 & -331.5711\\
D0486 & -343.499119942 & -343.353486780 & -343.586310040 & -1198.3894\\
D0487 & -343.500584061 & -343.331985601 & -343.361631155 & -356.4330\\
D0488 & -343.499120207 & -343.332835895 & -343.452971824 & -1404.3793\\
D0493 & -343.500174522 & -343.372724190 & -343.530072169 & -1321.4110\\
\end{longtable}
\endgroup

\begin{table}[H]
\centering
\caption{Correspondence between pathway labels and primary pathway identifiers}
\label{tab:si-path-labels}
\small
\begin{tabular}{llll}
\toprule
Label & Primary pathway & Label & Primary pathway\\
\midrule
P0   & D0015 & P130\textsuperscript{a} & D0048\\
P20  & D0120 & P132 & D0050\\
P37  & D0166 & P171 & D0091\\
P49  & D0179 & P186 & D0106\\
P63  & D0193 & P192 & D0112\\
P66  & D0196 & P207 & D0092\\
P92  & D0220 & P213 & D0131\\
P99  & D0227 & P215 & D0061\\
P102\textsuperscript{a} & D0019 & P222 & D0140\\
P103 & D0020 & P226 & D0143\\
P112 & D0029 & P232 & D0148\\
P116 & D0033 & P239\textsuperscript{b} & D0471\\
\bottomrule
\end{tabular}
\par\medskip\begin{minipage}{\linewidth}\footnotesize
\textsuperscript{a}Supporting Information label (\nolinkurl{member_labels} in \nolinkurl{khp_path_index.csv}); all other entries correspond to \nolinkurl{manuscript_label}.\par
\smallskip
\textsuperscript{b}Assigned in \nolinkurl{manuscript_label} to primary pathway D0471, which strictly matches the reported Grambow R33 saddle point.\par
\end{minipage}
\end{table}

\clearpage
\section{Accompanying Machine-Readable Data}
\label{sec:si-data-index}
\begingroup\small\singlespacing\raggedright
\textbf{Stationary points and pathway identifiers.}
The directory \nolinkurl{data/primary} contains the 349 primary pathways. For each path, \nolinkurl{khp_path_index.csv} links its R, TS, and P identifiers to electronic energies, local barriers, manuscript labels (\nolinkurl{manuscript_label}, Table~\ref{tab:si-path-labels}), and product assignments. The same structure identifiers label the Cartesian coordinates in \nolinkurl{khp_stationary_points.xyz} and the coordinates and complete harmonic frequencies in \nolinkurl{khp_stationary_points.json}. Coordinates are in \AA, absolute energies in hartree, local barriers in \kcalmol, and frequencies in cm$^{-1}$.

\textbf{KHP model accuracy and paired refinement (Section~\ref{sec:si-khp-model-validation}).}
The directory \nolinkurl{data/khp_model_validation} contains the representative structure mapping (\nolinkurl{geometry_mapping.csv}), errors for individual structures and pathways (\nolinkurl{representative_errors.csv} and \nolinkurl{representative_mapped_gaps.csv}), summary tables (\nolinkurl{accuracy_by_role.csv}, \nolinkurl{energy_difference_errors.csv}, \nolinkurl{ablation_strata.csv}, and \nolinkurl{ablation_paired_statistics.csv} for Tables~\ref{tab:si-khp-model-accuracy}--\ref{tab:si-khp-ablation-paired}), and the 1,200 cross comparison task outcomes from two search sources and two refinement models. \nolinkurl{cross_refinement_outcomes.csv} records outcomes of the model stage (including the 600 outcomes from EFH guesses underlying Tables~\ref{tab:si-khp-ablation-strata} and~\ref{tab:si-khp-ablation-paired}), \nolinkurl{cross_dft_outcomes.csv} gives the 241 DFT outcomes and their pathway assignments, and \nolinkurl{cross_validation_summary.csv} provides the counts by source and search method for Table~\ref{tab:si-khp-cross-dft}. For Figure~\ref{fig:si-model-to-dft-ts}, \nolinkurl{model_to_dft_ts_pairs.csv} links the 349 model starting structures to their DFT refinements, gives the geometry, frequency, and barrier differences, and flags the 194 pairs included in the barrier comparison; \nolinkurl{dft_ts_optimization_steps.csv} records the Gaussian transition state optimization step count for each primary pathway; \nolinkurl{runtime.json} records the model export and software identifiers.\par

\textbf{Search and DFT validation (Table~\ref{tab:si-search-funnel}).}
\nolinkurl{khp_search_funnel_counts.csv} gives the count and counting unit at each stage. \nolinkurl{khp_search_funnel_candidates.csv} identifies each candidate, search method, screening outcome, and group assignment. Each method has 7,271 rows for the common input pool; SE-GSM was launched for the 7,269 pairs with nonempty instructions for bond changes. \nolinkurl{khp_search_funnel_groups.csv} links the groups to their DFT transition state and endpoint outcomes and the resulting pathway identifiers, and \nolinkurl{khp_barrier_stratified_coverage.csv} gives the saddle point coverage counts stratified by local electronic barrier.

\textbf{Network coverage and reference comparisons.}
\nolinkurl{fig04_three_inventory_union.csv} lists the product graph, inventory memberships, and YARP route classification for each of the 99 families in the union of this work, Grambow, and SC-AFIR, and \nolinkurl{khp_yarp_downstream_barriers.csv} gives the direct electronic barriers, barriers with zero-point correction, and 298.15~K Gibbs barriers alongside the published YARP multistep route barriers for the 17 downstream families (Table~\ref{tab:si-yarp-families}B). \nolinkurl{fig05_saddle_point_matches.csv} lists the net change class in endpoint bond order ($b_mf_n$), the Figure~5a,b subset flag for previously reported families, and the SC-AFIR transition state geometry counterpart and RMSD for each of the 291 distinct saddle points, keyed to \nolinkurl{khp_tst_saddle_points.csv} and \nolinkurl{khp_path_index.csv}. \nolinkurl{khp_strict_match_barriers.csv} pairs the strictly matched transition structures with the Grambow channels and gives their RMSDs and local barriers.

\textbf{Structures, barriers, and kinetics.}
\nolinkurl{khp_enantiomeric_ts_pairs.csv} identifies the 58 mirror pairs. \nolinkurl{khp_reactant_conformer_families.csv} gives the membership and relative energies of the KHP conformer families. \nolinkurl{khp_zpe_barriers.csv} gives the local electronic barriers with and without zero-point correction for each pathway. \nolinkurl{khp_family_barrier_spread.csv} gives the barrier range within each family. \nolinkurl{khp_tst_saddle_points.csv} gives relative transition state Gibbs energies at 600 and 800~K, and \nolinkurl{khp_single_saddle_rate_errors.csv} gives the ratio of the family rate to the rate for each specified subset of saddle points.

\textbf{Geometric symmetry and bond changes.}
The directory \nolinkurl{data/symmetry_audit} contains the all-atom symmetry tests for 291 distinct transition structures and 22 reactant conformer families (Section~\ref{sec:si-tst-rates}), the audit of connectivity edge counts for the 17 pathways with $b_{\geq4}f_{\geq4}$, and checksums identifying the source data.

\textbf{R33 and R70.}
\nolinkurl{fig05_r33_source.csv} gives the R33 barriers, reactive distances, two lowest frequencies, and transition state vibrational entropies at 800~K. \nolinkurl{r33_uks_fixed_geometry.csv} gives the RKS and UKS electronic energies, spin expectation values, and energy differences between transition states and reactants at fixed RKS geometries for Table~\ref{tab:si-r33-uks}. For Figure~\ref{fig:si-p66-energy}a, \nolinkurl{figS_p66_high_level_energies.csv} gives the DFT, UCCSD(T), and RCCSD(T) stationary point electronic energies, energies relative to the P132 reactant minimum, and local electronic barriers for P132 and P66. For Table~\ref{tab:si-p66-decomposition}, \nolinkurl{r70_p66_energy_differences.csv} gives the unrounded P66 minus P132 energies at the reactants and transition states and the difference between their local energy changes, in \kcalmol.\par
\endgroup
\end{document}